\documentclass[12pt,english]{article}

\usepackage{appendix,amssymb,amsmath,amsfonts,blindtext,babel,booktabs,chapterbib,eurosym,epstopdf,indentfirst,longtable,geometry,ulem,microtype,graphicx,caption,color,setspace,sectsty,comment,footmisc,natbib,pdflscape,array,hyperref,subcaption, titlesec,dcolumn}
\usepackage[capposition=top]{floatrow}
\usepackage[flushleft]{threeparttable}
\usepackage[pagewise]{lineno}

\setcitestyle{authoryear,open={(},close={)},aysep={}}

\usepackage{subfiles} %
\newcommand{\dcetr}[1][]{\textit{DCETR#1}}
\newcommand{\cetr}[1][]{\textit{CETR#1}}
\newcommand{\alphav}{\textit{Alpha}}

\newcolumntype{L}[1]{>{\raggedright\let\newline\\arraybackslash\hspace{0pt}}m{#1}}
\newcolumntype{C}[1]{>{\centering\let\newline\\arraybackslash\hspace{0pt}}m{#1}}
\newcolumntype{R}[1]{>{\raggedleft\let\newline\\arraybackslash\hspace{0pt}}m{#1}}

\sectionfont{\large\bfseries} %
\subsectionfont{\normalsize\bfseries}
\subsubsectionfont{\normalsize\mdseries\itshape}

\titlespacing*{\section}
{3pt}{3pt}{3pt}

\titlespacing*{\subsection}
{2pt}{2pt}{2pt}

\titlespacing*{\subsubsection}
{1pt}{1pt}{1pt}

\titlespacing*{\paragraph}
{0pt}{0pt}{5pt}

\def\sym#1{\ifmmode^{#1}\else\(^{#1}\)\fi}

\newif\ifanon
\ifdefined\ANONYMIZE\anontrue\else\anonfalse\fi
\ifanon
  \hypersetup{pdfauthor={},pdftitle={The Competitive Advantage of Tax Planning},pdfsubject={},pdfkeywords={}}
\fi

\begin{document}

\begin{titlepage}
\vspace{-0.5in}
\title{The Competitive Advantage of Tax Planning
\ifanon\else\thanks{I am greatly indebted to my dissertation committee chair, Richard Frankel, for his enlightenment and encouragement through the project. I appreciate the constructive comments from Zachary Kaplan, Douglas Laporte, Alex Li, Jeffrey Plunkett, MaryJane Rabier, Ryan Wilson, Yufan Dong, and especially my dissertation committee members: John Barrios, John Gallemore, Jerad Jennings, and Xiumin Martin. I also benefited from the comments of my Ph.D. cohorts, seminar participants at Washington University, Tulane University, and the University of Akron, as well as the participants of the 35th Dopuch Accounting Research Conference, 2024 AAA Annual Meeting, 2025 Hawai’i Accounting Research Conference, and 2025 American Taxation Association Midyear Meeting. All errors are my own. }\fi}
\ifanon
  \author{}
  \date{}
\else
  \author{Ernest Pan\thanks{The University of Akron and Washington University in St. Louis. Email:gpan@uakron.edu}}
  \date{}
\fi
\maketitle
\vspace{-0.35in}

\begin{abstract}
\noindent Does corporate tax planning create a substantial competitive advantage, as many believe? This paper examines the advantage's existence, magnitude, and persistence. I find that corporate tax planning innovations, proxied by net decreases in effective tax rates, do contribute to \textit{excess} shareholder returns (returns above the cost of capital), indicating that the advantage exists. However, the absolute magnitude of these \textit{excess} returns is modest, far smaller than the nominal tax savings. Compared with other indicators of successful business strategies, tax planning innovations have smaller factor loadings and account for less variation in excess returns. Sales growth alone explains more than seven times as much of the variation in excess returns as tax planning does. Even reductions in interest expense, an indicator of capital restructuring that prior research finds difficult to achieve, outperform tax planning. Nor does the advantage persist: firms' cash effective tax rates converge in the long run. Overall, tax planning is an essential part of corporate strategy, but on average not a significant source of competitive advantage.

\vspace{0.05in}

\bigskip
\end{abstract}
\setcounter{page}{0}
\thispagestyle{empty}
\end{titlepage}
\pagebreak \newpage

\doublespacing

\section{Introduction} \label{sec:introduction}

This paper shows that corporate tax planning innovations constitute a competitive advantage by documenting their ability to generate \textit{excess} returns\footnotemark.
\footnotetext{I follow \citet{dyreng2008long} and \citet{hanlon2010review} and define tax planning broadly as all transactions that reduce explicit taxes.}
The connection between competitive advantage and excess returns is rooted in the well-established conclusion that a fully competitive market yields zero excess returns. Firms with a competitive advantage can earn higher rates of return on investment in excess of the cost of capital relative to their competitors \citep{porter2008competitive}. I further compare tax planning innovations to other sources of firm competitive advantages and find that tax planning's competitive edge is relatively modest. Adhering to the shareholder value maximization principle \citep{friedman1970social}, I focus on the \textit{excess} returns accrued to shareholders. Thus, in this context, tax planning innovations refer to tax strategies new to shareholders\footnotemark.

\footnotetext{In this paper, I use the term ``innovation'' analogously to time-series analysis: an innovation is the difference between an observed value and its best prediction. This usage aligns with the common understanding of innovation. \citet{schumpeter1934theory} centers innovation on ``new combinations'' of materials and productive means, including the ``new organization of any industry.'' In the context of tax planning, innovation, therefore, is a new combination of contractual features that lowers the explicit tax burden. This definition, in turn, requires specifying what counts as ``new.'' In this paper, ``new'' means new to shareholders, who have not fully anticipated the tax savings.}

Whether, and to what extent, tax planning generates competitive advantage has received considerable attention from multiple groups. The premise of such an advantage underpins many decisions by entrepreneurs and tax practitioners. A recent EY article states, ``many private companies see tax operations effectiveness as providing a competitive advantage'' \citep{EY_PrivateTax_Transforming_2023}. Similarly, \citet{PwC_US_TechAdvantage_2025} claims, ``Tax-savvy strategies bring a competitive edge.'' Many view this advantage as substantial and as unfairly benefiting shareholders, raising concerns about government funding and social fairness. For instance, \citet{alstadsaeter2023global}, in a high-profile report on global tax avoidance, asserts that ``It depletes government revenues, and if not accompanied by egalitarian measures, it risks increasing inequality by boosting the after-tax profits of shareholders, who tend to be towards the top of the income distribution.''

On the other hand, Michael E. Porter's influential \textit{Competitive Advantage} does not number taxes among the determinants of the five competitive forces \citep[see Figure~1--2 of][]{porter2008competitive}; it treats taxes instead as a major cost driver and a subcomponent of government policy. The empirical literature likewise offers no direct evidence that taxes generate excess returns, because studies linking tax planning to equity returns rarely separate excess returns from the required rate of return.

To examine the presence, magnitude, and persistence of tax planning's competitive advantage, I analyze the relation between net decreases in the cash effective tax rate (hereafter, \dcetr{}) and the \textit{contemporaneous} common-stock alpha (\alphav{}). \dcetr{} proxies for innovations in tax planning, the unexpected component of corporate tax-planning activity; this proxy is clean if \cetr{} follows a random-walk process after partialling out other covariates\footnotemark. For instance, a firm that moves a profitable patent into a low-tax subsidiary and routes the resulting royalties there lowers its cash effective tax rate; if shareholders did not foresee the change, \dcetr{} registers the unexpected reduction. \alphav{} is the intercept obtained by regressing weekly returns over the fiscal year on the Fama--French three factors plus momentum. It reflects excess returns to shareholders by capturing realized returns above the required return predicted by the factor model. A stronger positive correlation between \dcetr{} and \alphav{} indicates a more substantial competitive edge from marginal tax-planning efforts, which can directly enhance shareholder payoffs or support future firm investments.

\footnotetext{The main text constructs the tax-planning innovation measures from effective tax rates, which fit naturally into an equity-valuation framework and keep the results comparable to prior research. Section~\ref{subsec:var} discusses the selection of tax-planning measures in detail. The Online Appendix replicates all major results using the total book-tax difference.}

The examination of tax planning innovations and excess returns is distinct from existing literature. Studies that examine price levels rather than excess returns cannot rule out reverse causality, in which information in prices anticipates future tax planning (prices lead taxes). Research linking tax planning to \textit{future} returns concerns whether the market efficiently assimilates tax information or whether tax positions earn an expected return, not the competitive edge tax planning might offer. Other studies infer tax planning's shareholder gains from market-to-book ratios, which carry noise from book values, or from accounting rates of return such as ROA and ROE, which are distant from economic and excess returns \citep{fisher1983misuse,penman2021connecting,green2022intangible}. %
By focusing on the relation between \dcetr{} and the \textit{contemporaneous} common-stock alpha, this paper speaks to the competitive advantage of tax planning, circumvents the measurement issues of accounting-based return measures, and sheds light on the \textit{relative} importance of tax planning, an area not extensively covered in existing literature\footnotemark.

\footnotetext{This paper responds to the call by \citet{hanlon2010review}, who note that ``taxes potentially affect many `real' corporate decisions but their order of importance is still an open question.''}

I find robust evidence that \dcetr{}s are associated with higher \alphav{}, suggesting that the competitive advantage of tax planning exists and that \cetr{}s reflect this advantage in a timely fashion. However, the magnitude of the association seems modest: a one-percentage-point \dcetr{} correlates with only a 14 to 17 basis-point increase in annualized \alphav{}. This effect is weaker than expected if tax planning's competitive advantage were sustainable. For instance, if a firm could consistently save one cent on every dollar earned through tax planning without incurring additional risks, the resulting excess return would be at least 1 percent\footnotemark.

\footnotetext{Suppose an unlevered perpetual firm with constant expected cash flows $c$, required rate of return $r$, and effective tax rate $\tau$. Its value is $p=\frac{c(1-\tau)}{r}$. If the firm permanently shifts the effective tax rate from $\tau_0$ to $\tau_1$, holding $c$ and $r$ constant, the relative change in firm value is $\frac{p_1 - p_0}{p_0}=\frac{\tau_0-\tau_1}{1-\tau_0}>\tau_0-\tau_1$. The percentage rise in firm value is therefore at least as large as the absolute reduction in the effective tax rate, because $1-\tau_0<1$ for a non-negative effective tax rate.
}

Four major reasons suggest that unlike other competitive advantages, such as those developed through R\&D and brand names, the competitive moat surrounding tax-planning strategies appears narrow. First, the barriers to imitating a tax strategy are low because tax knowledge is non-rival, non-excludable, and easily spread. Firms often shop tax strategies by consulting with professionals who serve many clients \citep[e.g.,][]{cook2020cost,mcguire2012tax} or even with their lenders \citep{gallemore2019banks}. Additionally, tax strategies are also disseminated through ``industry gossip and clever reverse-engineering'' \citep{novack1998hustling}\footnotemark.

\footnotetext{\citet{barrios2024tax} show that tax planning knowledge spreads across firms through the labor market: a firm that hires a tax employee from a tax-aggressive firm lowers its cash effective tax rate by about two percentage points, and such knowledge ``simply spreads to the hiring firm and does not leave the prior firm.''}

Second, the widespread adoption of similar tax strategies facilitates competition and diminishes the ability of firms to retain nominal tax savings. The tax benefits will be passed on to customers (in competitive product markets) or suppliers (facing a downward demand curve). Consider the scenario where many firms exploit tax advantages from renewable-energy investments. The prices of the inputs, including suitable land, grid interconnection, and skilled labor, will increase due to the heightened demand. Meanwhile, the prices of electricity outputs will decrease due to the increased supply. Consequently, the competition among tax planners reduces the pretax returns, transferring real tax savings to suppliers and customers rather than retaining them for shareholders \citep{scholes2014taxes,stiglitz2015economics,dyreng2022tax}.

Third, tax planning incurs non-tax costs that reduce its net savings \citep{scholes2014taxes}. Fourth, it may raise the firm's required rate of return by increasing non-diversifiable risk, though whether tax planning is risky remains debated \citep{guenther2017tax}. Tax authorities and legislative entities are also aware of prevalent tax-planning techniques and poised to address them promptly. Their potential reactions may increase both the expected political cost and the risk of tax planning.

From a valuation perspective, these reasons together suggest that tax planning innovations might (1) depress pretax cash flows, (2) lack persistence, and (3) raise required returns by increasing risk. Therefore, excess returns from tax planning innovations are likely modest both in absolute terms and when compared to other competitive advantages in equilibrium.

To evaluate the relative importance of tax planning innovations in generating excess returns, I conduct ``horserace'' regressions and analyses of covariance (ANCOVA). I find that \alphav{}'s relation with \dcetr{}s is weaker than its relation with pretax performance enhancements, such as sales growth and profit margin increases. Tax planning innovations also fall short compared to other cost leadership indicators, such as cuts in COGS (cost of goods sold) or SG\&A (selling, general and administrative expenses)\footnotemark. ANCOVA further indicates that tax planning innovations have less explanatory power for \alphav{} compared to other revenue-boosting and cost-cutting variables. Sales growth and COGS reductions each account for over seven times the variance explained by tax planning innovations in some specifications. Even reducing interest expenses has a stronger effect, despite the difficulty of adjusting capital structures  \citep{flannery2006partial,lemmon2008back}. These analyses suggest that tax planning is not an efficient avenue for gaining competitive advantages. They also address the limitation of studying tax-planning innovations in isolation: because I observe only marginal changes in tax planning, the absolute importance of tax planning may be understated. Focusing on relative importance obviates the need for a counterfactual scenario with no tax planning.

\footnotetext{Interpreting the horserace regression requires two assumptions: (i) the  empirical specification neither biases against tax planning nor in favor of other performance improvements; and (ii) once standardized, revenue-enhancing and cost-reducing strategies are as easy to implement as tax planning. By contrast, ANCOVA does not rely on these assumptions.}

\citet{porter2008competitive} stresses \textit{sustainable} competitive advantage as the ``fundamental basis'' of long-run excess returns. To provide evidence on the sustainability of the tax planning competitive advantage, I investigate the dynamics of firms' tax positions with the method of \citet{lemmon2008back}. My analysis reveals a strong mean-reversion pattern (see Figure~\ref{f:etr}): Firms with initially low \cetr{}s soon experience increases, whereas those with high \cetr{}s tend to shift to more favorable tax conditions rapidly\footnotemark. If the advantage were sustainable, the strategy would not be easily replicated by competitors, and tax positions would separate rather than converge. Compared to \cetr{}s, pretax profit margin and sales do not exhibit rapid mean reversion.
\footnotetext{Because mean reversion implies that \cetr{} changes are partly predictable, I add lagged \dcetr{} terms to the baseline regression to isolate the unexpected component of tax planning; the \dcetr{}-\alphav{} relation still holds (Section~\ref{s:tsa}).}

Two tests built on the Tax Cuts and Jobs Act (TCJA) of 2017 support a causal interpretation: tax planning innovations create a competitive advantage. First, the cut in the statutory rate from 35\% to 21\% shrinks the savings from each dollar shielded from the IRS. As legislative events raised the probability that the reform would pass, the market expected firms whose excess returns were more sensitive to tax planning before the reform to suffer a narrowing of their competitive advantage. Consistent with this prediction, firms with stronger firm-level \dcetr{}-\alphav{} relations before TCJA experienced more negative market reactions during TCJA legislation events.

Second, the reform's international provisions target cross-border income shifting, the tax-planning channel that hinges on a firm's foreign footprint. In a difference-in-differences design, the excess return to tax planning innovation among firms most exposed to cross-border relocation erodes after 2017. Because TCJA did not directly change firms' underlying operating performance, both results indicate that the \dcetr{}-\alphav{} relation captures excess returns from tax planning innovations. They also underscore how vulnerable this competitive edge is to a single statute.

In the cross-section, I find that the competitive advantage of tax planning is stronger for firms with more opportunities for R\&D, which is notably tax-advantaged, and tighter financial constraints, consistent with the view that tax planning acts as an internal financing mechanism \citep{edwards2016financial}. I find no evidence that commonly known tax planning activities, such as purchasing tax services from auditors or using tax havens, affect the \dcetr{}-\alphav{} relation, consistent with the notion that generic tax planning knowledge does not contribute to excess economic returns \citep{stigler1963rates}. The relation also predicts more favorable future tax outcomes, such as reduced tax payments and delayed settlements with tax authorities.

This paper's design follows \citet{ball2008much}, who quantify the relative importance of earnings announcements to the stock market; here, the object of interest is the relative importance of tax planning to firm competitive strategies. Tax planning innovations generate excess returns, but the absolute and relative magnitude of this competitive advantage is modest. My paper contributes to the ongoing debate over the extent to which firms and shareholders achieve ``real gains'' from tax planning, challenges the narrative that tax planning is merely an expression of ``corporate greed,'' and shows why assessing its value implications requires appropriate proxies for economic returns.

My paper also contributes to the valuation literature by showing that investors seem to understand that nominal tax savings do not necessarily contribute to excess returns, which respond more strongly to other firm performance improvements. The mean-reverting properties of \cetr{}s help market participants forecast firm tax burdens. The moderate value implications of tax planning innovations raise doubts about the need for complex and costly forecasting methods for future ETRs.

For policymakers, my findings suggest that market forces inherently limit how much shareholders benefit from tax planning. Therefore, there may be little need for legislators to introduce complex tax codes solely to prevent firms and their shareholders from retaining ``unjust'' wealth. Implementing new tax codes could divert entrepreneurs from their core business objectives \citep{schumpeter1942capitalism} and create additional opportunities for savvy tax strategists to temporarily exploit new loopholes, undermining the original intentions of such tax reforms.

\section{Literature review and hypothesis development}

\subsection{Does tax planning create a competitive advantage?}
Whether tax planning creates a competitive advantage is contested. Practitioners and advocacy groups treat the advantage as real and substantial: advisory firms market tax planning as a source of competitive edge \citep{EY_PrivateTax_Transforming_2023,PwC_US_TechAdvantage_2025}, and critics of corporate tax avoidance argue that it boosts the after-tax profits of shareholders and widens inequality \citep{alstadsaeter2023global}. The premise common to both camps is that tax planning lets some firms earn returns their competitors cannot. Competition theory is less sure. \citet{porter2008competitive} does not count taxes among the primary forces that confer advantage, treating them instead as a cost driver and a feature of government policy, and a competitive market erodes any advantage that rivals can copy. The disagreement turns on a specific quantity: does tax planning generate \textit{excess} returns (returns above the cost of capital), or does competition erode them away?

The debate persists because the measures used to study tax planning and shareholder value cannot isolate excess returns; each common proxy answers a related but distinct question.\footnote{\citet{barth2001relevance} stressed that ``[b]ecause price levels and price change approaches address related but different questions, failure to recognize these differences could result in drawing incorrect inferences.''}

Research that regresses prices on tax planning metrics  \citep{koester2011investor} examines whether corporate tax information is integrated into firm valuation. Given market efficiency, anticipated tax planning activities, rather than tax planning innovations at the margin, may influence the results (prices lead taxes).

Another commonly used proxy is the market-to-book ratio (M2B) \citep{desai2009corporate,de2012investors,inger2014relative,drake2019does}. Like prices, M2B incorporates information that may precede tax planning measures. Moreover, it relies on accounting book values, which may introduce measurement error: \citet{fisher1983misuse} show that a change in depreciation policy can move accounting-based measures without any change in economic value. Even as pure noise, that error inflates standard errors and works against finding a relation.

Accounting rates of return such as ROA and ROE are distant from economic and excess returns \citep{penman2021connecting,green2022intangible}, and their measurement error can be directional rather than random due to accounting conservatism\footnotemark. This problem is more pronounced when tax planning's competitive advantage is moderate: a documented relation may reflect the directional error rather than a genuine advantage. \citet{gary2014tax}, for example, find that firms with lower long-run effective tax rates are more likely to rank in the top decile of five-year ROE or Tobin's q, but because both measures cannot isolate excess returns, their evidence documents an association with firm performance rather than a competitive advantage in the sense of returns above the cost of capital.

\footnotetext{ROE and ROA may decrease if a firm adopts a tax planning strategy that requires a significant upfront cost. If the firm obtains tax benefits through additional R\&D, for example, immediate expensing lowers accounting earnings and thus contemporaneous ROE or ROA, even though the strategy also lowers ETR.

Existing empirical studies hint at directional measurement errors. For example, \citet{hasan2017does} demonstrates a positive correlation between ROA and GAAP ETR, but a negative one with cash ETR. Such divergences are not predicted by existing tax planning theories. \citet{huang2022government} examines government subsidies (essentially negative corporate taxes) and finds they are associated with lower ROA but higher M2B.}

Research on \textit{future} returns examines whether tax information predicts returns, read either as a market anomaly, with a delayed price response \citep{lev2004taxable}, or as an expected return due to tax-induced systematic risk. Research on \textit{contemporaneous} returns has mixed results: \citet{demere2023tax} finds inconclusive evidence regressing buy-and-hold returns on tax expenses, while \citet{thomas2014valuation} find changes in tax expenses mostly positively associated with returns, consistent with tax expense signaling future profitability. These studies measure total rather than excess returns, and tax expense is not the same as tax planning.   %

The expected-return reading is the focus of \citet{heitzman2019industry} and \citet{goh2016effect}. \citet{heitzman2019industry} show that exposure to tax-policy risk carries a systematic risk premium across industries, while at the firm level greater tax planning is associated with lower systematic risk and thus a lower expected return. \citet{goh2016effect} measure the expected rate of return with the implied cost of capital from analyst forecasts and prices. Because they control for contemporaneous returns, their regression partials out any effect from the arrival of information regarding unanticipated tax planning innovations, the channel this paper studies.

The tax incidence literature asks who bears the corporate tax rather than whether tax planning earns excess returns. The incidence is shared among shareholders, workers, and consumers \citep{fullerton2002tax}, with a substantial portion falling on firm owners \citep[e.g.,][]{suarezserrato2016benefits}. In accounting, the implicit-tax literature describes the competitive-market form of this incidence: competition for tax-favored activities depresses their pretax returns and passes the savings to other parties \citep{guenther2023implicit,dyreng2022tax}, with mixed evidence on how much is shifted \citep{jennings2012extent,markle2020implicit}. Whether shareholders bear or retain the incidence, however, is a question of distribution, not of competitive advantage: a firm can keep its tax savings and still earn only its required return, whereas a competitive advantage requires returns above the cost of capital. Evidence on incidence therefore does not settle how much tax planning earns in excess returns.

By focusing on the relation between decreases in \cetr{}s and the \textit{contemporaneous} common equity alpha, which avoids the measurement issues of accounting-based metrics, this paper provides large-sample evidence that tax planning generates a competitive advantage. Because \alphav{} reflects excess returns from any source, other performance improvements, such as revenue growth and cost reductions, can enter the same regression as covariates, allowing the paper to weigh tax planning against them directly. This design speaks to the \textit{relative} importance of tax planning, responding to the call by \citet{hanlon2010review}, who note that ``taxes potentially affect many `real' corporate decisions but their order of importance is still an open question.''

\subsection{Hypothesis development}
Tax planning reduces a firm's cash taxes. Whether those savings become a competitive advantage, in the sense of excess returns, depends on opposing forces.

Several forces could allow some firms to turn tax planning into an advantage. First, the cash a firm keeps by lowering its taxes is a form of internal financing, which can fund positive net present value investment without raising costly external capital and should matter most for financially constrained firms \citep{edwards2016financial}. Second, tax planning can be complementary to a firm-specific resource that rivals cannot copy. A unique R\&D program, for instance, generates tax benefits, such as credits and the option to locate the resulting intangibles in low-tax jurisdictions; because the underlying resource is inimitable, the tax advantage tied to it is inimitable too \citep{hasan2021organizational}. Third, frequent changes in the tax law repeatedly reset the competition. Each new provision opens a window in which firms able to act first, such as those with larger or more capable tax functions \citep{koester2017role}, capture rents before their peers imitate them \citep{bird2018taxes,armstrong2019strategic}; because tax policy keeps changing, these first-mover rents recur rather than disappear after a single round of diffusion.

Against these potential sources of advantage, multiple forces push the competitive edge toward zero: the dissemination of tax knowledge erodes any lasting expertise edge while competition among firms using similar strategies shifts the savings to suppliers and consumers; non-tax costs reduce the net savings; the risks of tax planning raise the required return; and the government curbs widespread tactics.

\subsubsection{Dissemination of tax knowledge and competition among tax planners}
A strategy can generate excess returns when it is hard for others to replicate. For instance, patents and trademarks provide exclusive rights to certain technologies or designs, requiring other firms to pay royalties to use them. In contrast, tax planning strategies do not come with such exclusive rights granted by any institution, making them more accessible and less likely to yield unique excess returns.

Tax planning knowledge likely spreads quickly. Managers frequently acquire tax strategies by consulting external professionals, such as tax experts at law and accounting firms. These specialists often advise multiple clients simultaneously \citep{mcguire2012tax,cook2020cost}, potentially offering similar strategies to many firms, since one firm's use does not preclude another's.  Firms can also gain tax insights through ``industry gossip and clever reverse-engineering'' \citep{novack1998hustling}. \citet{gallemore2019banks} find that banks act as tax-planning intermediaries that structure and facilitate planning for their borrowers, so that a firm's cash effective tax rate falls after the firm begins borrowing from a bank whose other clients plan aggressively. This dissemination makes it hard for a firm to maintain a lasting advantage in tax expertise.

Certain tax strategies might be specific to particular industries or firms. For example, firms may influence tax legislation to favor their own industry \citep{prospectEmbodiesRepublican}, and such lobbying does lower the tax burden: \citet{richter2009lobbying} find that a one percent increase in lobbying expenditure reduces a firm's effective tax rate by roughly 0.5 to 1.6 percentage points the following year. The advantage tends to erode, however. Politicians involved in these arrangements often extract their own rents, and the firm cannot prevent industry peers from free-riding its lobbying efforts \citep{pecorino1998there}. \citet{barrios2024tax} show that some tax planning knowledge is specific to a firm's operating environment. If firm-specific tax knowledge drove much of a firm's tax planning, the excess returns from it might persist. Yet the same study finds that the knowledge transfers when one firm hires tax personnel from another, especially between firms with similar operations. Such dissemination through employee movement reduces the persistence of any competitive advantage.

When multiple firms adopt similar tax strategies, competition tends to reduce pretax cash flows. For example, if many firms invest in tax-exempt municipal bonds, increased demand would raise bond prices and lower yields. Similarly, as many firms invest in renewable energy to claim the clean-energy tax credits expanded by the Inflation Reduction Act, competition for inputs such as suitable land and grid interconnection has pushed up costs \citep{agweb2024solarlease,utilitydive2023interconnection}, while the rapid growth of wind and solar supply has led to increasing curtailment of their output \citep{eia2025curtailment}. In such scenarios, the pretax returns decrease, and the tax savings are transferred to suppliers and consumers\footnotemark \citep{scholes2014taxes,stiglitz2015economics,dyreng2022tax}.

\footnotetext{The competition among tax planners must not be confused with product market competition. In the municipal bond example, firms are competitive capital providers rather than product market competitors.}

The argument so far presumes that firms plan taxes through investment activities. Tax planning can also work through the manipulation of tax accounting figures, independent of actual investment; this form is not immune to competition either, as competitors using similar ``book-cooking'' techniques redirect their savings into better product quality or lower prices, so in equilibrium the savings again reach consumers.

Together, the dissemination of tax knowledge and competition among tax planners pass nominal savings to consumers and suppliers, eroding pretax cash flows and limiting the persistence of tax planning's benefits.

\subsubsection{Non-tax costs of tax planning}
Tax planning entails various non-tax costs. (1) Administrative expenses, such as fees for consultants and lawyers, are direct costs. (2) If tax planning involves relocating business operations abroad, adjustment costs arise. (3) Tax planning goals can clash with financial accounting objectives, creating a trade-off between minimizing taxable income and maximizing reported earnings \citep[e.g.,][]{maydew1997tax,mills1998book}. This tension is especially pronounced since discrepancies between book and tax incomes can signal aggressive tax strategies. (4) Tax planning carries the risk of enforcement actions by tax authorities \citep{zimmerman1983taxes} and potential backlash from the public \citep[e.g.,][]{davis2016socially,dyreng2016public,hasan2017does}.

\citet{desai2006corporate} and \citet{desai2009corporate} caution that tax planning might be a smokescreen for managerial rent-seeking. However, competition in the managerial labor market and shareholders' price protection can curtail such opportunistic behaviors\footnotemark \citep{ross1979disclosure}. \citet{belnap2023explaining} find that agency-cost proxies account for only 9 to 11\% of the explained variation in cash and GAAP effective tax rates.

\footnotetext{Shareholders price-protect themselves against managerial opportunism by discounting the share price accordingly. A depressed price invites disciplinary threats such as takeover; the agency cost then falls on managers rather than entirely on outside investors.}

In valuation terms, these non-tax costs reduce the net savings from tax planning innovations, and where agency issues are substantial, tax planning's NPV can turn negative.

\subsubsection{Tax planning risks}
Tax planning may increase the firm's risk exposure. (1) It raises the probability that tax authorities audit and challenge the firm, leaving the realized tax benefits uncertain \citep[e.g.,][]{zimmerman1983taxes,mills1998book}. (2) Tax planning often increases the complexity and opacity of the firm \citep{desai2006corporate}, as firms aim to conceal their tax avoidance strategies \citep{hope2013tax,balakrishnan2019tax}, thereby increasing information risk. (3) The ambiguity inherent in tax codes introduces risks regarding the legitimacy of claimed tax benefits \citep{frischmann2008economic}. (4) Tax strategies are vulnerable to changes in legislation and policies.

Should the risks associated with tax planning\footnotemark be non-diversifiable, shareholders will demand a higher required rate of return as compensation. This increase in the required return would, in turn, reduce the excess returns that can be attributed to tax planning innovations.

\footnotetext{The empirical evidence regarding the risks associated with tax planning is mixed. \citet{hasan2014beauty} report that firms with lower ETRs face higher interest rates on bank loans. By contrast, \citet{dyreng2025endogeneity} argue that adjusting for prior accounting losses nullifies the effect observed by \citet{hasan2014beauty}, suggesting that recent poor economic performance, rather than deliberate tax avoidance, drives the relation between low Cash ETR and higher loan spreads. \citet{guenther2017tax} also find no relation between proxies for tax avoidance and either future tax rate volatility or overall firm risk.}

\subsubsection{Government intervention}
Governments are motivated to curb prevalent tax avoidance tactics, both to secure revenue and to address concerns over unfair tax burdens. For example, the legislators of the Tax Reform Act of 1986 stated that the reform aims to ``[reduce] the number of economically healthy income-earning individuals and corporations who ... escape taxation altogether'' \citep{auerbach1997economic}. Similarly, the TCJA of 2017 introduced measures such as the Base-Erosion and Anti-Abuse Tax (BEAT) and the Global Intangible Low-Taxed Income (GILTI) provision. BEAT restricts the ability of firms to make deductible payments to affiliates in low-tax areas, while GILTI sets a minimum tax on certain foreign incomes. The acronyms of these provisions subtly hint at the legislative stance on tax avoidance and their intended goals. If implemented effectively, these government interventions could lessen the longevity of tax strategies, thereby reducing the excess returns they generate.

\subsubsection{Conceptual hypotheses}\label{s:conceptual}
The forces above work in opposite directions. Tax planning can generate excess returns through internal financing, complementarity with inimitable resources, and first-mover rents, while the dissemination of tax knowledge and competition among tax planners, non-tax costs, risk, and government intervention work to compete those returns away. Because either set of forces can dominate, the competitive advantage of tax planning raises three empirical questions: whether it exists, how large it is relative to other value-creation strategies, and whether it persists. I state the corresponding conceptual hypotheses in null form:
\par\vspace{10pt}
{\setstretch{1}\selectfont\noindent
\textit{H1 (existence): Firm-level tax planning innovations do not generate excess shareholder returns.}\\[6pt]
\textit{H2 (relative importance): Firm-level tax planning innovations contribute no more to excess shareholder returns than other value-creation strategies.}\\[6pt]
\textit{H3 (persistence): The competitive advantage from firm-level tax planning innovations is not durable, in that firms do not maintain the tax positions that would sustain it.}\par}

Although tax planning may not directly generate excess returns, it remains a vital part of corporate strategy. Consider a \textit{competitive} equilibrium in which identical firms adopt the same optimal tax strategy, and thus none earns excess returns. A firm that abandoned the strategy would manage its costs less efficiently and be at a competitive disadvantage, so the strategy is effective in the sense of maximizing after-tax returns \citep{scholes2014taxes,schwab2022effective}. By contrast, a competitive advantage requires excess returns that only inimitable tax planning can earn. This paper examines that distinct concept, the competitive advantage of tax planning; it does not claim that tax planning is unimportant.

\section{Variables, data, and summary statistics} \label{sec:datasum}

\subsection{Variables}\label{subsec:var}

The dependent variable in my analyses is the firm-year level equity alpha (\alphav{}), which avoids the measurement error in return metrics based on book values. I estimate it as the intercept from regressing a firm's weekly returns on the Fama-French three factors plus momentum \citep{carhart1997persistence}.\footnote{The Online Appendix reports the \dcetr{}-\alphav{} relation with \alphav{} estimated under alternative asset-pricing models, including the market model and the three-factor model (Table \ref{t:a2_alt_alpha}).} \alphav{} is thus the firm's excess return, earned above its required rate of return.

The key independent variable, \dcetr{}, is the year-over-year net decrease in a firm's cash effective tax rate (\cetr{}): $\dcetr_{t}\equiv \cetr_{t-1}-\cetr_{t}$. A positive \dcetr{} indicates a decline in the cash tax burden; a negative \dcetr{} indicates an increase. For example, a firm that shifts a profitable patent to a low-tax subsidiary and routes the resulting royalties through that subsidiary might cut its \cetr{} from 28\% to 22\%. If shareholders did not anticipate the restructuring, this six-percentage-point decline is unexpected tax planning, recorded as a \dcetr{} of 0.06. The measure is symmetric: a firm that loses a favorable ruling or lets a tax credit lapse sees its \cetr{} rise and its \dcetr{} turn negative. \dcetr{} proxies for an innovation in tax planning, the unexpected component of a firm's tax-planning activity; in the time-series sense, an innovation is the difference between an observed value and its best prediction. This proxy is clean if \cetr{} follows a random walk after partialling out other covariates, so that the first difference isolates the unanticipated change.\footnote{Section \ref{s:tsa} shows that \cetr{} mean-reverts rather than following a pure random walk. Panel B of Table \ref{t:main_new} adds lagged \dcetr{} terms to the baseline regression to absorb the predictable part, and the \dcetr{}-\alphav{} relation continues to hold.}

My analysis includes both short-run (one-year) and long-run (three-year and five-year) \cetr{}s because they may convey different information regarding tax planning \citep{dyreng2008long}. \cetr{}s are bounded between zero and one. \dcetr{}s are calculated without overlapping the windows if long-run \cetr{}s are used\footnotemark. \citet{schwab2022determines} argue that ETRs above 40\% or below 5\% are shaped largely by factors unrelated to a firm's tax practices. Because a \cetr{} change beyond 35 percentage points must involve a rate outside this 5\%-to-40\% band, I drop \dcetr{} observations beyond $\pm$35\%.

\footnotetext{For example, the decreases in the three-year cash ETRs (\dcetr[3]) in the fiscal year 2017 are the three-year \cetr{}s during the fiscal year 2012 to 2014 minus the three-year \cetr{}s based on the fiscal year 2015 to 2017.}

The cash effective tax rate is not a perfect measure of tax planning activities but captures their real cash implications. Other measures may incorporate discretionary managerial decisions or reflect only a subset of the broader concept of tax planning. The GAAP effective tax rate, by contrast, includes discretionary managerial estimates such as valuation allowances and their reversals, which may respond to financial-reporting incentives rather than tax planning. Similarly, the temporary book-tax difference moves with both accrual and real earnings management. Uncertain tax benefits are associated with risky tax positions, which differ from tax planning. Nonetheless, I re-estimate the main relation with alternative measures; the Online Appendix discusses the choice and reports results consistent with the arguments above (Table \ref{t:a1_alttpi}).

Control variables include stock volatility ($VOL$) and coefficient of variance of sales ($CVSale$) to account for risk exposure. Firm size ($Size$), sales growth ($Growth$), and before-tax operating earnings margin ($BTPM$) \citep{ball2022earnings}
collectively control for the pretax performance.\footnote{\citet{thomas2014valuation} argue that tax expenses can proxy for profitability, suggesting that simultaneous performance improvements raise both tax expenses and returns, creating correlated omitted variable bias. Controlling for pretax performance mitigates this bias but also absorbs part of the variation of interest, since competition among tax planners tends to lower pretax returns. However, existing research suggests that the ``proxy-for-profitability'' role generally outweighs the competition among tax planners \citep[e.g.,][]{edwards2021decreasing}. Moreover, because competitive equilibrium takes time to form, the competition channel should survive controls for contemporaneous pretax performance.} Because pretax income is the denominator of \cetr{}, these performance controls also absorb mechanical movements in the rate that come from profitability rather than tax planning. To isolate ETR determinants not related to tax planning, I incorporate a comprehensive set of controls, such as goodwill impairment ($GDWL$); the level ($NOLCF$), the change ($\Delta NOLCF$), and the indicator for net operating-losses-carry-forward ($INOLCF$) \citep{schwab2022determines}, which \citet{christensen2022low} show drive most low effective tax rates; and the exercise of options granted to managers (\(OPTEXD\)) \citep{nissim2023normal}.\footnote{Instead of estimating unexpected tax planning in two steps by regressing \cetr{} on its determinants and then using the residual as the regressor, I include the determinants of \cetr{} directly in a single regression, the approach recommended by \citet{chen2018incorrect}, who show that the two-step procedure can produce biased coefficients and incorrect inferences.} Additional ``routine variables'' include the level of accrual ($Accrual$) to control for earnings management that affects the denominator of ETRs (i.e., pre-tax incomes), institutional ownership ratio ($InstOwn$) to account for potential agency issues, and the leverage ratio ($Leverage$) and its changes ($\Delta Leverage$) to adjust for capital structure. Details of all variables are in the Appendix.

\subsection{Sample and Data}
The sample period runs from fiscal year 1993 to 2022, though it is shorter when \dcetr{} is based on the five-year window.
I require observations to have well-defined \cetr{}s, meaning that both cash taxes paid and pretax income are positive, which excludes loss firms. Following \citet{dyreng2008long}, I exclude firms with ``LP'' or ``TRUST'' in their names and those with six-digit CUSIPs ending in ``Y'' or ``Z.'' I also exclude firms in the ``Banking, Insurance, Real Estate, Trading'' sector, those without a clear Fama-French 30 industry classification (codes 29 and 30), and those in public administration (SIC codes beginning with 9). To calculate \alphav{}, I keep firm-years with at least 26 weekly return observations.

Firm fundamentals are from Compustat and returns from CRSP. For the cross-sectional tests, tax fees paid to auditors are from Audit Analytics.
The sample selection yields 42,289, 37,350, and 25,639 observations with all control variables available for the one-, three-, and five-year measurement windows, respectively.

\subsection{Summary statistics}
Table \ref{t:stat} presents summary statistics for the one-, three-, and five-year measurement windows. \alphav{} is ten basis points on average. The small magnitude is consistent with \citet{kothari2007econometrics}, who estimate the annual expected return at approximately 12\% to 13\%, indicating that most of the realized return is expected. The positive sign reflects innovations and economic growth. The mean \dcetr{} is $-0.004$, $-0.002$, and $0.008$ for the one-, three-, and five-year measures. The positive five-year mean reflects a net decrease in the cash tax rate over longer horizons, consistent with the documented decline in corporate effective tax rates \citep{dyreng2017changes,zucman2014taxing,edwards2021decreasing}.

\section{Empirical analysis} \label{sec:Empirical}

\subsection{Tax planning innovation and excess returns}
I first regress \alphav{} on \dcetr{}s. \dcetr{}s capture unexpected tax planning, and \alphav{} captures the excess returns in response. Eq. \ref{emodel:1} summarizes the model:
\begin{equation}
    \small
    \label{emodel:1}
    \alphav_{i,t}=\alpha+\beta \dcetr[n]_{i,t}+\sum \mathbf{\Lambda}\times\mathbf{Controls_{i,t}}+\sum FE
\end{equation}
where \(n\) stands for the length of the \dcetr{} measurement window, which is one, three, or five years. The coefficient of interest is \(\beta\). This base model is an association-study specification, enabling comparison among the factors influencing \alphav{}.

I measure most control variables over the same period as \dcetr{}s, except those that capture point-in-time firm characteristics. These point-in-time variables are $Leverage$, $InstOwn$, and the level ($NOLCF$) and indicator ($INOLCF$) of net operating loss carryforwards. $Accrual$ is measured over a one-year window to reflect recent accounting practices. I examine variation within industries (firms) using industry (firm) fixed effects, which absorb the component of a firm's tax position common to its industry. The coefficient on \dcetr{} therefore reflects a firm's unexpected tax planning relative to its industry peers, not industry-wide differences in tax strategy.\footnote{\citet{heitzman2019industry} show that industry-level tax planning carries a systematic risk premium, whereas firm-specific tax planning carries low systematic risk. Absorbing the industry component therefore leaves firm-level excess returns, not a premium for non-diversifiable tax risk.}

Panel A of Table \ref{t:main_new} presents the results using a one-year measurement window. \dcetr[1] has a significant positive relation with \alphav{} across all specifications. The results are consistent with tax planning innovations providing excess returns. Given that \alphav{} is based on weekly returns, the coefficients translate into 14 to 17 basis points of annualized excess returns for a one-percentage-point decrease in \cetr{}\footnotemark. Panel B re-estimates this baseline with three lags of \dcetr{} added to absorb the anticipated component of tax planning; Section \ref{s:tsa} discusses it alongside the dynamics of \cetr{}s.

\footnotetext{Using the coefficient in column (2) as an example, the annualized excess return for a one-percentage-point decrease in tax burden is \((1\%)0.0027\times 100\times 52\approx 14(bps)\). }

The economic magnitude of the association is noticeable but moderate. To illustrate, consider a basic perpetuity model where a firm with pretax cash flows $E$, the required rate of return $r$, and effective tax rate $\tau$ operates perpetually without leverage. Assuming these parameters remain constant, the firm's value is $p=\frac{E(1-\tau)}{r}.$ If the firm permanently shifts the ETR from $\tau_0$ to $\tau_1$ holding everything else constant, the percentage change in firm value is $\frac{p_1 - p_0}{p_0}=\frac{\tau_0-\tau_1}{1-\tau_0}.$ Because the ETR lies between zero and one, the denominator is less than one. Therefore, the percentage increases in firm value are at least as large as the absolute reductions in the ETR (i.e., $\tau_0-\tau_1$). The discrepancy between this theoretical benchmark and the observed \dcetr{}-\alphav{} correlation suggests that the competitive advantage from tax planning innovations is reduced by decreased pretax returns, non-tax costs, the lack of persistence, and increased risk exposures.

Figure \ref{fig:timetrend} illustrates the \dcetr{}-\alphav{} relation on a yearly basis. The relation holds across most years in the sample, suggesting it is not merely a consequence of the large sample size, and shows no apparent time trend.
Figure \ref{fig:bin} provides the binned scatterplots of the \dcetr{}-\alphav{} relation, which reveal no significant non-linearity.

The measurement window matters because longer- and shorter-run \cetr{}s convey different tax-planning information \textit{ex ante}. A long-run \cetr{} better captures persistent strategies \citep{dyreng2008long}, but, being backward-looking relative to the one-year \alphav{} window, it also carries stale information that biases against finding a relation. In Panel C of Table \ref{t:main_new}, the \dcetr{}-\alphav{} relation strengthens from the one- to the three-year window and then weakens at the five-year window, and the R-squared falls as the window lengthens. When the three window measures are stacked in a single regression, \dcetr[1] and \dcetr[3] subsume the effect of \dcetr[5] (Table \ref{t:stack} of the Online Appendix). Subsequent analyses therefore use the one- and three-year windows.

\subsection{The relative importance of tax planning innovations}
\subsubsection{Comparison of the factor loading on \alphav{}}
The findings thus far suggest that the absolute competitive advantage from tax planning innovation is moderate. I therefore examine its importance relative to other performance enhancements, beginning with horserace regressions. In Table \ref{t:horserace1}, I reassess Eq. \ref{emodel:1} with all variables standardized, so the coefficient magnitudes are directly interpretable as the effect of a one-standard-deviation shift in the regressor on \alphav{}. The covariates include all the earlier control variables plus measures of cost-cutting strategies, namely reductions in COGS, SG\&A, and interest expenses. To capture the investment components within these line items, I also control for R\&D and marketing expenses. I further include the change in the economic value of a firm's innovation \citep{kogan2017technological}. In Panel A, the other performance measures show weaker statistical power under the three-year measurement window (columns (2) and (4)), possibly because the market incorporates information about them more swiftly than about tax planning innovations. Because a three-year window could exaggerate the importance of tax planning innovations, my interpretation of relative importance focuses on the one-year window.

Columns (1) and (3) of Panel A show that \dcetr{} has the smallest effect among all covariates, markedly weaker than sales growth, patent-based innovation, reductions in COGS, and decreases in SG\&A (Panel (a) of Figure \ref{fig:horserace}). \citet{breuer2024using} argue, however, that in the presence of fixed effects the economic significance should be assessed using each variable's standard deviation within those fixed effects. Accordingly, Panel B of Table \ref{t:horserace1} reports this ``within fixed-effects'' variation. Columns (1) and (2) report the residual standard deviations after partialling out the fixed effects, Columns (3) and (4) the resulting economic significance, and Columns (5) and (6) the corresponding 95\% confidence intervals. \dcetr{} has a considerable amount of variation within industry or firm fixed effects, while $BTPM$ varies far less, reflecting the difficulty of raising prices or lowering per-unit costs within a given firm or industry. Evaluated within fixed effects over the one-year window, the economic significance of tax planning is comparable to that of most other channels and far below that of sales growth (Panel (b) of Figure \ref{fig:horserace}). This comparability owes to the wide dispersion of \dcetr{} within industry and firm fixed effects, part of which is transitory and fast-reverting (Section \ref{s:tsa}) and therefore exaggerates the economic significance of tax planning.

I caution that the interpretation using ``one standard deviation change'' assumes that such changes are equivalently probable across different variables. The ensuing variance decomposition tests complement the analysis by not relying on this assumption.

\subsubsection{Comparison of the abilities to explain variation in \alphav{}}
Table \ref{t:ancova} presents the results of variance decomposition of \alphav{}. Each column represents a specification with \alphav{} as the dependent variable, while each row denotes a (set of) regressor(s). The last row reports the R-squared of a given specification. Except for the last row, each cell's number denotes the partial sum of squares explained by the corresponding variable or set of variables, scaled by the total variation explained by the model. Therefore, the numbers for all the regressors in a column sum to one.

Table \ref{t:ancova} indicates that across varied specifications, tax planning accounts for the least variation in \alphav{} relative to other revenue-increasing, cost-cutting, and innovation measures (Figure \ref{fig:ancova} plots the shares in column (8)). Sales growth alone explains more than seven times the \alphav{} variation attributable to tax planning. Tax planning is even less impactful than reducing interest expenses, despite the difficulty of adjusting capital structures \citep[e.g.,][]{flannery2006partial,lemmon2008back}. Taking the results together, tax planning is not a major driver of competitive advantage.

\subsection{The dynamics of effective tax rates} \label{s:tsa}

Given that tax planning innovations result in only marginal excess returns, firms may not maintain costly and easily replicable tax strategies in the long run. I apply the method of \citet{lemmon2008back} to investigate the dynamics of \cetr{}s and compare them with those of $BTPM$ and sales. Figure \ref{f:etr} illustrates the residual dynamics of these variables after partialling out variations from control variables and fixed effects\footnotemark. The figure reveals a large initial disparity in \cetr{} residuals across the portfolios. However, firms with low initial \cetr{}s then experience a rapid increase, consistent with a lack of commitment to maintaining their tax strategies. Conversely, firms with high initial \cetr{}s shed these unfavorable rates just as quickly. The average tax burdens across all portfolios converge within fifteen years.

\footnotetext{I form the portfolios separately for each variable. In each formation year, I rank all firms on the variable's residual, assign them to high, mid-high, mid-low, and low portfolios, and follow these fixed portfolios over the next fifteen years. Pooling the windows across all formation years, I average each portfolio's residual at every year relative to formation. The solid lines in Figure \ref{f:etr} trace these averages, with year zero marking formation and the shaded areas marking the 95\% confidence intervals. Figure \ref{f:oa_levels} in the Online Appendix applies the same procedure to the unadjusted values.}

To mitigate survivorship bias, I follow \citet{lemmon2008back} and form the portfolios on two samples. A ``survivor'' sample keeps firms with a long enough history to be followed throughout the window, while a full sample imposes no such requirement and admits more firms that enter or exit within the window, including those whose tax-rate series are interrupted by loss years. Ex ante, the direction of the bias is unclear. If the surviving firms are the established ones that hold their tax positions longest, the survivor sample understates convergence, whereas if the firms that exit retain their advantageous positions until acquisition, excluding them overstates it. The two samples give the same answer. The portfolios converge within a similar time frame in both samples (Figure \ref{f:etr_all} in the Online Appendix).

A natural concern is that the convergence in Figure \ref{f:etr} reflects transitory components of cash tax rates rather than the erosion of a competitive advantage. A one-time restructuring or acquisition, for example, can push a firm's \cetr{} far from its norm for a single year before it reverts, generating mean reversion unrelated to competition among tax planners. The procedure of \citet{lemmon2008back} addresses this concern before the portfolios are formed. Figure \ref{f:etr} plots the residual of \cetr{} after partialling out the control variables and fixed effects, which absorb the most common, well-documented transitory and event-driven movements in the rate. The residual rate converges nonetheless. Longer measurement windows reinforce the point, because the three- and five-year measures average cash taxes and pretax income across periods and smooth short-lived fluctuations in the rate. Finally, the extent of convergence is itself informative. A durable competitive advantage would keep low-tax firms ahead and prevent their rates from meeting those of their peers, yet the portfolios converge to almost the same rate within fifteen years, consistent with an advantage that competition erodes.

Unlike \cetr{}s, the other performance metrics ($BTPM$ and sales) do not show strong convergence either in levels (Figure \ref{f:oa_levels}) or residuals (Figure \ref{f:etr}).

The results contrast with \citet{kim2019quickly}, who argue that different non-tax costs lead to different optimal tax strategies in equilibrium.\footnote{Reaching an optimal tax level reflects efficient planning given a firm's non-tax costs, but it need not confer a competitive advantage, because in a competitive equilibrium, efficient planning still earns no excess returns.} By applying a more dynamic approach over a longer time window, I show that firms tend to converge toward similar tax positions over time, supporting the idea that tax planning offers a limited competitive advantage. Consistent with \citet{guenther2017tax}, firms with low \cetr{}s generally remain within the low-tax group. However, my analysis indicates a gradual decrease in the average tax burden across groups over time.

The convergence of \cetr{} residuals in Figure \ref{f:etr} resembles an autoregressive process, suggesting that historical \cetr{}s help predict future changes in \cetr{}s.\footnote{This paper does not argue that \cetr{}s follow a pure random walk. The empirical design accommodates other time-series processes by incorporating determinants of the expected tax position, fixed effects, and historical \cetr{}s. After the expected components are accounted for, including any drift absorbed by the fixed effects, \dcetr{} reasonably captures the surprise, or the ``tax planning innovation.''} Given market efficiency, using \alphav{} as the dependent variable ensures that any predicted component in \dcetr{} does not qualitatively affect the main conclusions. To examine the attenuation from this predictable component, I estimate the dynamics of \dcetr{} using the Arellano-Bond method \citep{bond2002dynamic,wintoki2012endogeneity}. Table \ref{t:dcetr_dyn} in the Online Appendix shows that \dcetr{} is mean-reverting, with lagged \dcetr{}s negatively associated with current \dcetr{}. Because part of \dcetr{} is anticipated, I re-estimate the baseline relation controlling for its first three lags (Panel B of Table \ref{t:main_new}). The \dcetr{} loading rises modestly in columns (5) and (6) once the anticipated component is absorbed, consistent with a small attenuation correction. The inclusion of lag terms does not alter the conclusion that tax planning innovations are of relatively low importance compared to other competitive advantages.

\section{Additional tests} \label{sec:add}

\subsection{Identification} \label{s:endo}
\subsubsection{Market reactions to the reduced tax planning benefits}
Firm performance might simultaneously affect \dcetr{} and \alphav{}. To address this concern, I apply an event study that exploits the significant reduction in the statutory rate introduced by TCJA. Reducing the federal corporate tax rate from 35\% to 21\%, the 2017 reform represents the largest cut in corporate statutory rates since the availability of tax cash flow data. The swift legislative process meant that many of TCJA's facets took managers by surprise, with little time for anticipation. Importantly, TCJA did not directly affect firm performance.

Specifically, I examine whether the market reactions to TCJA legislation events vary in the cross-section with the \textit{firm-level} \dcetr{}-\alphav{} relation prior to TCJA. The rationale is that the decrease in the statutory rate diminishes the tax savings for each dollar a firm can shield from the IRS.\footnote{For instance, transferring one dollar to an income category previously taxed at 12.5\% saved \$(35\%-12.5\%)=\$0.225 before TCJA, compared to \$(21\%-12.5\%)=\$0.085 after.} Hence, TCJA might relatively decrease the equity values of the firms whose excess returns are more sensitive to tax planning.\footnote{This prediction applies to tax planning that converts income from one type to another or from one pocket to another, but not necessarily from one period to another. Intertemporal tax planning shifts tax payments across periods by deferring or accelerating them. Deferral is unlikely to be a strong source of the competitive advantage before the reform, because with the tax rate fixed it saves only the time value of money on the deferred tax, which was small in the low-interest environment. The market may still react more favorably around the reform both to firms that can defer income into the lower-rate years and to firms whose net deferred tax liabilities the rate cut revalues downward. \citet{lynch2026earnings} find that firms did shift income across tax years around the reform, though this response arbitrages the one-time rate cut rather than exploiting deferral itself. Either way, this channel biases against the negative reaction the test finds rather than producing it.}

I follow \citet{gaertner2020making} in selecting significant TCJA event dates based on spikes in the Google Trends index for ``tax reform.'' For each event, I compute the three-day cumulative abnormal returns (CAR) and aggregate them to assess the overall market reaction to the TCJA legislation events. I then regress the aggregate CAR on the firm-level \dcetr{}-\alphav{} association prior to TCJA. Specifically, I estimate the \dcetr{}-\alphav{} relation (denoted as DTAR) for firms with at least 15 observations in the time series to ensure adequate degrees of freedom in the presence of control variables. Consistent with my main tests, I exclude firms with absolute changes in cash ETRs greater than 35\%.

Table \ref{t:event} reports the event study results. Consistent with TCJA decreasing the marginal benefits of tax planning innovations, firms with stronger \dcetr{}-\alphav{} relations before TCJA (i.e., higher DTAR) experienced more negative market reactions during TCJA legislation events. The results are robust to the inclusion of control variables pre- or post-TCJA (i.e., control variables measured in 2016 or 2018). These findings suggest that the \dcetr{}-\alphav{} correlation captures excess returns from tax planning innovations rather than changes in underlying performance. Column (5) adds the levels of \cetr{}s over various horizons as controls, the intensive margin of tax planning that prior work relates to TCJA market reactions \citep{wagner2020tax}. DTAR stays significant while the CETR levels do not, so the firm-level competitive-advantage measure subsumes the tax-avoidance level in explaining the market reaction. The findings also show that such a competitive edge is vulnerable to legislative events.

\subsubsection{The international provisions and cross-border relocation}
Beyond the rate cut, a narrower set of the TCJA's provisions bears on the shifting of income across borders, and on the firms that pursue it. The reform layered several provisions onto the new territorial regime. A minimum tax on global intangible low-taxed income (GILTI) reaches income booked in low-tax foreign subsidiaries; a deduction for foreign-derived intangible income (FDII) rewards export income from intangibles held in the United States; and a base-erosion and anti-abuse tax (BEAT) falls on deductible payments to foreign affiliates.\footnote{GILTI taxes the share of a controlled foreign corporation's income above a ten percent return on its tangible assets, net of a partial foreign tax credit; FDII applies a reduced rate to the analogous excess return on a domestic firm's export income; BEAT imposes a minimum tax on large firms' deductible payments to foreign affiliates. The participation exemption simultaneously moved the United States from a worldwide toward a territorial system.} Congress designed the package to keep highly mobile intangible income from escaping U.S. taxation and to curb the principal means by which firms shift profits abroad. The provisions thus single out cross-border relocation, the one tax-planning channel that depends on a firm's foreign footprint. I use this targeting to implement a difference-in-differences design, hypothesizing that the unexpected tax savings from relocation contribute less to excess returns after 2017 among the firms most exposed to foreign operations.

Eq. \ref{emodel:did} summarizes the difference-in-differences model:
\begin{equation}
    \small
    \label{emodel:did}
    \begin{split}
    &\alphav_{i,t}=\alpha+\beta_1 \dcetr_{i,t}+\beta_2 FSale_i+\beta_3\, \dcetr_{i,t}\times FSale_i+\beta_4\, \dcetr_{i,t}\times Post_t\\
    &+\beta_5\, FSale_i\times Post_t+\beta_6\, \dcetr_{i,t}\times FSale_i\times Post_t+\sum \mathbf{\Lambda}\times\mathbf{Controls_{i,t}}+\sum FE,
    \end{split}
\end{equation}
where \(FSale_i\) is firm \(i\)'s ratio of foreign to total sales in fiscal 2016 and \(Post_t\) indicates fiscal years after 2017, whose main effect is absorbed by the year fixed effects. The controls and fixed effects are those of Eq. \ref{emodel:1}. The coefficient of interest is \(\beta_6\). A negative loading means that the excess returns to a given tax planning innovation fall after the reform for the firms most reliant on relocating income abroad, relative to control firms. Table \ref{t:did} reports the estimate over the fiscal 2014--2021 sample, together with a shorter window ending in 2020 that omits the pandemic-affected 2021. I measure exposure continuously rather than as a binary treated-versus-control split. A continuous measure imposes no arbitrary threshold, uses the full range of foreign reliance, and lets the data show how the \dcetr{}-\alphav{} relation weakens across that range.\footnote{Identifying the per-unit effect of a continuous treatment requires a stronger assumption than a binary treatment does. A standard difference-in-differences assumes that, absent the reform, the treated and control groups would on average have followed the same trend. \citet{callaway2024difference} show that a continuous treatment requires this to hold not between two groups but at every level of exposure. Neither form is testable, because both concern how firms would have behaved without the reform. The absence of a detectable differential pre-trend before 2017, visible in Figure \ref{fig:tcja}, nonetheless makes the assumption more plausible.} The Online Appendix confirms that the conclusion does not depend on this choice. A conventional binary treatment keeps the negative sign and is significant under the sharper high-versus-low-exposure split (Table \ref{t:did_binary}), the estimated effect grows with foreign exposure across bins (Table \ref{t:did_binned}), and it persists when the post-reform trend is allowed to vary with the characteristics most likely to confound it (Table \ref{t:did_conditional}).

The results indicate that before the reform, the firms most exposed to cross-border relocation earned a stronger excess return from a given tax planning innovation, as the positive interaction of \dcetr{} with foreign-sales intensity shows. After 2017 those excess returns reverse. The triple interaction is negative and significant across both post windows and under both industry and firm fixed effects. Figure \ref{fig:tcja} traces the change year by year. The interaction of tax planning with foreign exposure is flat through 2016, then declines steadily after the reform. A joint test does not reject the null that the pre-2017 interactions are zero (\(F=1.86\), \(p=0.16\)), so the decline tracks the reform rather than a pre-existing trend. A single change in the tax law was enough to undo the edge. A tax planning competitive advantage that a statute can undo is not a durable one.

\subsection{Potential determinants of the \dcetr{}-\alphav{} relation}

\subsubsection{Availability of tax planning projects}
Tax planning often requires investments, such as R\&D (to qualify for tax credits). However, firms' access to tax-advantaged investments varies. Firms that would have pursued investments regardless of tax benefits receive the tax benefits as incidental windfalls. In contrast, firms undertaking projects that only become profitable after considering tax benefits must accept the corresponding lower pretax returns. Firms may also face entry barriers to tax-favored industries, incurring higher real costs of tax planning.

To proxy the availability of tax planning projects, I interact changes in R\&D intensity ($\Delta R\&DINT$) with \dcetr{} in Model \ref{emodel:1}, given R\&D's substantial role in explaining variation in ETRs\footnotemark. Panel A of Table \ref{t:cs1} shows that firms with more R\&D have a more pronounced \dcetr{}-\alphav{} relation, consistent with greater access to tax planning projects raising the excess returns from tax planning innovations.

\footnotetext{\citet{belnap2023explaining} show that R\&D by itself accounts for 19\% (14\%) of the explained variation in cash (GAAP) ETRs.}

\subsubsection{Generic tax planning knowledge}
Superior knowledge of profitable opportunities leads to excess returns \citep{stigler1963rates}. Yet, common tax planning strategies, such as income shifting and auditor-provided tax services, are broadly adopted and unlikely to outperform average tax strategies.

Panels B to D in Table \ref{t:cs1} examine three broadly adopted strategies. Panel B uses the change in the foreign sales ratio (\(\Delta FS\)) as a proxy for income shifting to low-tax jurisdictions. Panel C uses newly established tax-haven operations in the past three years ($NewHaven$). These panels provide no statistically significant evidence that income shifting strengthens the \dcetr{}-\alphav{} correlation. Panel D uses the level of tax fees paid to the auditor as a proxy for auditor-provided tax services. There is no evidence that, on average, auditor-provided tax services alter the \dcetr{}-\alphav{} correlation.

\subsubsection{Financial constraints}
Tax planning is a means of internal financing. In equilibrium, the marginal cost of tax planning should equal the marginal cost of external financing \citep{edwards2016financial}. Tax planning innovations, by reducing the marginal cost of tax planning, are thus expected to generate higher excess returns for firms facing a greater marginal cost of external financing.

Panel E of Table \ref{t:cs1} uses the decile ranking of the Kaplan-\allowbreak Zingales (KZ) index (\textit{KZIndex}) as the measure of external financing constraints on new investments. A higher \textit{KZIndex} indicates tighter constraints. Consistent with the predictions, the \dcetr{}-\alphav{} correlation is more positive among firms that are more financially constrained.

\subsection{Robustness}
\subsubsection{Performance-driven convergence}
A firm's ETR responds to its performance, not only to its tax planning. When income rises without additional tax planning, each added dollar is taxed at the statutory rate, so the ETR drifts toward that rate, an income effect that can bias the \dcetr{}-\alphav{} relation \citep{henry2019relation}. The direction of the bias depends on the starting ETR. For an ascending firm, whose ETR begins below the statutory rate, improving performance raises the ETR rather than lowering it, so the income effect works against the relation. Table \ref{t:ascend} in the Online Appendix re-estimates the \dcetr{}-\alphav{} relation among ascending firms, and the relation still holds.

\subsubsection{Future profitability}

Tax expense signals future profitability \citep{thomas2014valuation}, a correlated omitted variable in the \dcetr{}-\alphav{} relation. All specifications already control for proxies of anticipated profitability (current sales, sales growth, and pretax profit margins); adding their forward terms for up to three years leaves the baseline relation robust despite the smaller sample (Table \ref{t:fwd_profit} in the Online Appendix).

\subsubsection{Financial constraints}
The interaction test in Panel E of Table \ref{t:cs1} shows the \dcetr{}-\alphav{} relation is stronger among financially constrained firms. There the stand-alone \dcetr{} coefficient weakens because the interaction term, highly collinear with \dcetr{}, inflates its standard error. This collinearity does not mean the baseline relation depends on financial constraints. Re-estimating the relation with an indicator for each KZ-index decile leaves the \dcetr{} loading positive and significant across all six specifications (Table \ref{t:kz_robust} in the Online Appendix). The excess returns to tax planning are therefore not an artifact of financial constraints.

\subsubsection{Effective tax planning}
As Section \ref{s:conceptual} establishes, effective tax planning maximizes a firm's after-tax returns, whereas a competitive advantage requires the excess returns that only inimitable tax planning can earn; the two need not coincide. To what extent the \dcetr{}-\alphav{} relation also captures effective tax planning is therefore an empirical question. Following \citet{schwab2022effective}, Table \ref{t:cs_etp} in the Online Appendix suggests that the two concepts overlap. A stronger firm-level \dcetr{}-\alphav{} relation predicts lower cash taxes paid over the following three years and a delay in settlements with tax authorities. The \dcetr{}-\alphav{} relation is also easier to compute than the effective tax planning measure.

\section{Conclusion} \label{sec:conclusion}

This study documents a positive relation between net decreases in cash effective tax rates and contemporaneous common stock alpha, indicating that tax planning leads to excess returns and thereby confers a competitive advantage. A comparative ``horserace'' regression and an analysis of covariance further show that while tax planning innovations yield excess returns, these returns are relatively moderate in scale. The advantage is also transitory, as firms do not maintain the tax positions that would sustain it.

Exploiting a large statutory rate change introduced by the Tax Cuts and Jobs Act, which reduces the benefits of tax planning, I document that firms with a stronger relation between tax planning and excess returns experienced more negative market reactions during the reform's legislation events. This finding suggests that the relation is not merely a byproduct of contemporaneous performance improvements, and that regulatory changes can diminish tax planning advantages. A complementary difference-in-differences design built on the reform's international provisions reinforces these conclusions. The excess-return premium to tax planning among firms most exposed to cross-border income shifting erodes after 2017.

I caveat the reader that interpreting the net decrease in the cash effective tax rate as a tax planning innovation hinges on the specification partialling out the anticipated part of the rate change, leaving the unexpected component in the residual. Any anticipated part that survives is already impounded in prices under market efficiency and would attenuate the documented relations rather than create them. Interpreting the relative importance of this advantage further assumes the market prices firm performance and tax planning with similar efficiency, an under-explored question that merits further investigation. I also do not directly test the dissemination of tax knowledge. Because tax knowledge spans many industries, the scope of competition among tax planners is difficult to define.

My paper suggests that both market competition and government intervention can curtail the competitive advantage of tax planning, even as competition encourages tax planning itself. It has implications for managers who use tax planning to increase shareholder value, as well as regulators who intend to use tax policies to induce socially desirable activities rather than creating shareholder windfalls. The results also imply that effective tax rate estimations may not significantly affect firm valuations. Future research could investigate whether the shareholder excess returns from tax planning detrimentally affect other stakeholders, or explore the roles of tax forecasts in analyst reports.

\pagebreak \newpage
\singlespacing
\normalsize
\begin{appendices}
\renewcommand{\thetable}{A\arabic{table}}
\renewcommand{\thefigure}{A\arabic{figure}}
\section*{Appendix: Variable Definitions}
\phantomsection\label{sec:appendixa}
\addcontentsline{toc}{section}{Appendix}

\begin{table}[H]
\footnotesize
\label{VarDef}
\begin{tabular}{@{}>{\raggedleft\arraybackslash}p{0.16\textwidth} p{0.80\textwidth}@{}}
\toprule
\hline
Variable                & Definition \\ \hline
\multicolumn{2}{l}{\textit{Tax planning }} \\
$CETRn$     & Long run cash effective tax rates measured over the window of $n$ fiscal years. Specifically,
                        $$CETRn=\frac{\sum_{k=t-n+1}^{t} TXPD_{k}}{\sum_{k=t-n+1}^{t}(PTI_{k}-SPI_{k})}$$
                      where $TXPD$ is tax cash paid; $PTI$ is pretax income; and $SPI$ is special items. The values are capped between 0 and 1 \citep{dyreng2008long}. \\
$CETRn_{Pre}$      & Long run cash effective tax rates measured over the window of $n$ fiscal years before TCJA events (i.e., before the fiscal year-end of 2016). \\
\\ \multicolumn{2}{l}{\textit{Tax planning innovations}} \\
$DCETRn$      & The \textit{net} decrease in (long-run) cash effective tax rates over an $n$-year window, computed from non-overlapping $CETRn$ measures: $DCETRn=-(CETRn_{t}-CETRn_{t-n})$. A positive value denotes a net reduction in the cash effective tax rate, that is, a tax planning innovation. \\
\\ \multicolumn{2}{l}{\textit{Excess returns}} \\
$\alphav$          &  The intercept of the four-factor model estimated from the firm's weekly returns over the 52 weeks ending at the fiscal year-end \citep{carhart1997persistence}. \\

\\ \multicolumn{2}{l}{\textit{Tax planning competitive advantage}} \\
$DTAR$                  & The firm-level \dcetr{}-\alphav{} association before TCJA events. \\

\\ \multicolumn{2}{l}{\textit{Pretax performance and controls}} \\
$BTPMn$                &  Pretax profit margin over an $n$-year window based on operating earnings \citep{ball2022earnings} (i.e., operating earnings divided by total sales).\\
$VOL$            &  The total volatility of the firm's return over the fiscal year.   \\
$CVSale$            &  The coefficient of variation of total sales over the past five fiscal years.   \\
$Sizen$                  &  The natural log of total sales.\\
$Growthn$                &  Increases in total sales during the n-year window ending at $t$ scaled by the total sales during the n-year window ending at $t-n$.\\
$GDWLn$                 & Goodwill impairment scaled by total sales. \\
$Leverage$                   &  Leverage ratio, defined as the book value of total liability over the book value of total assets. The values are capped between 0 and 1.\\
$\Delta Leveragen$           &  Changes in leverage ratio over the n-year window\\
$Accrual$               & Total accrual, which is the changes in working capital accounts as disclosed on the statement of cash flows from operations \citep{mcnichols2002discussion}, measured as the increase in accounts receivable plus the increase in inventory plus the decrease in accounts payable and accrued liabilities plus the decrease in taxes accrued plus the increase (decrease) in other assets (liabilities), deflated by the market value of equity. \\
$InstOwn$                &  The percentage of shares held by institutions for the firm at the fiscal year end or the nearest quarter end before the fiscal year end. \\
$INOLCF$               &  An indicator variable equals 1 if $NOLCF$ is positive; 0 otherwise.  \\
$NOLCF$                &  Net operating losses carry forward.\\
$\Delta NOLCFn$         &  The change in $NOLCF$ over the n-year window . \\
$OPTEXDn$              & The total options exercised by managers within the $n$-year period, scaled by the total shares outstanding at the fiscal year-end. \\

 \hline
\end{tabular}
\end{table}

\pagebreak
\newpage
(Continue)
\begin{table}[H]
\footnotesize
\begin{tabular}{@{}>{\raggedleft\arraybackslash}p{0.16\textwidth} p{0.80\textwidth}@{}}
\hline
Variable                & Definition \\ \midrule
\multicolumn{2}{l}{\textit{Cost leadership}} \\
$\Delta COGSn$          & Changes in COGS intensity. COGS intensity is the total cost of goods sold over the n-year window scaled by total sales over the n-year window. Changes are calculated without overlapping windows. \\
$\Delta SG\&An$         &  Changes in SG\&A intensity. SG\&A intensity is the total selling, general, and administrative expenses over the n-year window scaled by total sales over the n-year window. Changes are calculated without overlapping windows. \\
$\Delta XINTn$          &  Changes in interest expense intensity. Interest expense intensity is the total interest expense over the n-year window scaled by total sales over the n-year window. Changes are calculated without overlapping windows. \\
\\ \multicolumn{2}{l}{\textit{Innovation}} \\
$\Delta INNOVn$         &  Changes in patent-based innovation intensity over the window of $n$ fiscal years, without overlapping windows. Innovation intensity is the total market value of the patents a firm is granted in a year, inferred from the stock-market reaction to each patent grant \citep{kogan2017technological}, scaled by lagged total assets; for $n>1$ the intensity is its $n$-year trailing moving average. \\
\\ \multicolumn{2}{l}{\textit{Cross-sectional determinants}} \\
$\Delta R\&DINTn$          &  Changes in R\&D intensity. R\&D intensity is the total research and development expense over the n-year window scaled by total sales over the n-year window. Changes are calculated without overlapping windows. \\
$\Delta FSn$           & Changes in $FSn$ over the n-year window, defined as $FSn_t-FSn_{t-n}$. $FSn$ is the ratio of foreign sales to total sales over the n-year window.  \\
$NewHaven$             & An indicator equals one if the firm established any operation in a tax haven during the past three years. The list of tax havens follows Table 1 of \citet{dyreng2009using}.\\
$TaxFeen$                &  The natural log of 1 plus the total tax fees paid to auditors over the n-year window. \\
$KZIndexn$                &  The decile ranking of the average Kaplan-Zingales (KZ) index \citep{kaplan1997investment} over the past $n$ fiscal years.   \\
\\ \multicolumn{2}{l}{\textit{TCJA difference-in-differences}} \\
$FSale$              & The ratio of foreign sales to total sales in fiscal year 2016, the pre-TCJA year, held fixed so that treatment intensity is predetermined. \\
$Post$               & An indicator variable that equals one for fiscal years after 2017; 0 otherwise. \\

\hline \bottomrule
\end{tabular}
\end{table}
\pagebreak \newpage

\clearpage
\end{appendices}

\setlength\bibsep{0pt}
\footnotesize
\bibliography{refs.bib}

\begin{thebibliography}{}

\bibitem[\protect\citeauthoryear{Alstads{\ae}ter, Godar, Nicolaides, and
  Zucman}{Alstads{\ae}ter et~al.}{2023}]{alstadsaeter2023global}
Alstads{\ae}ter, A., S.~Godar, P.~Nicolaides, and G.~Zucman (2023).
\newblock Global tax evasion report 2024.
\newblock International Tax Observatory report.

\bibitem[\protect\citeauthoryear{Armstrong, Glaeser, and Kepler}{Armstrong
  et~al.}{2019}]{armstrong2019strategic}
Armstrong, C.~S., S.~Glaeser, and J.~D. Kepler (2019).
\newblock Strategic reactions in corporate tax planning.
\newblock {\em Journal of Accounting and Economics\/}~{\em 68\/}(1), 101232.

\bibitem[\protect\citeauthoryear{Auerbach and Slemrod}{Auerbach and
  Slemrod}{1997}]{auerbach1997economic}
Auerbach, A.~J. and J.~Slemrod (1997).
\newblock The economic effects of the tax reform act of 1986.
\newblock {\em Journal of Economic Literature\/}~{\em 35\/}(2), 589--632.

\bibitem[\protect\citeauthoryear{Balakrishnan, Blouin, and Guay}{Balakrishnan
  et~al.}{2019}]{balakrishnan2019tax}
Balakrishnan, K., J.~L. Blouin, and W.~R. Guay (2019).
\newblock Tax aggressiveness and corporate transparency.
\newblock {\em The Accounting Review\/}~{\em 94\/}(1), 45--69.

\bibitem[\protect\citeauthoryear{Ball and Nikolaev}{Ball and
  Nikolaev}{2022}]{ball2022earnings}
Ball, R. and V.~V. Nikolaev (2022).
\newblock On earnings and cash flows as predictors of future cash flows.
\newblock {\em Journal of Accounting and Economics\/}~{\em 73\/}(1), 101430.

\bibitem[\protect\citeauthoryear{Ball and Shivakumar}{Ball and
  Shivakumar}{2008}]{ball2008much}
Ball, R. and L.~Shivakumar (2008).
\newblock How much new information is there in earnings?
\newblock {\em Journal of accounting research\/}~{\em 46\/}(5), 975--1016.

\bibitem[\protect\citeauthoryear{Barrios and Gallemore}{Barrios and
  Gallemore}{2024}]{barrios2024tax}
Barrios, J.~M. and J.~Gallemore (2024).
\newblock Tax planning knowledge diffusion via the labor market.
\newblock {\em Management Science\/}~{\em 70\/}(2), 1194--1215.

\bibitem[\protect\citeauthoryear{Barth, Beaver, and Landsman}{Barth
  et~al.}{2001}]{barth2001relevance}
Barth, M.~E., W.~H. Beaver, and W.~R. Landsman (2001).
\newblock The relevance of the value relevance literature for financial
  accounting standard setting: another view.
\newblock {\em Journal of accounting and economics\/}~{\em 31\/}(1-3), 77--104.

\bibitem[\protect\citeauthoryear{Belnap, Kroeger, and Thornock}{Belnap
  et~al.}{2026}]{belnap2023explaining}
Belnap, A., K.~Kroeger, and J.~R. Thornock (2026).
\newblock Explaining tax avoidance.
\newblock {\em Management Science\/}.
\newblock Forthcoming.

\bibitem[\protect\citeauthoryear{Bird, Edwards, and Ruchti}{Bird
  et~al.}{2018}]{bird2018taxes}
Bird, A., A.~Edwards, and T.~G. Ruchti (2018).
\newblock Taxes and peer effects.
\newblock {\em The Accounting Review\/}~{\em 93\/}(5), 97--117.

\bibitem[\protect\citeauthoryear{Blundell and Bond}{Blundell and
  Bond}{1998}]{blundell1998initial}
Blundell, R. and S.~Bond (1998).
\newblock Initial conditions and moment restrictions in dynamic panel data
  models.
\newblock {\em Journal of Econometrics\/}~{\em 87\/}(1), 115--143.

\bibitem[\protect\citeauthoryear{Bond}{Bond}{2002}]{bond2002dynamic}
Bond, S.~R. (2002).
\newblock Dynamic panel data models: a guide to micro data methods and
  practice.
\newblock {\em Portuguese Economic Journal\/}~{\em 1\/}(2), 141--162.

\bibitem[\protect\citeauthoryear{Breuer and deHaan}{Breuer and
  deHaan}{2024}]{breuer2024using}
Breuer, M. and E.~deHaan (2024).
\newblock Using and interpreting fixed effects models.
\newblock {\em Journal of Accounting Research\/}~{\em 62\/}(4), 1183--1226.

\bibitem[\protect\citeauthoryear{Callaway, Goodman-Bacon, and
  Sant'Anna}{Callaway et~al.}{2024}]{callaway2024difference}
Callaway, B., A.~Goodman-Bacon, and P.~H.~C. Sant'Anna (2024).
\newblock Difference-in-differences with a continuous treatment.
\newblock Working paper 32117, National Bureau of Economic Research.

\bibitem[\protect\citeauthoryear{Carhart}{Carhart}{1997}]{carhart1997persistence}
Carhart, M.~M. (1997).
\newblock On persistence in mutual fund performance.
\newblock {\em The Journal of finance\/}~{\em 52\/}(1), 57--82.

\bibitem[\protect\citeauthoryear{Chen, Hribar, and Melessa}{Chen
  et~al.}{2018}]{chen2018incorrect}
Chen, W., P.~Hribar, and S.~Melessa (2018).
\newblock Incorrect inferences when using residuals as dependent variables.
\newblock {\em Journal of Accounting Research\/}~{\em 56\/}(3), 751--796.

\bibitem[\protect\citeauthoryear{Christensen, Kenchington, and
  Laux}{Christensen et~al.}{2022}]{christensen2022low}
Christensen, D.~M., D.~G. Kenchington, and R.~C. Laux (2022).
\newblock How do most low etr firms avoid paying taxes?
\newblock {\em Review of Accounting Studies\/}~{\em 27\/}(2), 570--606.

\bibitem[\protect\citeauthoryear{Cook, Kim, and Omer}{Cook
  et~al.}{2020}]{cook2020cost}
Cook, K.~A., K.~Kim, and T.~C. Omer (2020).
\newblock The cost of independence: Evidence from companies' decisions to
  dismiss audit firms as tax-service providers.
\newblock {\em Accounting Horizons\/}~{\em 34\/}(2), 83--107.

\bibitem[\protect\citeauthoryear{Davis, Guenther, Krull, and Williams}{Davis
  et~al.}{2016}]{davis2016socially}
Davis, A.~K., D.~A. Guenther, L.~K. Krull, and B.~M. Williams (2016).
\newblock Do socially responsible firms pay more taxes?
\newblock {\em The accounting review\/}~{\em 91\/}(1), 47--68.

\bibitem[\protect\citeauthoryear{De~Simone and Stomberg}{De~Simone and
  Stomberg}{2012}]{de2012investors}
De~Simone, L. and B.~Stomberg (2012).
\newblock Do investors differentially value tax avoidance of income mobile
  firms?
\newblock Working paper.

\bibitem[\protect\citeauthoryear{Demer{\'e}}{Demer{\'e}}{2023}]{demere2023tax}
Demer{\'e}, P. (2023).
\newblock Is tax return information useful to equity investors?
\newblock {\em Review of Accounting Studies\/}~{\em 28\/}(3), 1413--1465.

\bibitem[\protect\citeauthoryear{Desai and Dharmapala}{Desai and
  Dharmapala}{2006}]{desai2006corporate}
Desai, M.~A. and D.~Dharmapala (2006).
\newblock Corporate tax avoidance and high-powered incentives.
\newblock {\em Journal of financial Economics\/}~{\em 79\/}(1), 145--179.

\bibitem[\protect\citeauthoryear{Desai and Dharmapala}{Desai and
  Dharmapala}{2009}]{desai2009corporate}
Desai, M.~A. and D.~Dharmapala (2009).
\newblock Corporate tax avoidance and firm value.
\newblock {\em The review of Economics and Statistics\/}~{\em 91\/}(3),
  537--546.

\bibitem[\protect\citeauthoryear{Drake, Lusch, and Stekelberg}{Drake
  et~al.}{2019}]{drake2019does}
Drake, K.~D., S.~J. Lusch, and J.~Stekelberg (2019).
\newblock Does tax risk affect investor valuation of tax avoidance?
\newblock {\em Journal of Accounting, Auditing \& Finance\/}~{\em 34\/}(1),
  151--176.

\bibitem[\protect\citeauthoryear{Dyreng, Hills, Lewellen, and Lindsey}{Dyreng
  et~al.}{2025}]{dyreng2025endogeneity}
Dyreng, S., R.~Hills, C.~Lewellen, and B.~P. Lindsey (2025).
\newblock Endogeneity and the economic consequences of tax avoidance.
\newblock {\em Contemporary Accounting Research\/}~{\em 42\/}(1), 702--730.

\bibitem[\protect\citeauthoryear{Dyreng, Hanlon, and Maydew}{Dyreng
  et~al.}{2008}]{dyreng2008long}
Dyreng, S.~D., M.~Hanlon, and E.~L. Maydew (2008).
\newblock Long-run corporate tax avoidance.
\newblock {\em The accounting review\/}~{\em 83\/}(1), 61--82.

\bibitem[\protect\citeauthoryear{Dyreng, Hanlon, Maydew, and Thornock}{Dyreng
  et~al.}{2017}]{dyreng2017changes}
Dyreng, S.~D., M.~Hanlon, E.~L. Maydew, and J.~R. Thornock (2017).
\newblock Changes in corporate effective tax rates over the past 25 years.
\newblock {\em Journal of Financial Economics\/}~{\em 124\/}(3), 441--463.

\bibitem[\protect\citeauthoryear{Dyreng, Hoopes, and Wilde}{Dyreng
  et~al.}{2016}]{dyreng2016public}
Dyreng, S.~D., J.~L. Hoopes, and J.~H. Wilde (2016).
\newblock Public pressure and corporate tax behavior.
\newblock {\em Journal of Accounting Research\/}~{\em 54\/}(1), 147--186.

\bibitem[\protect\citeauthoryear{Dyreng, Jacob, Jiang, and M{\"u}ller}{Dyreng
  et~al.}{2022}]{dyreng2022tax}
Dyreng, S.~D., M.~Jacob, X.~Jiang, and M.~A. M{\"u}ller (2022).
\newblock Tax incidence and tax avoidance.
\newblock {\em Contemporary Accounting Research\/}~{\em 39\/}(4), 2622--2656.

\bibitem[\protect\citeauthoryear{Dyreng and Lindsey}{Dyreng and
  Lindsey}{2009}]{dyreng2009using}
Dyreng, S.~D. and B.~P. Lindsey (2009).
\newblock Using financial accounting data to examine the effect of foreign
  operations located in tax havens and other countries on us multinational
  firms' tax rates.
\newblock {\em Journal of Accounting Research\/}~{\em 47\/}(5), 1283--1316.

\bibitem[\protect\citeauthoryear{Edwards, Kubata, and Shevlin}{Edwards
  et~al.}{2021}]{edwards2021decreasing}
Edwards, A., A.~Kubata, and T.~Shevlin (2021).
\newblock The decreasing trend in us cash effective tax rates: The role of
  growth in pre-tax income.
\newblock {\em The Accounting Review\/}~{\em 96\/}(5), 231--261.

\bibitem[\protect\citeauthoryear{Edwards, Schwab, and Shevlin}{Edwards
  et~al.}{2016}]{edwards2016financial}
Edwards, A., C.~Schwab, and T.~Shevlin (2016).
\newblock Financial constraints and cash tax savings.
\newblock {\em The Accounting Review\/}~{\em 91\/}(3), 859--881.

\bibitem[\protect\citeauthoryear{Erickson, Hanlon, and Maydew}{Erickson
  et~al.}{2004}]{erickson2004much}
Erickson, M., M.~Hanlon, and E.~L. Maydew (2004).
\newblock How much will firms pay for earnings that do not exist? evidence of
  taxes paid on allegedly fraudulent earnings.
\newblock {\em The Accounting Review\/}~{\em 79\/}(2), 387--408.

\bibitem[\protect\citeauthoryear{{EY}}{{EY}}{2023}]{EY_PrivateTax_Transforming_2023}
{EY} (2023).
\newblock {``Why Competitive Private Businesses Are Transforming Their Tax
  Function''}.
\newblock Retrieved December 14, 2025, from
  \url{https://www.ey.com/en_us/insights/tax/why-competitive-private-businesses-are-transforming-their-tax-function}.

\bibitem[\protect\citeauthoryear{{Farm Journal}}{{Farm
  Journal}}{2024}]{agweb2024solarlease}
{Farm Journal} (2024).
\newblock {``\$4,500 Per Acre Plus a Signing Bonus? What Solar Companies Are
  Now Offering Farmers to Lease Their Ground''}.
\newblock Retrieved June 14, 2026, from
  \url{https://www.agweb.com/news/business/4-500-acre-plus-signing-bonus-what-solar-companies-are-now-offering-farmers-lease-the}.

\bibitem[\protect\citeauthoryear{Fisher and McGowan}{Fisher and
  McGowan}{1983}]{fisher1983misuse}
Fisher, F.~M. and J.~J. McGowan (1983).
\newblock On the misuse of accounting rates of return to infer monopoly
  profits.
\newblock {\em The American Economic Review\/}~{\em 73\/}(1), 82--97.

\bibitem[\protect\citeauthoryear{Flannery and Rangan}{Flannery and
  Rangan}{2006}]{flannery2006partial}
Flannery, M.~J. and K.~P. Rangan (2006).
\newblock Partial adjustment toward target capital structures.
\newblock {\em Journal of financial economics\/}~{\em 79\/}(3), 469--506.

\bibitem[\protect\citeauthoryear{Friedman}{Friedman}{1970}]{friedman1970social}
Friedman, M. (1970).
\newblock The social responsibility of business is to increase its profits.
\newblock {\em New York Times Magazine\/}.

\bibitem[\protect\citeauthoryear{Frischmann, Shevlin, and Wilson}{Frischmann
  et~al.}{2008}]{frischmann2008economic}
Frischmann, P.~J., T.~Shevlin, and R.~Wilson (2008).
\newblock Economic consequences of increasing the conformity in accounting for
  uncertain tax benefits.
\newblock {\em Journal of Accounting and Economics\/}~{\em 46\/}(2-3),
  261--278.

\bibitem[\protect\citeauthoryear{Fullerton and Metcalf}{Fullerton and
  Metcalf}{2002}]{fullerton2002tax}
Fullerton, D. and G.~E. Metcalf (2002).
\newblock Tax incidence.
\newblock {\em Handbook of public economics\/}~{\em 4}, 1787--1872.

\bibitem[\protect\citeauthoryear{Gaertner, Hoopes, and Williams}{Gaertner
  et~al.}{2020}]{gaertner2020making}
Gaertner, F.~B., J.~L. Hoopes, and B.~M. Williams (2020).
\newblock Making only america great? non-us market reactions to us tax reform.
\newblock {\em Management Science\/}~{\em 66\/}(2), 687--697.

\bibitem[\protect\citeauthoryear{Gallemore, Gipper, and Maydew}{Gallemore
  et~al.}{2019}]{gallemore2019banks}
Gallemore, J., B.~Gipper, and E.~Maydew (2019).
\newblock Banks as tax planning intermediaries.
\newblock {\em Journal of Accounting Research\/}~{\em 57\/}(1), 169--209.

\bibitem[\protect\citeauthoryear{Gary, Gupta, and Terando}{Gary
  et~al.}{2014}]{gary2014tax}
Gary, R.~F., S.~Gupta, and W.~D. Terando (2014).
\newblock Does tax management play a role in sustaining a competitive
  advantage?
\newblock {\em Proceedings. Annual Conference on Taxation and Minutes of the
  Annual Meeting of the National Tax Association\/}~{\em 107}, 1--42.

\bibitem[\protect\citeauthoryear{Goh, Lee, Lim, and Shevlin}{Goh
  et~al.}{2016}]{goh2016effect}
Goh, B.~W., J.~Lee, C.~Y. Lim, and T.~Shevlin (2016).
\newblock The effect of corporate tax avoidance on the cost of equity.
\newblock {\em The Accounting Review\/}~{\em 91\/}(6), 1647--1670.

\bibitem[\protect\citeauthoryear{Green, Louis, and Sani}{Green
  et~al.}{2022}]{green2022intangible}
Green, J., H.~Louis, and J.~Sani (2022).
\newblock Intangible investments, scaling, and the trend in the accrual--cash
  flow association.
\newblock {\em Journal of Accounting Research\/}~{\em 60\/}(4), 1551--1582.

\bibitem[\protect\citeauthoryear{Guenther, Matsunaga, and Williams}{Guenther
  et~al.}{2017}]{guenther2017tax}
Guenther, D.~A., S.~R. Matsunaga, and B.~M. Williams (2017).
\newblock Is tax avoidance related to firm risk?
\newblock {\em The Accounting Review\/}~{\em 92\/}(1), 115--136.

\bibitem[\protect\citeauthoryear{Guenther and Sansing}{Guenther and
  Sansing}{2023}]{guenther2023implicit}
Guenther, D.~A. and R.~C. Sansing (2023).
\newblock Implicit tax, tax incidence, and pretax returns.
\newblock {\em The Accounting Review\/}~{\em 98\/}(2), 201--214.

\bibitem[\protect\citeauthoryear{Hanlon and Heitzman}{Hanlon and
  Heitzman}{2010}]{hanlon2010review}
Hanlon, M. and S.~Heitzman (2010).
\newblock A review of tax research.
\newblock {\em Journal of accounting and Economics\/}~{\em 50\/}(2-3),
  127--178.

\bibitem[\protect\citeauthoryear{Hanlon}{Hanlon}{2018}]{prospectEmbodiesRepublican}
Hanlon, S. (2018).
\newblock {H}ow the {T}ax {A}ct {E}mbodies the {R}epublican {C}ulture of
  {C}orruption --- prospect.org.
\newblock
  \url{https://prospect.org/power/tax-act-embodies-republican-culture-corruption/}.

\bibitem[\protect\citeauthoryear{Hasan, Hoi, Wu, and Zhang}{Hasan
  et~al.}{2017}]{hasan2017does}
Hasan, I., C.-K. Hoi, Q.~Wu, and H.~Zhang (2017).
\newblock Does social capital matter in corporate decisions? evidence from
  corporate tax avoidance.
\newblock {\em Journal of Accounting Research\/}~{\em 55\/}(3), 629--668.

\bibitem[\protect\citeauthoryear{Hasan, Hoi, Wu, and Zhang}{Hasan
  et~al.}{2014}]{hasan2014beauty}
Hasan, I., C.~K.~S. Hoi, Q.~Wu, and H.~Zhang (2014).
\newblock Beauty is in the eye of the beholder: The effect of corporate tax
  avoidance on the cost of bank loans.
\newblock {\em Journal of financial economics\/}~{\em 113\/}(1), 109--130.

\bibitem[\protect\citeauthoryear{Hasan, Lobo, and Qiu}{Hasan
  et~al.}{2021}]{hasan2021organizational}
Hasan, M.~M., G.~J. Lobo, and B.~Qiu (2021).
\newblock Organizational capital, corporate tax avoidance, and firm value.
\newblock {\em Journal of Corporate Finance\/}~{\em 70}, 102050.

\bibitem[\protect\citeauthoryear{Heitzman and Ogneva}{Heitzman and
  Ogneva}{2019}]{heitzman2019industry}
Heitzman, S.~M. and M.~Ogneva (2019).
\newblock Industry tax planning and stock returns.
\newblock {\em The Accounting Review\/}~{\em 94\/}(5), 219--246.

\bibitem[\protect\citeauthoryear{Henry and Sansing}{Henry and
  Sansing}{2019}]{henry2019relation}
Henry, E. and R.~Sansing (2019).
\newblock The relation between effective tax rates and firm profitability.
\newblock Working paper, Dartmouth College.

\bibitem[\protect\citeauthoryear{Hope, Ma, and Thomas}{Hope
  et~al.}{2013}]{hope2013tax}
Hope, O.-K., M.~S. Ma, and W.~B. Thomas (2013).
\newblock Tax avoidance and geographic earnings disclosure.
\newblock {\em Journal of Accounting and Economics\/}~{\em 56\/}(2-3),
  170--189.

\bibitem[\protect\citeauthoryear{Huang}{Huang}{2022}]{huang2022government}
Huang, Y. (2022).
\newblock Government subsidies and corporate disclosure.
\newblock {\em Journal of Accounting and Economics\/}~{\em 73\/}(1), 101438.

\bibitem[\protect\citeauthoryear{Inger}{Inger}{2014}]{inger2014relative}
Inger, K.~K. (2014).
\newblock Relative valuation of alternative methods of tax avoidance.
\newblock {\em The Journal of the American Taxation Association\/}~{\em
  36\/}(1), 27--55.

\bibitem[\protect\citeauthoryear{Jennings, Weaver, and Mayew}{Jennings
  et~al.}{2012}]{jennings2012extent}
Jennings, R., C.~D. Weaver, and W.~J. Mayew (2012).
\newblock The extent of implicit taxes at the corporate level and the effect of
  tra86.
\newblock {\em Contemporary Accounting Research\/}~{\em 29\/}(4), 1021--1059.

\bibitem[\protect\citeauthoryear{Kaplan and Zingales}{Kaplan and
  Zingales}{1997}]{kaplan1997investment}
Kaplan, S.~N. and L.~Zingales (1997).
\newblock Do investment-cash flow sensitivities provide useful measures of
  financing constraints?
\newblock {\em The quarterly journal of economics\/}~{\em 112\/}(1), 169--215.

\bibitem[\protect\citeauthoryear{Kim, McGuire, Savoy, Wilson, and Caskey}{Kim
  et~al.}{2019}]{kim2019quickly}
Kim, J., S.~T. McGuire, S.~Savoy, R.~Wilson, and J.~Caskey (2019).
\newblock How quickly do firms adjust to optimal levels of tax avoidance?
\newblock {\em Contemporary Accounting Research\/}~{\em 36\/}(3), 1824--1860.

\bibitem[\protect\citeauthoryear{Koester}{Koester}{2011}]{koester2011investor}
Koester, A. (2011).
\newblock Investor valuation of tax avoidance through uncertain tax positions.
\newblock In {\em 2011 American Accounting Association Annual Meeting-Tax
  Concurrent Sessions}.

\bibitem[\protect\citeauthoryear{Koester, Shevlin, and Wangerin}{Koester
  et~al.}{2017}]{koester2017role}
Koester, A., T.~Shevlin, and D.~Wangerin (2017).
\newblock The role of managerial ability in corporate tax avoidance.
\newblock {\em Management Science\/}~{\em 63\/}(10), 3285--3310.

\bibitem[\protect\citeauthoryear{Kogan, Papanikolaou, Seru, and Stoffman}{Kogan
  et~al.}{2017}]{kogan2017technological}
Kogan, L., D.~Papanikolaou, A.~Seru, and N.~Stoffman (2017).
\newblock Technological innovation, resource allocation, and growth.
\newblock {\em The Quarterly Journal of Economics\/}~{\em 132\/}(2), 665--712.

\bibitem[\protect\citeauthoryear{Kothari and Warner}{Kothari and
  Warner}{2007}]{kothari2007econometrics}
Kothari, S.~P. and J.~B. Warner (2007).
\newblock Econometrics of event studies.
\newblock In {\em Handbook of empirical corporate finance}, pp.\  3--36.
  Elsevier.

\bibitem[\protect\citeauthoryear{Lemmon, Roberts, and Zender}{Lemmon
  et~al.}{2008}]{lemmon2008back}
Lemmon, M.~L., M.~R. Roberts, and J.~F. Zender (2008).
\newblock Back to the beginning: persistence and the cross-section of corporate
  capital structure.
\newblock {\em The journal of finance\/}~{\em 63\/}(4), 1575--1608.

\bibitem[\protect\citeauthoryear{Lev and Nissim}{Lev and
  Nissim}{2004}]{lev2004taxable}
Lev, B. and D.~Nissim (2004).
\newblock Taxable income, future earnings, and equity values.
\newblock {\em The accounting review\/}~{\em 79\/}(4), 1039--1074.

\bibitem[\protect\citeauthoryear{Lynch, Pflitsch, and Stich}{Lynch
  et~al.}{2026}]{lynch2026earnings}
Lynch, D.~P., M.~Pflitsch, and M.~Stich (2026).
\newblock Earnings management around the {Tax Cuts and Jobs Act} of 2017.
\newblock {\em Review of Accounting Studies\/}~{\em 31\/}(2), 981--1018.

\bibitem[\protect\citeauthoryear{Markle, Mills, and Williams}{Markle
  et~al.}{2020}]{markle2020implicit}
Markle, K.~S., L.~F. Mills, and B.~Williams (2020).
\newblock Implicit corporate taxes and income shifting.
\newblock {\em The Accounting Review\/}~{\em 95\/}(3), 315--342.

\bibitem[\protect\citeauthoryear{Maydew}{Maydew}{1997}]{maydew1997tax}
Maydew, E.~L. (1997).
\newblock Tax-induced earnings management by firms with net operating losses.
\newblock {\em Journal of accounting research\/}~{\em 35\/}(1), 83--96.

\bibitem[\protect\citeauthoryear{McGuire, Omer, and Wang}{McGuire
  et~al.}{2012}]{mcguire2012tax}
McGuire, S.~T., T.~C. Omer, and D.~Wang (2012).
\newblock Tax avoidance: Does tax-specific industry expertise make a
  difference?
\newblock {\em The accounting review\/}~{\em 87\/}(3), 975--1003.

\bibitem[\protect\citeauthoryear{McNichols}{McNichols}{2002}]{mcnichols2002discussion}
McNichols, M.~F. (2002).
\newblock Discussion of the quality of accruals and earnings: The role of
  accrual estimation errors.
\newblock {\em The accounting review\/}~{\em 77\/}(s-1), 61--69.

\bibitem[\protect\citeauthoryear{Mills}{Mills}{1998}]{mills1998book}
Mills, L.~F. (1998).
\newblock Book-tax differences and internal revenue service adjustments.
\newblock {\em Journal of Accounting research\/}~{\em 36\/}(2), 343--356.

\bibitem[\protect\citeauthoryear{Nickell}{Nickell}{1981}]{nickell1981biases}
Nickell, S. (1981).
\newblock Biases in dynamic models with fixed effects.
\newblock {\em Econometrica: Journal of the econometric society\/}~{\em
  49\/}(6), 1417--1426.

\bibitem[\protect\citeauthoryear{Nissim}{Nissim}{2023}]{nissim2023normal}
Nissim, D. (2023).
\newblock Normal tax rate.
\newblock Working paper.

\bibitem[\protect\citeauthoryear{Novack and Saunders}{Novack and
  Saunders}{1998}]{novack1998hustling}
Novack, J. and L.~Saunders (1998).
\newblock The hustling of x rated shelters.
\newblock {\em Forbes\/}~{\em 162\/}(13), 198--+.

\bibitem[\protect\citeauthoryear{Pecorino}{Pecorino}{1998}]{pecorino1998there}
Pecorino, P. (1998).
\newblock Is there a free-rider problem in lobbying? endogenous tariffs,
  trigger strategies, and the number of firms.
\newblock {\em The American economic review\/}~{\em 88\/}(3), 652--660.

\bibitem[\protect\citeauthoryear{Penman and Zhang}{Penman and
  Zhang}{2021}]{penman2021connecting}
Penman, S.~H. and X.-J. Zhang (2021).
\newblock Connecting book rate of return to risk and return: The information
  conveyed by conservative accounting.
\newblock {\em Review of Accounting Studies\/}~{\em 26}, 391--423.

\bibitem[\protect\citeauthoryear{Porter}{Porter}{1985}]{porter2008competitive}
Porter, M.~E. (1985).
\newblock {\em Competitive advantage: Creating and sustaining superior
  performance}.
\newblock The Free Press.

\bibitem[\protect\citeauthoryear{{PwC}}{{PwC}}{2025}]{PwC_US_TechAdvantage_2025}
{PwC} (2025).
\newblock {``The Tech Advantage: Building Resilience Amid Tax Policy Shifts''}.
\newblock Retrieved December 14, 2025, from
  \url{https://www.pwc.com/us/en/services/tax/library/tech-solutions-amid-tax-policy-shifts.html}.

\bibitem[\protect\citeauthoryear{Richter, Samphantharak, and Timmons}{Richter
  et~al.}{2009}]{richter2009lobbying}
Richter, B.~K., K.~Samphantharak, and J.~F. Timmons (2009).
\newblock Lobbying and taxes.
\newblock {\em American Journal of Political Science\/}~{\em 53\/}(4),
  893--909.

\bibitem[\protect\citeauthoryear{Roodman}{Roodman}{2009}]{roodman2009xtabond2}
Roodman, D. (2009).
\newblock How to do xtabond2: an introduction to difference and system gmm in
  stata.
\newblock {\em Stata Journal\/}~{\em 9\/}(1), 86--136.

\bibitem[\protect\citeauthoryear{Ross}{Ross}{1979}]{ross1979disclosure}
Ross, S.~A. (1979).
\newblock Disclosure regulation in financial markets: Implications of modern
  finance theory and signaling theory.
\newblock {\em Issues in financial regulation\/}~{\em 5\/}(1979), 177--202.

\bibitem[\protect\citeauthoryear{Roychowdhury}{Roychowdhury}{2006}]{roychowdhury2006earnings}
Roychowdhury, S. (2006).
\newblock Earnings management through real activities manipulation.
\newblock {\em Journal of accounting and economics\/}~{\em 42\/}(3), 335--370.

\bibitem[\protect\citeauthoryear{Scholes, Wolfson, Erickson, Maydew, and
  Shevlin}{Scholes et~al.}{2014}]{scholes2014taxes}
Scholes, M.~S., M.~A. Wolfson, M.~Erickson, E.~Maydew, and T.~Shevlin (2014).
\newblock {\em Taxes \& business strategy}.
\newblock Prentice Hall Upper Saddle River, NJ.

\bibitem[\protect\citeauthoryear{Schumpeter}{Schumpeter}{1934}]{schumpeter1934theory}
Schumpeter, J. (1934).
\newblock {\em Theory of economic development}.
\newblock Routledge.

\bibitem[\protect\citeauthoryear{Schumpeter}{Schumpeter}{1942}]{schumpeter1942capitalism}
Schumpeter, J.~A. (1942).
\newblock {\em Capitalism, socialism and democracy}.
\newblock routledge.

\bibitem[\protect\citeauthoryear{Schwab, Stomberg, and Williams}{Schwab
  et~al.}{2022}]{schwab2022effective}
Schwab, C.~M., B.~Stomberg, and B.~M. Williams (2022).
\newblock Effective tax planning.
\newblock {\em The Accounting Review\/}~{\em 97\/}(1), 413--437.

\bibitem[\protect\citeauthoryear{Schwab, Stomberg, and Xia}{Schwab
  et~al.}{2022}]{schwab2022determines}
Schwab, C.~M., B.~Stomberg, and J.~Xia (2022).
\newblock What determines effective tax rates? the relative influence of tax
  and other factors.
\newblock {\em Contemporary Accounting Research\/}~{\em 39\/}(1), 459--497.

\bibitem[\protect\citeauthoryear{Stigler}{Stigler}{1963}]{stigler1963rates}
Stigler, G.~J. (1963).
\newblock {\em Capital and Rates of Return in Manufacturing Industries}.
\newblock Princeton University Press.

\bibitem[\protect\citeauthoryear{Stiglitz and Rosengard}{Stiglitz and
  Rosengard}{2015}]{stiglitz2015economics}
Stiglitz, J.~E. and J.~K. Rosengard (2015).
\newblock {\em Economics of the Public Sector\/} (4th ed.).
\newblock New York: W. W. Norton.

\bibitem[\protect\citeauthoryear{{Su{\'a}rez Serrato} and Zidar}{{Su{\'a}rez
  Serrato} and Zidar}{2016}]{suarezserrato2016benefits}
{Su{\'a}rez Serrato}, J.~C. and O.~Zidar (2016).
\newblock Who benefits from state corporate tax cuts? a local labor markets
  approach with heterogeneous firms.
\newblock {\em American Economic Review\/}~{\em 106\/}(9), 2582--2624.

\bibitem[\protect\citeauthoryear{{The U.S. Energy Information
  Administration}}{{The U.S. Energy Information
  Administration}}{2025}]{eia2025curtailment}
{The U.S. Energy Information Administration} (2025).
\newblock {``Solar and Wind Power Curtailments Are Increasing in California''}.
\newblock Retrieved June 14, 2026, from
  \url{https://www.eia.gov/todayinenergy/detail.php?id=65364}.

\bibitem[\protect\citeauthoryear{Thomas and Zhang}{Thomas and
  Zhang}{2014}]{thomas2014valuation}
Thomas, J. and F.~Zhang (2014).
\newblock Valuation of tax expense.
\newblock {\em Review of Accounting Studies\/}~{\em 19}, 1436--1467.

\bibitem[\protect\citeauthoryear{{Utility Dive}}{{Utility
  Dive}}{2023}]{utilitydive2023interconnection}
{Utility Dive} (2023).
\newblock {``U.S. Grid Interconnection Backlog Jumps 40\%, With Wait Times
  Expected to Grow as IRA Spurs More Renewables''}.
\newblock Retrieved June 14, 2026, from
  \url{https://www.utilitydive.com/news/grid-interconnection-queue-berkeley-lab-lbnl-watt-coalition-wind-solar-renewables/647287/}.

\bibitem[\protect\citeauthoryear{Wagner, Zeckhauser, and Ziegler}{Wagner
  et~al.}{2020}]{wagner2020tax}
Wagner, A.~F., R.~J. Zeckhauser, and A.~Ziegler (2020).
\newblock The {Tax Cuts and Jobs Act}: Which firms won? which lost?
\newblock Working paper 27470, National Bureau of Economic Research.

\bibitem[\protect\citeauthoryear{Wilson}{Wilson}{2009}]{wilson2009examination}
Wilson, R.~J. (2009).
\newblock An examination of corporate tax shelter participants.
\newblock {\em The accounting review\/}~{\em 84\/}(3), 969--999.

\bibitem[\protect\citeauthoryear{Windmeijer}{Windmeijer}{2005}]{windmeijer2005finite}
Windmeijer, F. (2005).
\newblock A finite sample correction for the variance of linear efficient
  two-step gmm estimators.
\newblock {\em Journal of Econometrics\/}~{\em 126\/}(1), 25--51.

\bibitem[\protect\citeauthoryear{Wintoki, Linck, and Netter}{Wintoki
  et~al.}{2012}]{wintoki2012endogeneity}
Wintoki, M.~B., J.~S. Linck, and J.~M. Netter (2012).
\newblock Endogeneity and the dynamics of internal corporate governance.
\newblock {\em Journal of Financial Economics\/}~{\em 105\/}(3), 581--606.

\bibitem[\protect\citeauthoryear{Zang}{Zang}{2012}]{zang2012evidence}
Zang, A.~Y. (2012).
\newblock Evidence on the trade-off between real activities manipulation and
  accrual-based earnings management.
\newblock {\em The accounting review\/}~{\em 87\/}(2), 675--703.

\bibitem[\protect\citeauthoryear{Zimmerman}{Zimmerman}{1983}]{zimmerman1983taxes}
Zimmerman, J.~L. (1983).
\newblock Taxes and firm size.
\newblock {\em Journal of accounting and economics\/}~{\em 5}, 119--149.

\bibitem[\protect\citeauthoryear{Zucman}{Zucman}{2014}]{zucman2014taxing}
Zucman, G. (2014).
\newblock Taxing across borders: Tracking personal wealth and corporate
  profits.
\newblock {\em Journal of economic perspectives\/}~{\em 28\/}(4), 121--148.

\end{thebibliography}
\clearpage
\normalsize

\onehalfspacing
\section*{Tables} \label{sec:tab}
\setcounter{table}{0}
\addcontentsline{toc}{section}{Tables}

\begin{table}[H]
\footnotesize
\captionof{table}{Summary Statistics}\label{t:stat}
  \begin{threeparttable}
\begin{tabular*}{\textwidth}{@{\extracolsep{\fill}}llrrrrr@{}}
\toprule
\hline
\multicolumn{7}{l}{\textbf{Panel A: One-year measurement window}}                      \\
                                 & N      & Mean   & STD   & Min   & Median & Max  \\ \midrule
$\alphav$   & 42289 & 0.001  & 0.007 & -0.017 & 0.001  & 0.026  \\
$DCETR1$  & 42289 & -0.004 & 0.120 & -0.310 & -0.003 & 0.307  \\
$BTPM1$   & 42289 & 0.001  & 0.051 & -0.181 & 0.001  & 0.182  \\
$VOL$     & 42289 & 0.056  & 0.026 & 0.018  & 0.050  & 0.147  \\
$CVSale$  & 42289 & 0.214  & 0.163 & 0.022  & 0.168  & 0.838  \\
$Growth1$ & 42289 & 0.122  & 0.197 & -0.299 & 0.085  & 0.979  \\
$Size1$   & 42289 & 6.665  & 1.838 & 2.557  & 6.668  & 11.083 \\
$GDWL1$   & 42289 & -0.002 & 0.009 & -0.078 & 0.000  & 0.000  \\
$\Delta NOLCF1$    & 42289 & -0.000 & 0.044 & -0.207 & 0.000  & 0.233  \\
$\Delta Leverage1$ & 42289 & 0.001  & 0.071 & -0.212 & -0.003 & 0.267  \\
$Leverage$    & 42289 & 0.495  & 0.212 & 0.072  & 0.504  & 1.000  \\
$Accrual$     & 42289 & 0.015  & 0.042 & -0.095 & 0.009  & 0.178  \\
$InstOwn$     & 42289 & 0.602  & 0.291 & 0.001  & 0.658  & 1.000  \\
$INOLCF$      & 42289 & 0.371  & 0.483 & 0.000  & 0.000  & 1.000  \\
$NOLCF$       & 42289 & 0.056  & 0.169 & 0.000  & 0.000  & 1.170  \\
$OPTEXD1$     & 42289 & 0.005  & 0.009 & 0.000  & 0.000  & 0.048  \\\hline
                                 &                            &                            &                           &                           &                            &                          \\
\multicolumn{7}{l}{\textbf{Panel B: Three-year measurement window}}                      \\
                                 & N      & Mean   & STD   & Min   & Median & Max  \\ \midrule
$\alphav$   & 37350 & 0.001  & 0.007 & -0.018 & 0.001  & 0.026  \\
$DCETR3$  & 37350 & -0.002 & 0.118 & -0.309 & 0.000  & 0.300  \\
$BTPM3$   & 37350 & 0.003  & 0.052 & -0.169 & 0.002  & 0.179  \\
$VOL$     & 37350 & 0.056  & 0.027 & 0.019  & 0.050  & 0.156  \\
$CVSale$  & 37350 & 0.202  & 0.147 & 0.022  & 0.162  & 0.744  \\
$Growth3$ & 37350 & 0.429  & 0.588 & -0.357 & 0.267  & 3.300  \\
$Size3$   & 37350 & 7.771  & 1.820 & 3.648  & 7.784  & 12.108 \\
$GDWL3$   & 37350 & -0.003 & 0.012 & -0.085 & 0.000  & 0.000  \\
$\Delta NOLCF3$  & 37350 & 0.003  & 0.028 & -0.109 & 0.000  & 0.156  \\
$\Delta Leverage3$  & 37350 & 0.009  & 0.120 & -0.325 & 0.002  & 0.398  \\
$Leverage$  & 37350 & 0.497  & 0.212 & 0.070  & 0.506  & 1.000  \\
$Accrual$   & 37362 & 0.013  & 0.028 & -0.049 & 0.008  & 0.129  \\
$InstOwn$   & 37350 & 0.616  & 0.289 & 0.000  & 0.679  & 1.000  \\
$INOLCF$    & 37350 & 0.374  & 0.484 & 0.000  & 0.000  & 1.000  \\
$NOLCF$     & 37350 & 0.047  & 0.134 & 0.000  & 0.000  & 0.896  \\
$OPTEXD3$   & 37350 & 0.015  & 0.023 & 0.000  & 0.001  & 0.109  \\ \hline

\end{tabular*}
  \end{threeparttable}
\end{table}

\pagebreak \newpage

\begin{table}
\footnotesize
 \begin{threeparttable}
\begin{tabular*}{\textwidth}{@{\extracolsep{\fill}}llrrrrr@{}}

(Continue) &&&&&&\\
\hline
\multicolumn{7}{l}{\textbf{Panel C: Five-year measurement window}}                      \\
                                 & N      & Mean   & STD   & Min   & Median & Max  \\ \midrule
$\alphav$   & 25639 & 0.001  & 0.007 & -0.017 & 0.001  & 0.023  \\
$DCETR5$  & 25639 & 0.008  & 0.115 & -0.299 & 0.009  & 0.296  \\
$BTPM5$   & 25639 & 0.004  & 0.055 & -0.169 & 0.003  & 0.179  \\
$VOL$     & 25639 & 0.054  & 0.026 & 0.019  & 0.048  & 0.152  \\
$CVSale$  & 25639 & 0.178  & 0.125 & 0.021  & 0.146  & 0.647  \\
$Growth5$ & 25639 & 0.676  & 0.861 & -0.408 & 0.432  & 4.866  \\
$Size5$   & 25639 & 8.523  & 1.780 & 4.354  & 8.548  & 12.678 \\
$GDWL5$   & 25639 & -0.003 & 0.011 & -0.078 & 0.000  & 0.000  \\
$\Delta NOLCF5$    & 25639 & 0.004  & 0.022 & -0.068 & 0.000  & 0.129  \\
$\Delta Leverage5$ & 25639 & 0.016  & 0.141 & -0.360 & 0.009  & 0.441  \\
$Leverage$   & 25639 & 0.506  & 0.211 & 0.074  & 0.513  & 1.000  \\
$Accrual$    & 25639 & 0.010  & 0.021 & -0.036 & 0.007  & 0.100  \\
$InstOwn$    & 25639 & 0.666  & 0.277 & 0.002  & 0.741  & 1.000  \\
$INOLCF$     & 25639 & 0.432  & 0.495 & 0.000  & 0.000  & 1.000  \\
$NOLCF$      & 25639 & 0.054  & 0.139 & 0.000  & 0.000  & 0.904  \\
$OPTEXD5$    & 25639 & 0.029  & 0.036 & 0.000  & 0.016  & 0.166   \\ \hline

\hline
\bottomrule
\end{tabular*}
    \begin{tablenotes}
      \footnotesize
      \item This table reports descriptive statistics for the variables used in the main analyses, over firm-years from fiscal year 1993 to 2022. \cetr{}s are bounded between zero and one, \dcetr{} observations beyond $\pm$35\% are excluded, and continuous variables are winsorized at the 1st and 99th percentiles.

    \end{tablenotes}
  \end{threeparttable}
\end{table}

\begin{table}
\footnotesize
\captionof{table}{Tax planning innovation and excess returns}\label{t:main_new}
  \begin{threeparttable}
\setlength{\tabcolsep}{4pt}

\textit{Panel A: Baseline}
\begin{tabular*}{\textwidth}{@{\extracolsep{\fill}}l*{6}{c}}
\toprule
\hline
             & \multicolumn{6}{c}{\textit{Dependent variable: Alpha}}                                    \\ \cline{2-7}
                             & (1)          & (2)          & (3)          & (4)     &(5)          & (6)             \\
$DCETR1$    & \textbf{0.0027***} & \textbf{0.0027***} & \textbf{0.0030***} & \textbf{0.0032***} & \textbf{0.0029***} & \textbf{0.0029***} \\
            & \textbf{(9.33)}    & \textbf{(6.13)}    & \textbf{(9.26)}    & \textbf{(11.62)}   & \textbf{(7.83)}    & \textbf{(9.35)}    \\
$BTPM1$      &           &           &           & 0.0252***  & 0.0254***  & 0.0235***  \\
             &           &           &           & (38.32)    & (11.84)    & (19.58)    \\
$VOL$        &           &           &           & 0.0563***  & 0.0531***  & 0.0658***  \\
             &           &           &           & (39.16)    & (5.86)     & (9.14)     \\
$CVSale$     &           &           &           & -0.0051*** & -0.0055*** & -0.0053*** \\
             &           &           &           & (-19.76)   & (-7.63)    & (-8.31)    \\
$Size1$      &           &           &           & -0.0001*** & -0.0001**  & -0.0015*** \\
             &           &           &           & (-4.86)    & (-2.24)    & (-9.19)    \\
$Growth1$    &           &           &           & 0.0089***  & 0.0095***  & 0.0091***  \\
             &           &           &           & (42.32)    & (10.69)    & (16.77)    \\
$GDWL1$      &           &           &           & 0.0447***  & 0.0431***  & 0.0373***  \\
             &           &           &           & (12.59)    & (11.24)    & (7.46)     \\
$Leverage$   &           &           &           & 0.0003*    & 0.0003     & 0.0017***  \\
             &           &           &           & (1.83)     & (0.61)     & (4.21)     \\
$\Delta Leverage1$ &           &           &     & -0.0081*** & -0.0079*** & -0.0079*** \\
             &           &           &           & (-17.19)   & (-10.51)   & (-10.06)   \\
$Accrual$           &           &           &    & -0.0097*** & -0.0090*** & -0.0092*** \\
             &           &           &           & (-11.83)   & (-7.26)    & (-6.68)    \\
$InstOwn$            &           &           &    & -0.0002    & 0.0000     & 0.0024***  \\
             &           &           &           & (-1.51)    & (0.05)     & (3.19)     \\
$INOLCF$            &           &           &    & -0.0003*** & -0.0002**  & 0.0000     \\
             &           &           &           & (-3.68)    & (-2.68)    & (0.04)     \\
$NOLCF$             &           &           &    & -0.0007*** & -0.0006**  & -0.0002    \\
             &           &           &           & (-3.34)    & (-2.18)    & (-0.46)    \\
$\Delta NOLCF1$     &           &           &    & -0.0017**  & -0.0018    & -0.0017    \\
             &           &           &           & (-2.29)    & (-1.42)    & (-1.62)    \\
$OPTEXD1$           &           &           &    & 0.0758***  & 0.1029***  & 0.1128***  \\
             &           &           &           & (20.72)    & (13.68)    & (15.78)    \\
Constant     & 0.0014*** & 0.0014*** & 0.0014*** & -0.0009*** & -0.0010    & 0.0049***  \\
             & (41.22)   & (2796.19) & (2339.68) & (-5.20)    & (-1.26)    & (3.85)     \\\hline
Observations        & 42289     & 42289     & 41297     & 42289      & 42289      & 41297      \\
R-squared           & 0.002     & 0.024     & 0.155     & 0.139      & 0.156      & 0.265  \\
Year FE          &        & \checkmark  & \checkmark  &  & \checkmark  & \checkmark  \\
Industry FE       &   & \checkmark  &   &  & \checkmark  &   \\
Firm FE    & & & \checkmark  &   &   & \checkmark  \\
Cluster             &   & Year \& Ind. & Year \& Firm.   & & Year \& Ind. & Year \& Firm   \\
\hline
\bottomrule
\end{tabular*}
  \end{threeparttable}
\end{table}

\pagebreak \newpage

\begin{table}
\footnotesize
  \begin{threeparttable}
\setlength{\tabcolsep}{4pt}

{\raggedright\noindent (Continue)\par}

\textit{Panel B: Baseline with lagged DCETR (one-year window)}
\begin{tabular*}{\textwidth}{@{\extracolsep{\fill}}l*{6}{c}}
\toprule
\hline
             & \multicolumn{6}{c}{\textit{Dependent variable: Alpha}}                                    \\ \cline{2-7}
                             & (1)          & (2)          & (3)          & (4)     &(5)          & (6)             \\
\midrule
$DCETR$       &      0.0041\sym{***}&      0.0039\sym{***}&      0.0040\sym{***}&      0.0040\sym{***}&      0.0035\sym{***}&      0.0032\sym{***}\\
            &      (9.75)         &      (4.84)         &      (8.24)         &     (10.10)         &      (5.26)         &      (6.42)         \\
$DCETR_{t-1}$&      0.0030\sym{***}&      0.0027\sym{***}&      0.0030\sym{***}&      0.0017\sym{***}&      0.0011\sym{**} &      0.0012\sym{**} \\
            &      (6.28)         &      (4.31)         &      (4.90)         &      (3.92)         &      (2.25)         &      (2.13)         \\
$DCETR_{t-2}$&      0.0019\sym{***}&      0.0018\sym{***}&      0.0020\sym{***}&      0.0015\sym{***}&      0.0012\sym{**} &      0.0012\sym{**} \\
            &      (4.11)         &      (4.39)         &      (3.74)         &      (3.42)         &      (2.65)         &      (2.25)         \\
$DCETR_{t-3}$&      0.0004         &      0.0007         &      0.0009\sym{*}  &      0.0003         &      0.0005         &      0.0004         \\
            &      (1.05)         &      (1.22)         &      (1.75)         &      (0.72)         &      (1.00)         &      (0.99)         \\
\midrule
Observations&       21646         &       21646         &       21187         &       21646         &       21646         &       21187         \\
R-squared   &       0.005         &       0.031         &       0.177         &       0.125         &       0.148         &       0.271         \\
Controls              &   &   &   & \checkmark  & \checkmark  & \checkmark  \\
Year FE              &   & \checkmark  & \checkmark  &  & \checkmark  & \checkmark  \\
Industry FE       &   & \checkmark  &   &  & \checkmark  &   \\
Firm FE    & & & \checkmark  &   &   & \checkmark  \\
Cluster             &   & Year \& Ind. & Year \& Firm   & & Year \& Ind. & Year \& Firm   \\
\hline
\bottomrule
\end{tabular*}

\vspace{1em}

\textit{Panel C: Measurement windows}
\begin{tabular*}{\textwidth}{@{\extracolsep{\fill}}l*{6}{c}}
\toprule
\hline
             & \multicolumn{6}{c}{\textit{Dependent variable: Alpha}}                                    \\ \cline{2-7}
             & n=1  & n=3   & n=5      & n=1  & n=3   & n=5  \\ \cline{2-7}
                             & (1)          & (2)          & (3)          & (4)     &(5)          & (6)             \\
\midrule
DCETRn      &      0.0029\sym{***}&      0.0038\sym{***}&      0.0024\sym{***}&      0.0029\sym{***}&      0.0033\sym{***}&      0.0019\sym{***}\\
            &      (7.82)         &      (7.52)         &      (4.59)         &      (9.34)         &      (7.72)         &      (3.21)         \\
\midrule
Observations&       42289         &       37350         &       25639         &       41297         &       36644         &       25229         \\
R-squared   &       0.156         &       0.057         &       0.047         &       0.265         &       0.183         &       0.167         \\
Controls              & \checkmark  & \checkmark  & \checkmark  & \checkmark  & \checkmark  & \checkmark  \\
Year FE              & \checkmark  & \checkmark  & \checkmark  & \checkmark  & \checkmark  & \checkmark  \\
Industry FE       & \checkmark  & \checkmark  & \checkmark  &  &   &   \\
Firm FE    & & &  & \checkmark   & \checkmark   & \checkmark  \\
Cluster             & Year \& Ind.   & Year \& Ind. & Year \& Ind.   & Year \& Firm  & Year \& Firm & Year \& Firm   \\
\hline
\bottomrule
\end{tabular*}
    \begin{tablenotes}
      \scriptsize
      \item This table reports the association between DCETR and excess returns, proxied by the contemporaneous alpha from a three-factor plus momentum model. The observations are at the firm-year level. The sample is restricted to non-singletons with the presence of fixed effects. \textit{Panel A} reports the one-year baseline; Columns (2) and (5) use industry fixed effects (Fama-French 30 industries) and Columns (3) and (6) control for firm-fixed effects. \textit{Panel B} mirrors the six specifications of Panel A and adds three lags of DCETR ($DCETR_{t-1}$, $DCETR_{t-2}$, $DCETR_{t-3}$) as controls. \textit{Panel C} reports the relation across measurement windows; Columns (1) to (3) use industry fixed effects and Columns (4) to (6) firm-fixed effects, where $n$ is the length of the window (one, three, or five years) used to construct DCETR and the other variables. Standard errors are clustered at the same level as the fixed effects. T statistics are in parentheses. ***, **, and * denote 1\%, 5\%, and 10\% (two-tailed) significance level respectively. Variable definitions are in the Appendix. Coefficients of interest in Panel A are in bold.
    \end{tablenotes}
  \end{threeparttable}
\end{table}

\begin{table}
\scriptsize
\captionof{table}{The relative importance of tax planning among competitive strategies (all variables standardized)}\label{t:horserace1}
  \begin{threeparttable}

\begin{tabular*}{\textwidth}{@{\extracolsep{\fill}}l*{4}{c}}
\toprule
\hline
\multicolumn{5}{l}{\textbf{Panel A: Horserace regression}}    \\
             & \multicolumn{4}{c}{\textit{Dependent variable: Alpha}}                                    \\ \cline{2-5}
               & n=1  & n=3      & n=1       & n=3     \\ \cline{2-5}
                             & (1)          & (2)          & (3)          & (4)   \\
$s(DCETRn)$         &0.0286***  & 0.0570*** & 0.0281***  & 0.0535***  \\
                    &(4.65)     & (6.72)    & (5.39)     & (7.83)     \\
$s(BTPMn)$          &0.0844***  & 0.0830*** & 0.0772***  & 0.0781***  \\
                    &(9.09)     & (5.69)    & (11.66)    & (6.77)     \\
$s(Growthn)$        &0.2027***  & -0.0293   & 0.1976***  & -0.0329*   \\
                    &(10.58)    & (-1.38)   & (14.53)    & (-1.86)    \\
$s(\Delta INNOVn)$  &0.0607***  & 0.0335*** & 0.0518***  & 0.0293***  \\
                    &(6.86)     & (3.24)    & (5.92)     & (2.77)     \\
$s(\Delta COGSn)$   &-0.1616*** & -0.0108   & -0.1561*** & 0.0149     \\
                    &(-7.64)    & (-1.24)   & (-12.11)   & (1.34)     \\
$s(\Delta SG\&An)$  &-0.1221*** & -0.0105   & -0.1125*** & 0.0183*    \\
                    &(-7.76)    & (-1.28)   & (-9.66)    & (1.71)     \\
$s(\Delta XINTn)$   &-0.0391*** & -0.0070   & -0.0416*** & -0.0012    \\
                    &(-3.78)    & (-0.82)   & (-5.36)    & (-0.14)    \\   \hline
Observations        & 38606     & 31208     & 37761      & 30666      \\
R-squared           & 0.184      & 0.058     & 0.288      & 0.188          \\
Controls     & \checkmark & \checkmark  &\checkmark & \checkmark     \\
Year FE              & \checkmark  & \checkmark  & \checkmark  & \checkmark   \\
Industry FE       & \checkmark  & \checkmark    &   &   \\
Firm FE    & &    & \checkmark   & \checkmark  \\
Cluster             & Year \& Ind.   & Year \& Ind.  & Year \& Firm & Year \& Firm   \\ \hline
\end{tabular*}

\vspace{1em}

\begin{tabular*}{\textwidth}{@{\extracolsep{\fill}}l*{6}{c}}
\hline
\multicolumn{7}{l}{\textbf{Panel B: Economic significance evaluation using within fixed effects variations}}    \\
             & \multicolumn{2}{c}{\textit{$SD$ within FE}}  & \multicolumn{2}{c}{\textit{Effect ($SD \times |Coef|$)}}  & \multicolumn{2}{c}{\textit{95\% confidence interval}}                                    \\ \cline{2-3} \cline{4-5} \cline{6-7}
             & n=1  & n=3     & n=1      & n=3   & n=1   & n=3     \\ \cline{2-7}
                             & (1)          & (2)          & (3)          & (4)          & (5)          & (6)     \\
\textit{Variations within industries} &&&&&&\\
\multicolumn{1}{r}{$DCETRn$}         &0.1195 & 0.1159 & 0.0034 & 0.0066 & [0.0019, 0.0049] & [0.0046, 0.0086] \\
\multicolumn{1}{r}{$BTPMn$}          &0.0507 & 0.0519 & 0.0043 & 0.0043 & [0.0033, 0.0052] & [0.0028, 0.0059] \\
\multicolumn{1}{r}{$Growthn$}        &0.1882 & 0.5506 & 0.0381 & 0.0161 & [0.0308, 0.0455] & [-0.0078, 0.0400] \\
\multicolumn{1}{r}{$\Delta INNOVn$}  &0.0650 & 0.0942 & 0.0039 & 0.0032 & [0.0028, 0.0051] & [0.0012, 0.0052] \\
\multicolumn{1}{r}{$\Delta COGSn$}   &0.0284 & 0.0442 & 0.0046 & 0.0005 & [0.0034, 0.0058] & [-0.0003, 0.0013] \\
\multicolumn{1}{r}{$\Delta SG\&An$}  &0.0225 & 0.0350 & 0.0027 & 0.0004 & [0.0020, 0.0035] & [-0.0002, 0.0010] \\
\multicolumn{1}{r}{$\Delta XINTn$}   &0.0066 & 0.0107 & 0.0003 & 0.0001 & [0.0001, 0.0004] & [-0.0001, 0.0003] \\
\textit{Variations within firms} &&&&&&\\
\multicolumn{1}{r}{$DCETRn$}         &0.1143 & 0.1052 & 0.0032 & 0.0056 & [0.0020, 0.0044] & [0.0042, 0.0071] \\
\multicolumn{1}{r}{$BTPMn$}          &0.0481 & 0.0453 & 0.0037 & 0.0035 & [0.0031, 0.0044] & [0.0025, 0.0046] \\
\multicolumn{1}{r}{$Growthn$}        &0.1612 & 0.3884 & 0.0319 & 0.0128 & [0.0274, 0.0363] & [-0.0013, 0.0269] \\
\multicolumn{1}{r}{$\Delta INNOVn$}  &0.0626 & 0.0850 & 0.0032 & 0.0025 & [0.0021, 0.0044] & [0.0006, 0.0043] \\
\multicolumn{1}{r}{$\Delta COGSn$}   &0.0263 & 0.0364 & 0.0041 & 0.0005 & [0.0034, 0.0048] & [-0.0003, 0.0014] \\
\multicolumn{1}{r}{$\Delta SG\&An$}  &0.0207 & 0.0284 & 0.0023 & 0.0005 & [0.0018, 0.0028] & [-0.0001, 0.0011] \\
\multicolumn{1}{r}{$\Delta XINTn$}   &0.0061 & 0.0089 & 0.0003 & 0.0000 & [0.0002, 0.0004] & [-0.0002, 0.0002] \\
\hline
\bottomrule
\end{tabular*}
    \begin{tablenotes}
      \scriptsize
      \item This table reports the horserace regressions comparing tax planning innovations with other performance improvements. All variables are standardized to zero mean and unit standard deviation, denoted $s(\cdot)$. Panel A reports the regression coefficients. Columns (1) and (2) use industry fixed effects and Columns (3) and (4) firm fixed effects. Panel B evaluates economic significance within fixed effects. Columns (1) and (2) report each variable's standard deviation within fixed effects, Columns (3) and (4) the economic significance (that standard deviation times the absolute coefficient), and Columns (5) and (6) the corresponding 95\% confidence intervals, formed by scaling the coefficient's confidence interval by the same standard deviation. $n$ is the length of the measurement window. The observations are at the firm-year level, and the sample is restricted to non-singletons with fixed effects. All control variables from Table \ref{t:main_new} are included, along with changes in R\&D and advertising intensity. $\Delta INNOVn$ is the change in the economic value of a firm's innovation. Standard errors are clustered at the same level as the fixed effects, and $t$-statistics are in parentheses. ***, **, and * denote 1\%, 5\%, and 10\% (two-tailed) significance. Variable definitions are in the Appendix.
    \end{tablenotes}

\end{threeparttable}

\end{table}

\begin{table}
\footnotesize
\captionof{table}{Variance decomposition}\label{t:ancova}
  \begin{threeparttable}
\begin{tabular*}{\textwidth}{@{\extracolsep{\fill}}lccccccccc}
\toprule
\hline
             & \multicolumn{9}{c}{\textit{Dependent variable: Alpha}}                                    \\ \cline{2-10}
                & (1)   & (2)  & (3)  & (4)  & (5)  & (6)  & (7)  & (8)  & (9)  \\
Year FE         & 1.000 &      &      &      & 0.088& 0.038&      & 0.079& 0.037
\\
Ind FE          &       & 1.000&      &      & 0.019&      &      & 0.015&
\\
Firm FE         &       &      & 1.000&      &      & 0.487&      &      & 0.440
\\
$DCETR1$  &       &      &      & 0.023& 0.018& 0.007& 0.007& 0.005& 0.002
\\
$BTPMn$     &       &      &      & 0.215& 0.195& 0.076& 0.030& 0.028& 0.012
\\
$Growth$        &       &      &      & 0.185& 0.178& 0.078& 0.092& 0.093& 0.044
\\
$\Delta INNOV$  &       &      &      & 0.034& 0.031& 0.011& 0.023& 0.022& 0.008
\\
$\Delta COGS$   &       &      &      &      &      &      & 0.114& 0.107& 0.048
\\
$\Delta SG\&A$  &       &      &      &      &      &      & 0.065& 0.060& 0.023
\\
$\Delta XINT$   &       &      &      &      &      &      & 0.012& 0.009& 0.005
\\
Controls        &       &      &      & 0.544& 0.472& 0.302& 0.657& 0.582& 0.381\\ \hline
R-squared       & 0.015 &0.008 & 0.179& 0.138 &0.155& 0.297& 0.162& 0.179& 0.315 \\ \hline
\bottomrule
\end{tabular*}
    \begin{tablenotes}
      \scriptsize
      \item This table reports the analysis of covariance (ANCOVA) of \alphav{}. Each cell reports a variable's (or category's) partial sum of squares as a share of the variation the model explains, except the last row, which reports the R-squared. The cells in each column therefore sum to one, apart from the last row. $\Delta INNOV$ is the change in the economic value of a firm's innovation. Columns (7) to (9) include changes in R\&D and advertising in the controls. Variable definitions are in the Appendix. %
    \end{tablenotes}

\end{threeparttable}

\end{table}

\begin{table}
\footnotesize
\captionof{table}{Tax planning competitive advantage and market reactions to the TCJA}\label{t:event}
  \begin{threeparttable}
\begin{tabular*}{\textwidth}{@{\extracolsep{\fill}}l*{6}{c}}
\toprule
\hline
             & \multicolumn{5}{c}{\textit{Dependent variable: Total CARs of TCJA events}}                                    \\ \cline{2-6}

                             & (1)          & (2)          & (3)          & (4)  &(5) \\
$DTAR$          & -0.0587*** & -0.0574** & -0.0575*** & -0.0576** & -0.0626** \\
                & (-2.90)    & (-2.67)   & (-2.86)    & (-2.56)   & (-2.74)   \\
\(CETR1_{Pre}\)        &&&&&    -0.0698   \\
                    &&&& &      (-1.61)   \\
\(CETR3_{Pre}\)        &&&& &   0.1118    \\
                     &&&&  &    (1.28)    \\
\(CETR5_{Pre}\)        &&&& &   -0.0570   \\
                    &&&&  &     (-0.77)   \\  \hline
Observations & 424        & 424       & 424        & 424       & 415       \\
R-squared    & 0.274      & 0.317     & 0.306      & 0.343     & 0.355    \\
Pre-TCJA Controls     &  & \checkmark  & & \checkmark & \checkmark       \\
Post-TCJA Controls     &  &   & \checkmark& \checkmark & \checkmark     \\
Industry FE       & \checkmark  & \checkmark   & \checkmark & \checkmark & \checkmark  \\
Cluster             &   Ind.   &  Ind.  &   Ind.   &     Ind.   &     Ind. \\ \hline
\bottomrule
\end{tabular*}
    \begin{tablenotes}
      \scriptsize
      \item This table reports the relation between TCJA market reactions and the competitive advantage from tax planning before TCJA. $DTAR$ is the firm-level relation between DCETR1 and \alphav{} before TCJA, estimated for firms with at least 15 observations in the time series to obtain a sufficient degree of freedom when adding the control variables to the firm-level regression. ``Pre-(post-)TCJA Controls'' are the control variables measured in 2016 (2018). Standard errors are clustered by Fama-French 30 industries and fiscal years. The observations are at the firm-year level. The sample is restricted to non-singletons with the presence of fixed effects.  T statistics are in parentheses. ***, **, and * denote 1\%, 5\%, and 10\% (two-tailed) significance level respectively. The list of the control variables and variable definitions are in the Appendix. The event dates follow Figure 1 of \citet{gaertner2020making} and include the Unified Framework's reveal (09/27/2017), the TCJA's introduction to the House (11/02/2017), its House passage (11/16/2017), Senate passage (12/02/2017), the joint conference committee report (12/15/2017), and the Senate's finalization (12/20/2017).
    \end{tablenotes}

\end{threeparttable}

\end{table}

\begin{table}
\footnotesize
\captionof{table}{The Tax Cuts and Jobs Act and the excess returns to cross-border tax planning}\label{t:did}
  \begin{threeparttable}
\begin{tabular*}{\textwidth}{@{\extracolsep{\fill}}l*{4}{c}}
\toprule
\hline
                                 & \multicolumn{4}{c}{\textit{Dependent variable: Alpha}} \\ \cline{2-5}
                                 & (1)        & (2)        & (3)        & (4)        \\ \hline
$DCETR \times FSale \times Post$  & \textbf{-0.0128**}  & \textbf{-0.0121*}   & \textbf{-0.0162**}  & \textbf{-0.0158**}  \\
                                 & \textbf{(-2.94)}    & \textbf{(-2.20)}    & \textbf{(-3.12)}    & \textbf{(-2.83)}    \\
$DCETR \times Post$               &  0.0049*   &  0.0046**  &  0.0048*   &  0.0049**  \\
                                 & (2.19)     & (2.57)     & (2.09)     & (3.18)     \\
$DCETR \times FSale$              &  0.0095**  &  0.0102**  &  0.0096**  &  0.0103**  \\
                                 & (2.72)     & (2.46)     & (2.80)     & (2.63)     \\
$DCETR$                           & -0.0012    & -0.0020    & -0.0012    & -0.0019    \\
                                 & (-0.78)    & (-1.48)    & (-0.76)    & (-1.43)    \\ \hline
Post window                      & 2018--2020 & 2018--2020 & 2018--2021 & 2018--2021 \\
Controls                         & \checkmark & \checkmark & \checkmark & \checkmark \\
Year FE                          & \checkmark & \checkmark & \checkmark & \checkmark \\
Industry FE                      & \checkmark &            & \checkmark &            \\
Firm FE                          &            & \checkmark &            & \checkmark \\
Cluster                          & Year \& Ind. & Year \& Firm & Year \& Ind. & Year \& Firm \\
Observations                     & 6,302      & 6,275      & 6,960      & 6,932      \\
R-squared                        & 0.116      & 0.280      & 0.117      & 0.270      \\ \hline
\bottomrule
\end{tabular*}
  \begin{tablenotes}[flushleft]
  \footnotesize
  \item This table reports difference-in-differences estimates of how the Tax Cuts and Jobs Act (TCJA) changed the relation between unexpected tax planning ($DCETR$) and excess returns ($\alphav$) across firms with differing foreign-sales intensity, which proxies for a firm's exposure to the reform's international tax provisions. $FSale$ is the ratio of foreign to total sales, held fixed at its fiscal-2016 (pre-TCJA) value so that treatment intensity is predetermined. $Post$ equals one for fiscal years after 2017. The coefficient of interest is the triple interaction $DCETR \times FSale \times Post$. Columns (1) and (2) use the 2018--2020 post window; columns (3) and (4) extend it through 2021. All specifications include the control variables of Equation \ref{emodel:1}, year fixed effects, and either industry (Fama--French 30) or firm fixed effects. Continuous variables are winsorized at the 1st and 99th percentiles. The sample comprises firms with a fiscal-2016 observation over 2014--2021. $t$-statistics based on standard errors clustered at the level of the fixed effects are in parentheses. *, **, and *** denote two-tailed significance at the 10\%, 5\%, and 1\% levels.
  \end{tablenotes}
  \end{threeparttable}
\end{table}

\begin{table}
\scriptsize
\captionof{table}{Cross-sectional determinants of tax planning competitive advantage}\label{t:cs1}
  \begin{threeparttable}
\begin{tabular*}{\textwidth}{@{\extracolsep{\fill}}l*{5}{c}}
\toprule
\hline
\multicolumn{5}{l}{\textbf{Panel A: Availability of R\&D projects}}    \\
             & \multicolumn{4}{c}{\textit{Dependent variable: Alpha}}                                    \\ \cline{2-5}
               & n=1       & n=3        & n=1       & n=3  \\ \cline{2-5}
                             & (1)          & (2)          & (3)          & (4)    \\
$DCETRn$            & 0.0029*** & 0.0037*** & 0.0029*** & 0.0032*** \\
                    & (8.04)    & (7.28)    & (7.96)    & (5.45)    \\
$\Delta R\&DINTn$   & -0.0059   & -0.0038   & -0.0084   & -0.0037   \\
                    & (-0.71)   & (-0.77)   & (-0.90)   & (-0.50)   \\
$DCETRn \times \Delta R\&DINTn $ & \textbf{0.0112} & \textbf{0.0987***} & \textbf{0.0098} & \textbf{0.1115***} \\
                                & \textbf{(0.37)} & \textbf{(3.01)}    & \textbf{(0.33)} & \textbf{(3.60)}    \\ \hline
Observations        & 42310     & 37362     & 41317     & 36660     \\
R-squared           & 0.156     & 0.058     & 0.265     & 0.184       \\
Controls     & \checkmark & \checkmark  &\checkmark & \checkmark     \\
Year FE              & \checkmark  & \checkmark  & \checkmark  & \checkmark   \\
Industry FE       & \checkmark  & \checkmark    &   &   \\
Firm FE    & &    & \checkmark   & \checkmark  \\
Cluster             & Year \& Ind.   & Year \& Ind.  & Year \& Firm & Year \& Firm   \\ \hline \\

\multicolumn{5}{l}{\textbf{Panel B: Income shifting}}    \\
             & \multicolumn{4}{c}{\textit{Dependent variable: Alpha}}                      \\ \cline{2-5}
               & n=1   & n=3       & n=1        & n=3      \\ \cline{2-5}
                             & (1)          & (2)          & (3)          & (4)    \\
$DCETRn$                &0.0030*** & 0.0038*** & 0.0030*** & 0.0033*** \\
                        &(8.15)    & (7.86)    & (8.07)    & (5.87)    \\
$\Delta FSn$            & -0.0003   & -0.0004   & -0.0003   & -0.0009   \\
                        & (-0.31)   & (-0.52)   & (-0.34)   & (-1.40)   \\
$DCETRn \times \Delta FSn$  & \textbf{-0.0021} & \textbf{0.0020} & \textbf{-0.0056} & \textbf{-0.0020} \\
                            & \textbf{(-0.31)} & \textbf{(0.28)} & \textbf{(-0.89)} & \textbf{(-0.28)} \\ \hline
Observations          & 42310            & 37362           & 41317            & 36660            \\
R-squared             & 0.156            & 0.057           & 0.265            & 0.183       \\
Controls     & \checkmark & \checkmark  &\checkmark & \checkmark     \\
Year FE              & \checkmark  & \checkmark  & \checkmark  & \checkmark   \\
Industry FE       & \checkmark  & \checkmark    &   &   \\
Firm FE    & &    & \checkmark   & \checkmark  \\
Cluster             & Year \& Ind.   & Year \& Ind.  & Year \& Firm & Year \& Firm   \\ \hline \\

\multicolumn{5}{l}{\textbf{Panel C: New tax haven operation}}                      \\
             & \multicolumn{4}{c}{\textit{Dependent variable: Alpha}}                                    \\ \cline{2-5}
             & n=1    & n=3       & n=1        & n=3       \\ \cline{2-5}
                             & (1)          & (2)          & (3)          & (4)    \\
$DCETRn$         &0.0029***  & 0.0038***  & 0.0026*** & 0.0035*** \\
                        &(5.71)     & (5.55)     & (5.17)    & (4.70)    \\
$NewHaven$              & -0.0003*** & -0.0002*** & -0.0000   & -0.0001   \\
                        &(-3.24)    & (-3.13)    & (-0.57)   & (-0.72)   \\
$DCETRn \times NewHaven$& \textbf{0.0002} & \textbf{-0.0001} & \textbf{0.0008} & \textbf{-0.0006} \\
                        & \textbf{(0.27)} & \textbf{(-0.15)} & \textbf{(1.24)} & \textbf{(-0.62)} \\ \hline
Observations            & 42310      & 37362      & 41317     & 36660     \\
R-squared               &0.156      & 0.057      & 0.265     & 0.183        \\
Controls     & \checkmark & \checkmark  &\checkmark & \checkmark     \\
Year FE              & \checkmark  & \checkmark  & \checkmark  & \checkmark   \\
Industry FE       & \checkmark  & \checkmark    &   &   \\
Firm FE    & &    & \checkmark   & \checkmark  \\
Cluster             & Year \& Ind.   & Year \& Ind.  & Year \& Firm & Year \& Firm   \\ \hline \\

\end{tabular*}
  \end{threeparttable}
\end{table}

\pagebreak \newpage

\begin{table}
\scriptsize
 \begin{threeparttable}
\begin{tabular*}{\textwidth}{@{\extracolsep{\fill}}l*{5}{c}}

(Continue) &&&&\\
\hline
\multicolumn{5}{l}{\textbf{Panel D: Tax service from auditors}}                      \\
             & \multicolumn{4}{c}{\textit{Dependent variable: Alpha}}                                    \\ \cline{2-5}
             & \multicolumn{2}{c}{\textit{Industry fixed effects}}  & \multicolumn{2}{c}{\textit{Firm fixed effects}}                                    \\ \cline{2-3} \cline{4-5}
             & n=1    & n=3       & n=1        & n=3       \\ \cline{2-5}
                             & (1)          & (2)          & (3)          & (4)    \\
$DCETRn$         & 0.0036*** & 0.0032*** & 0.0033*** & 0.0033** \\
                        & (4.31)    & (4.62)    & (3.64)    & (2.80)   \\
$TaxFeen$               & -0.0000   & -0.0000   & -0.0000   & 0.0000   \\
                        & (-0.30)   & (-1.41)   & (-0.41)   & (0.11)   \\
$DCETRn \times TaxFeen $ & \textbf{-0.0001} & \textbf{-0.0000} & \textbf{-0.0001} & \textbf{-0.0001} \\
                        & \textbf{(-1.26)} & \textbf{(-0.72)} & \textbf{(-0.89)} & \textbf{(-0.89)} \\ \hline
Observations            & 28933            & 23733            & 28215            & 23341            \\
R-squared               & 0.170            & 0.048            & 0.280            & 0.166       \\  \hline
Controls     & \checkmark & \checkmark  &\checkmark & \checkmark     \\
Year FE              & \checkmark  & \checkmark  & \checkmark  & \checkmark   \\
Industry FE       & \checkmark  & \checkmark    &   &   \\
Firm FE    & &    & \checkmark   & \checkmark  \\
Cluster             & Year \& Ind.   & Year \& Ind.  & Year \& Firm & Year \& Firm   \\ \hline

\\
\multicolumn{5}{l}{\textbf{Panel E: Financial constraints}}                      \\
             & \multicolumn{4}{c}{\textit{Dependent variable: Alpha}}                                    \\ \cline{2-5}
             & \multicolumn{2}{c}{\textit{Industry fixed effects}}  & \multicolumn{2}{c}{\textit{Firm fixed effects}}                                    \\ \cline{2-3} \cline{4-5}
             & n=1    & n=3       & n=1        & n=3       \\ \cline{2-5}
                             & (1)          & (2)          & (3)          & (4)    \\
$DCETRn$         & 0.0003     & 0.0015*   & 0.0003     & 0.0013*    \\
                        & (0.52)     & (1.97)    & (0.46)     & (1.77)     \\
$KZIndexn$              & -0.0001*** & -0.0000*  & -0.0004*** & -0.0004*** \\
                        & (-3.20)    & (-1.87)   & (-7.80)    & (-5.99)    \\
$DCETRn \times KZIndexn $ & \textbf{0.0004***} & \textbf{0.0004***} & \textbf{0.0003***} & \textbf{0.0003***} \\
                           & \textbf{(4.54)}    & \textbf{(3.12)}    & \textbf{(3.41)}    & \textbf{(3.46)}    \\ \hline
Observations            & 39829      & 34230     & 38821      & 33533      \\
R-squared               & 0.130      & 0.052     & 0.255      & 0.193        \\  \hline
Controls     & \checkmark & \checkmark  &\checkmark & \checkmark     \\
Year FE              & \checkmark  & \checkmark  & \checkmark  & \checkmark   \\
Industry FE       & \checkmark  & \checkmark    &   &   \\
Firm FE    & &    & \checkmark   & \checkmark  \\
Cluster             & Year \& Ind.   & Year \& Ind.  & Year \& Firm & Year \& Firm   \\ \hline
\bottomrule

\end{tabular*}
    \begin{tablenotes}
      \scriptsize
      \item This table reports cross-sectional determinants of the \dcetr{}-\alphav{} relation. Panel A proxies access to tax planning projects with R\&D intensity, Panels B to D examine generic tax planning knowledge, and Panel E proxies financial constraints with the decile ranking of the KZ index. The sample excludes singletons. $n$ is the length of the measurement window for the long-run ETR and other variables. Standard errors are clustered at the level of the fixed effects, and $t$-statistics are in parentheses. ***, **, and * denote significance at the 1\%, 5\%, and 10\% (two-tailed) levels. Control variables and variable definitions are in the Appendix; coefficients of interest are in bold.
    \end{tablenotes}

\end{threeparttable}

\end{table}

\clearpage

\section*{Figures} \label{sec:fig}
\addcontentsline{toc}{section}{Figures}
\setcounter{figure}{0}

\begin{figure}[h!]
    \centering
    \begin{subfigure}{0.45\textwidth}
        \includegraphics[width=\textwidth]{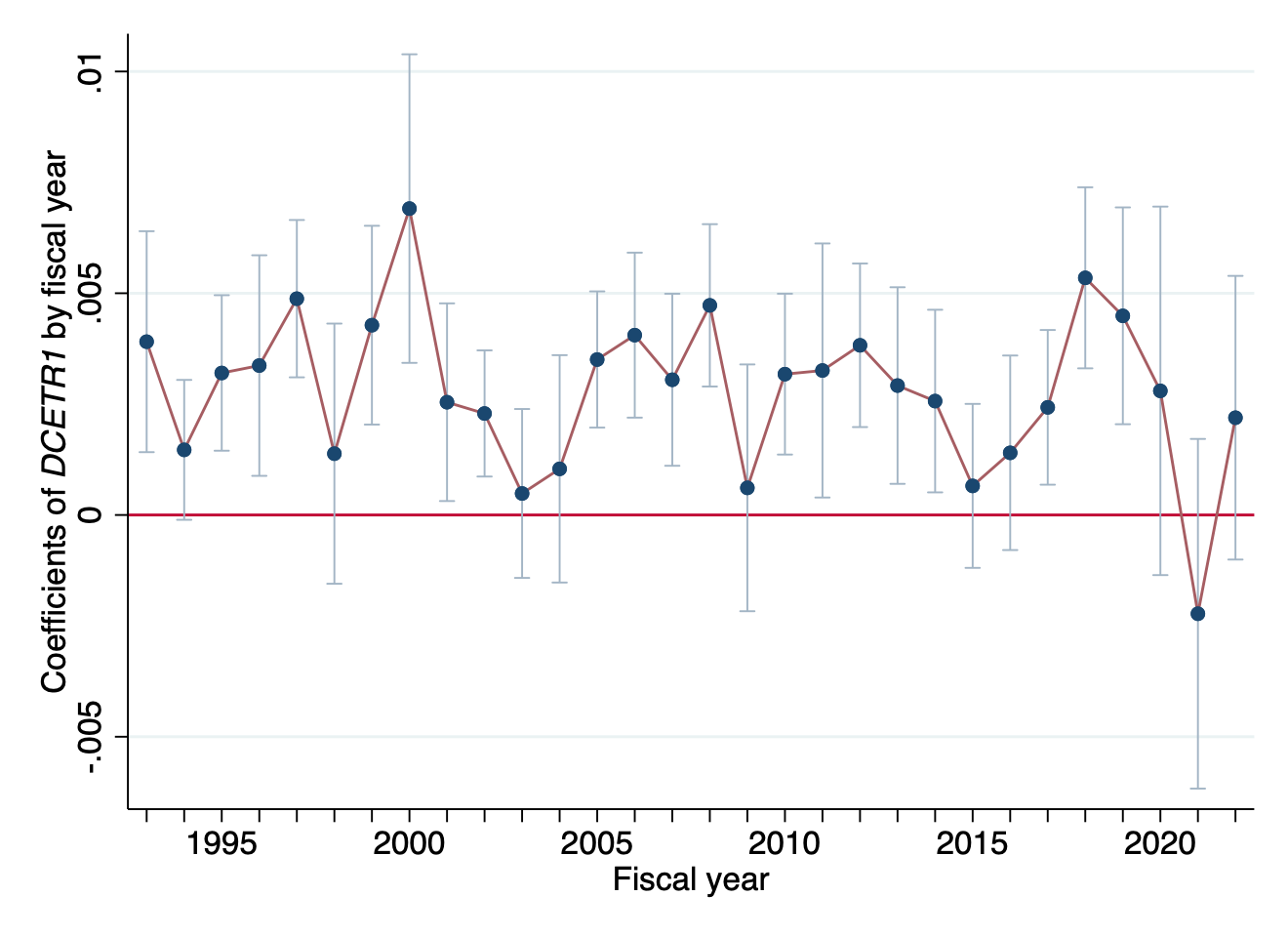}
        \caption{One-year \cetr{} (Industry FE)}
        \label{fig:time_sub1}
    \end{subfigure}
    \hfill
    \begin{subfigure}{0.45\textwidth}
        \includegraphics[width=\textwidth]{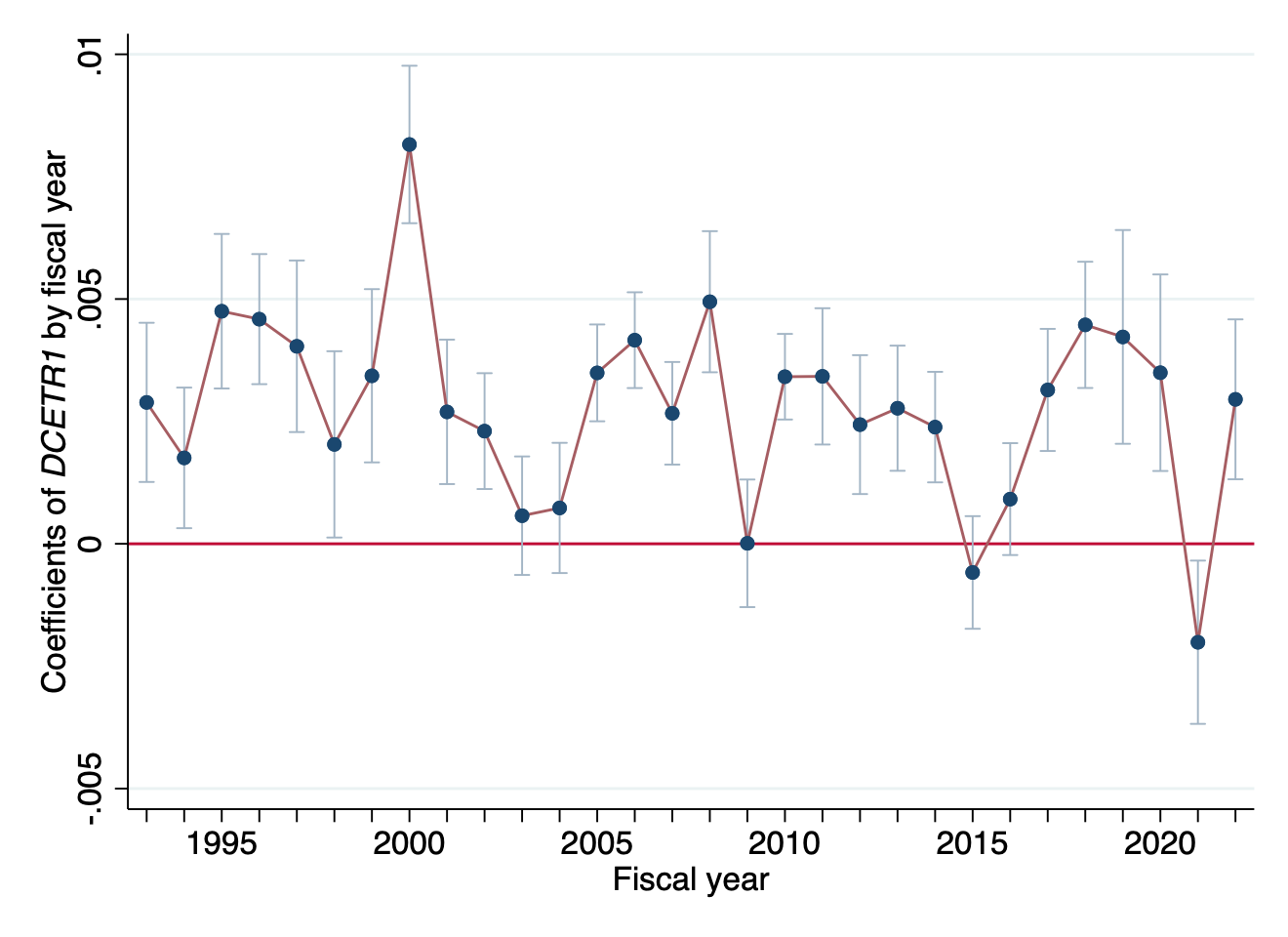}
        \caption{One-year \cetr{} (Firm FE)}
        \label{fig:time_sub2}
    \end{subfigure}
    \vspace{1em} %
    \begin{subfigure}{0.45\textwidth}
        \includegraphics[width=\textwidth]{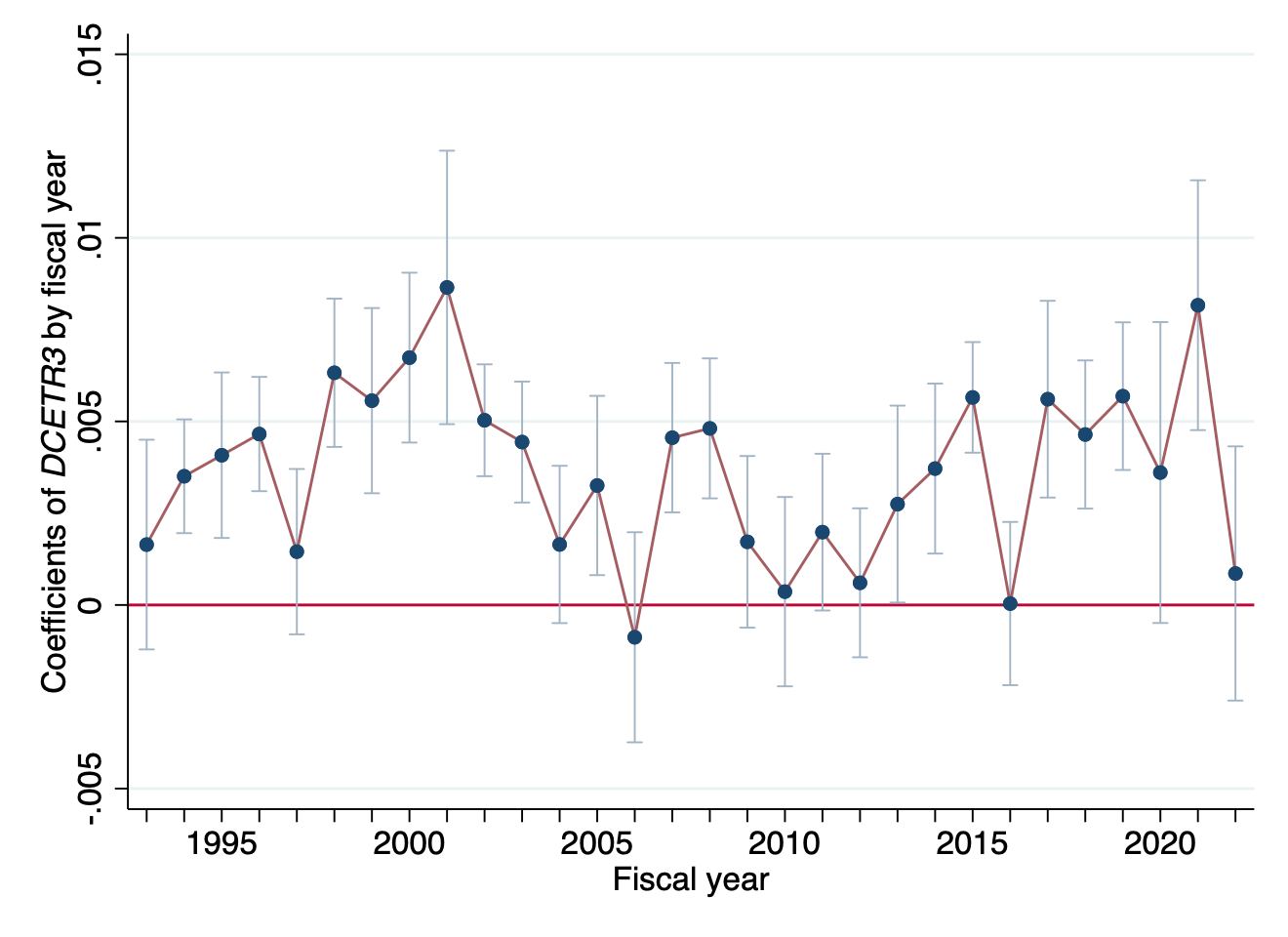}
        \caption{Three-year \cetr{} (Industry FE)}
        \label{fig:time_sub3}
    \end{subfigure}
    \hfill
    \begin{subfigure}{0.45\textwidth}
        \includegraphics[width=\textwidth]{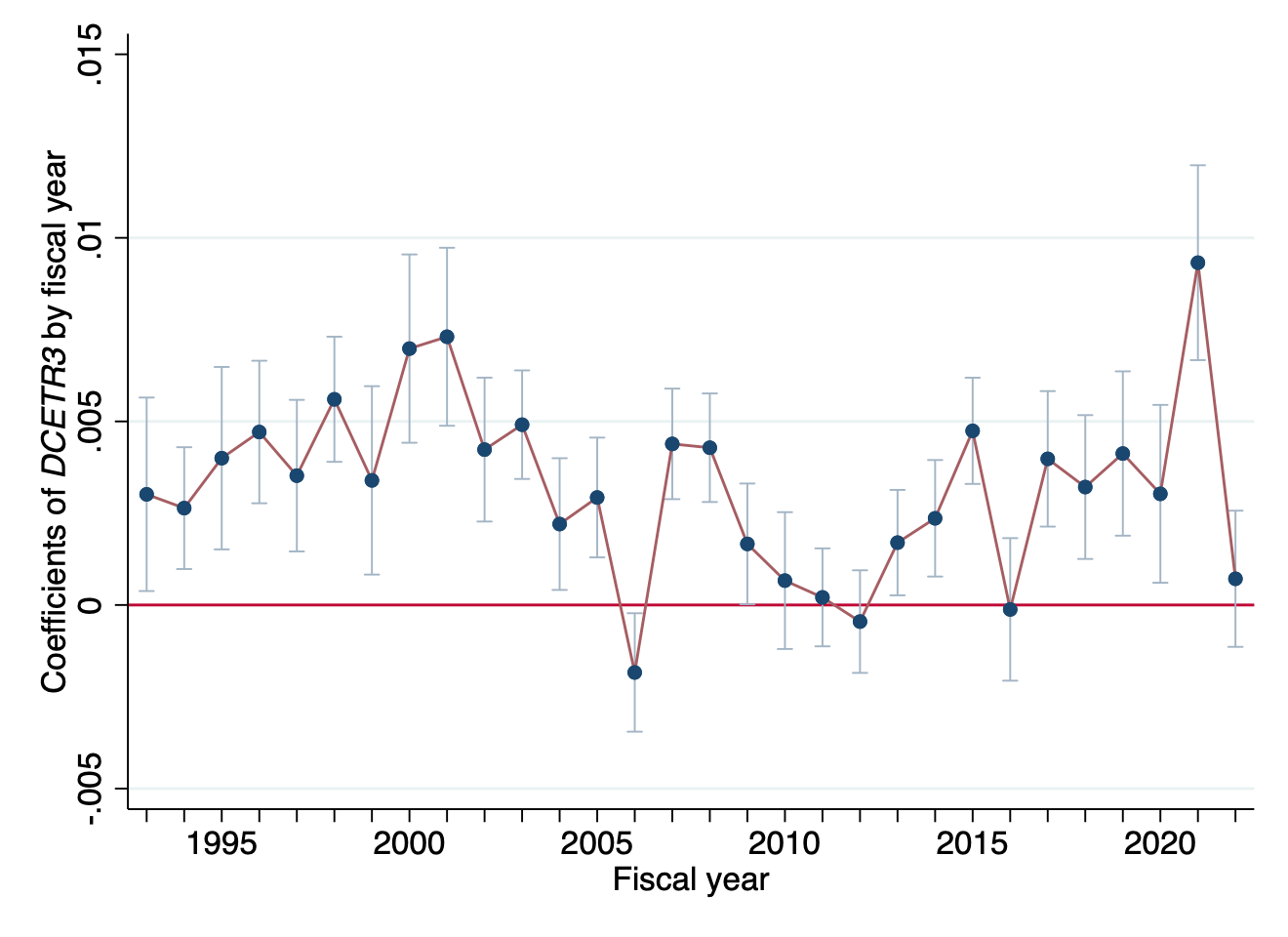}
        \caption{Three-year \cetr{} (Firm FE)}
        \label{fig:time_sub4}
    \end{subfigure}
    \caption{\dcetr{}-\alphav{} association over years}
    \label{fig:timetrend}
    \floatfoot{Each panel traces the relation between unexpected tax planning (\dcetr{}) and excess returns (\alphav{}) over the sample years. Within a panel, I estimate Equation \ref{emodel:1} with \dcetr{} interacted with fiscal-year indicators, so the \dcetr{} coefficient is free to vary by year; each plotted point is that year's coefficient. The panels differ in the \dcetr{} measurement window (one or three years) and in the fixed effects (industry, Fama--French 30, or firm); all include the control variables and year fixed effects of Equation \ref{emodel:1}, with standard errors clustered at the fixed-effect levels. The vertical bars are 90\% confidence intervals. The relation is positive in most years and shows no pronounced time trend.
}
\end{figure}

\begin{figure}[h!]
    \centering
    \begin{subfigure}{0.45\textwidth}
        \includegraphics[width=\textwidth]{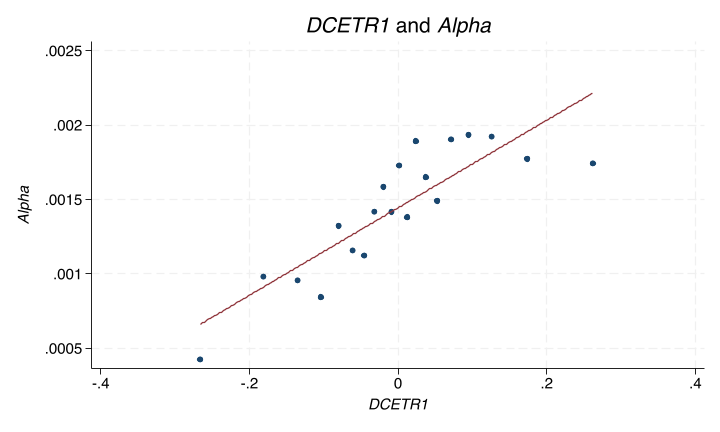}
        \caption{\dcetr[1] (Industry FE)}
        \label{fig:bin_sub1}
    \end{subfigure}
    \hfill
    \begin{subfigure}{0.45\textwidth}
        \includegraphics[width=\textwidth]{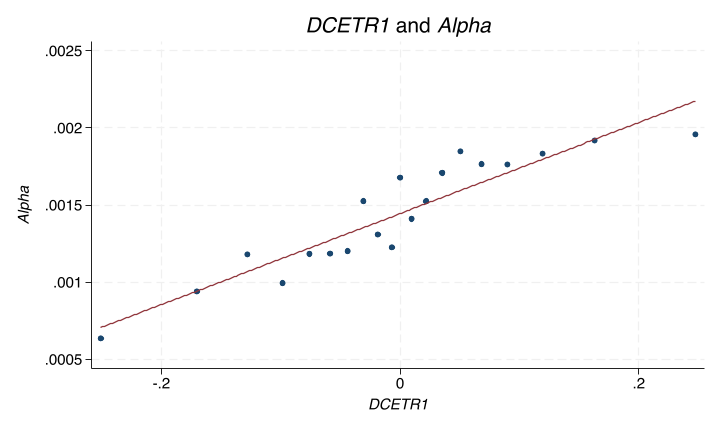}
        \caption{\dcetr[1] (Firm FE)}
        \label{fig:bin_sub2}
    \end{subfigure}
    \vspace{1em} %

    \begin{subfigure}{0.45\textwidth}
        \includegraphics[width=\textwidth]{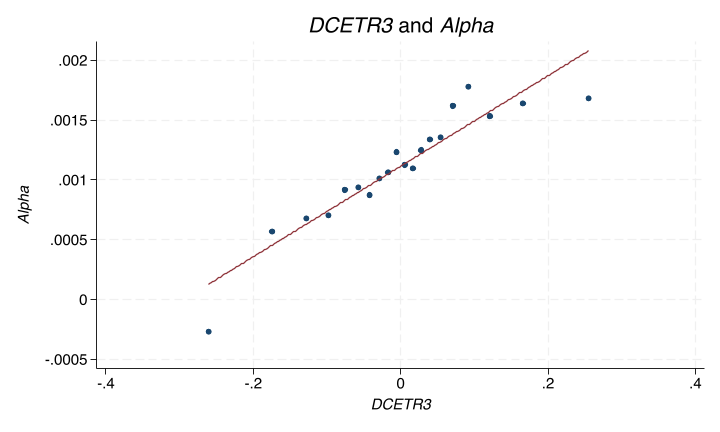}
        \caption{\dcetr[3] (Industry FE)}
        \label{fig:bin_sub3}
    \end{subfigure}
    \hfill
    \begin{subfigure}{0.45\textwidth}
        \includegraphics[width=\textwidth]{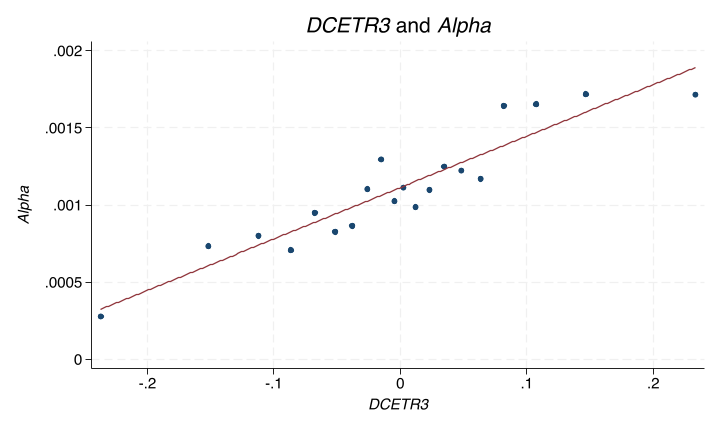}
        \caption{\dcetr[3] (Firm FE)}
        \label{fig:bin_sub4}
    \end{subfigure}

    \caption{Binned scatterplots of the \dcetr{}-\alphav{} association}
    \label{fig:bin}
    \floatfoot{The figure illustrates the binned scatterplots of the relation between \dcetr{} and \alphav{} for the one- and three-year measurement windows; the five-year window is reported in Figure \ref{f:bin_dcetr5} of the Online Appendix. Binned scatterplots are an application of the Frisch--Waugh--Lovell theorem. The procedure first regresses the y- and x-axis variables on the set of control variables, including fixed effects, and generates the residuals from those regressions. The program then groups the residualized x-variable into 20 equal-sized bins and computes the mean of the x-variable and y-variable residuals within each bin. The slope of the fit line matches the coefficient of the multivariate regression.
    }
\end{figure}

\begin{figure}[h!]
\centering
\includegraphics[width=\textwidth]{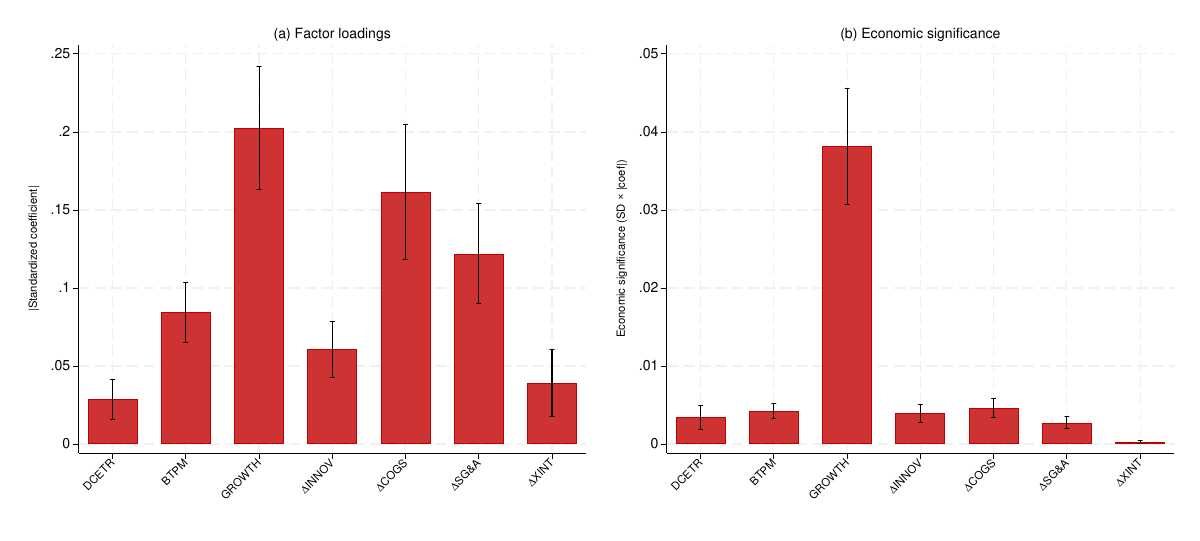}
\caption{Relative importance of tax planning innovations in the horserace}
\label{fig:horserace}
\floatfoot{This figure illustrates the relative importance of tax planning innovations among firm performance improvements in the horserace regressions. Panel (a) plots the absolute standardized coefficients (factor loadings), and Panel (b) plots their economic significance, measured as the within-industry standard deviation of each variable multiplied by the absolute value of its coefficient. The vertical lines crossing each bar are the 95\% confidence intervals. In Panel (b), each interval is the coefficient's confidence interval scaled by the same standard deviation. The regressions use industry and year fixed effects over the one-year window and include all the control variables from Table \ref{t:main_new}, along with changes in R\&D and advertising intensity. Standard errors are clustered at the industry and year level.}
\end{figure}

\begin{figure}[h!]
\centering
\includegraphics[width=0.7\textwidth]{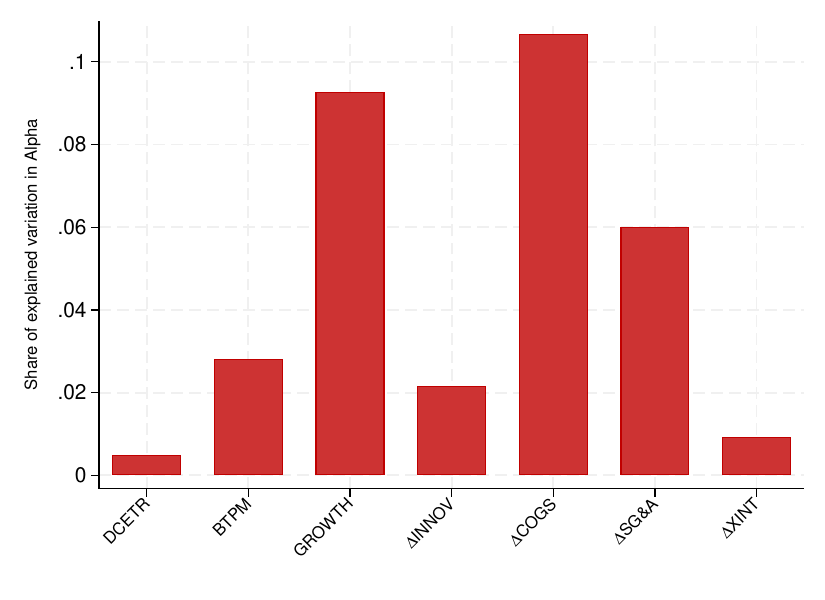}
\caption{Relative importance of tax planning innovations in the variance decomposition}
\label{fig:ancova}
\floatfoot{This figure illustrates the share of the explained variation in \alphav{} attributable to each performance improvement in the analysis of covariance. Each bar reports a variable's partial sum of squares as a fraction of the variation the model explains, taken from the full specification with year and industry fixed effects (column (8) of Table \ref{t:ancova}) over the one-year window. The regressions include all the control variables from Table \ref{t:main_new}, along with changes in R\&D and advertising intensity. Tax planning (\dcetr{}) explains the smallest share among the performance improvements.}
\end{figure}

\begin{figure}[h!]
    \centering
    \begin{subfigure}{0.45\textwidth}
        \includegraphics[width=\textwidth]{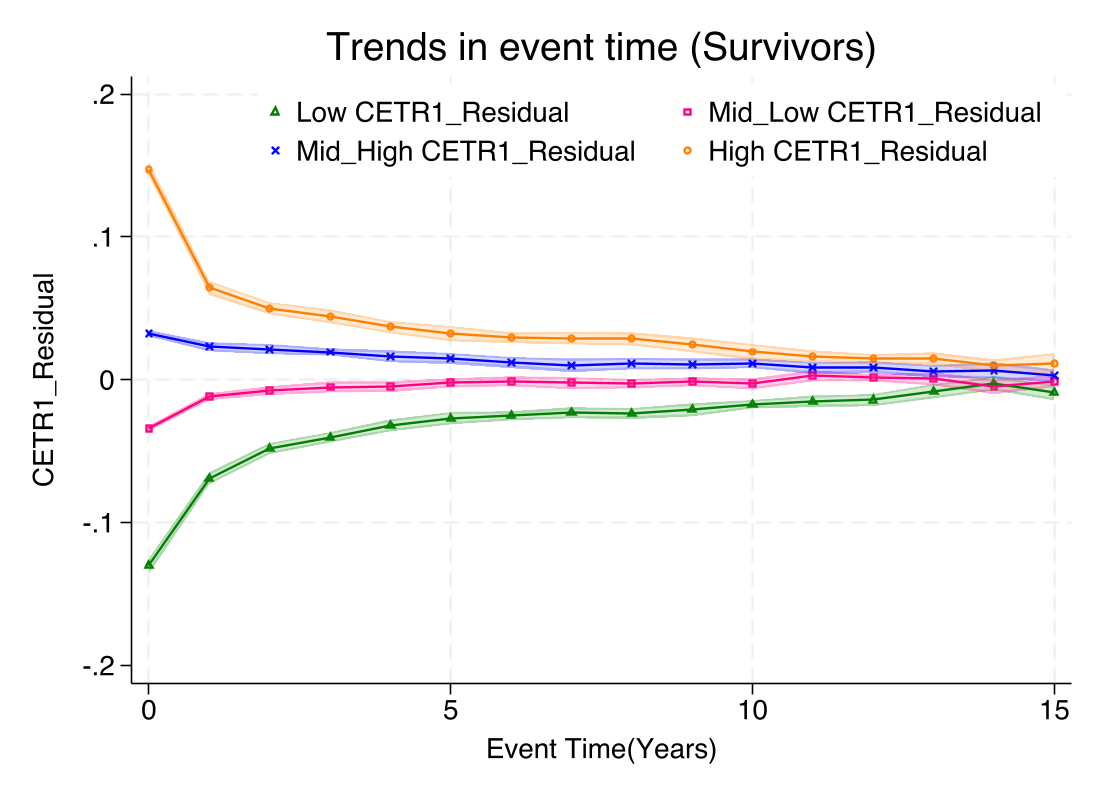}
        \caption{One-year \cetr{} (Residual)}
        \label{fig:etr_sub2}
    \end{subfigure}
    \hfill
    \begin{subfigure}{0.45\textwidth}
        \includegraphics[width=\textwidth]{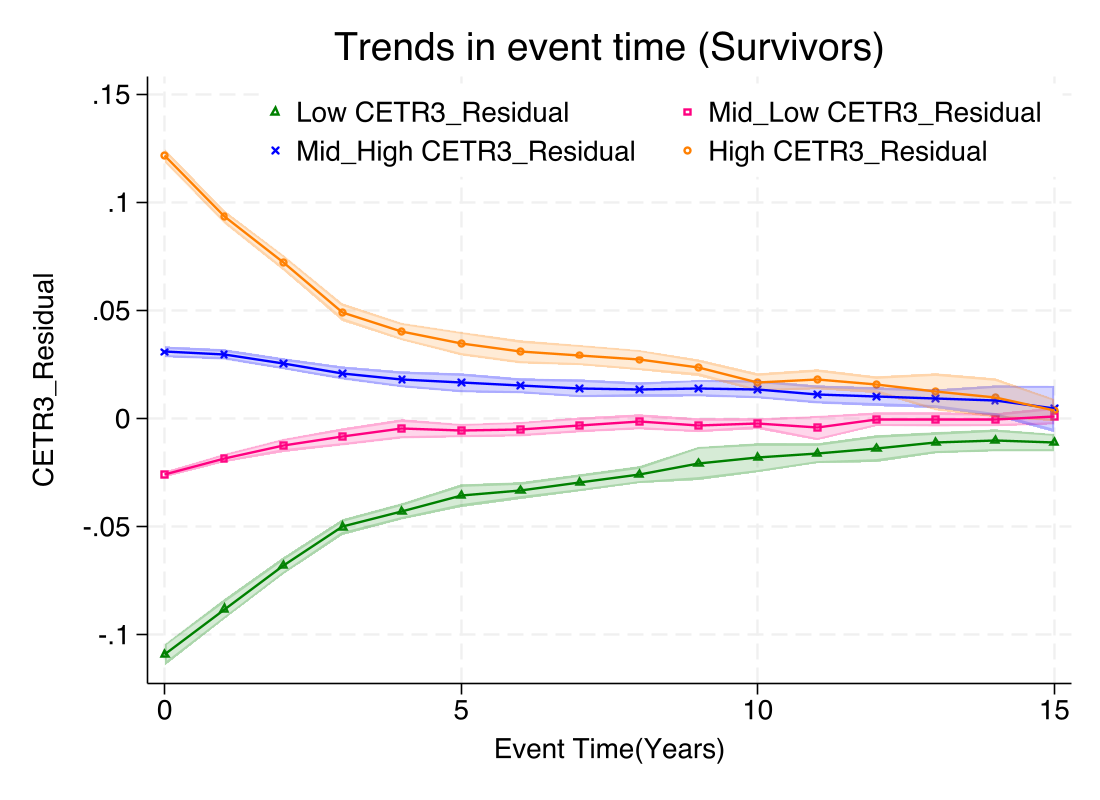}
        \caption{Three-year \cetr{} (Residual)}
        \label{fig:etr_sub4}
    \end{subfigure}
    \vspace{1em} %
    \begin{subfigure}{0.45\textwidth}
        \includegraphics[width=\textwidth]{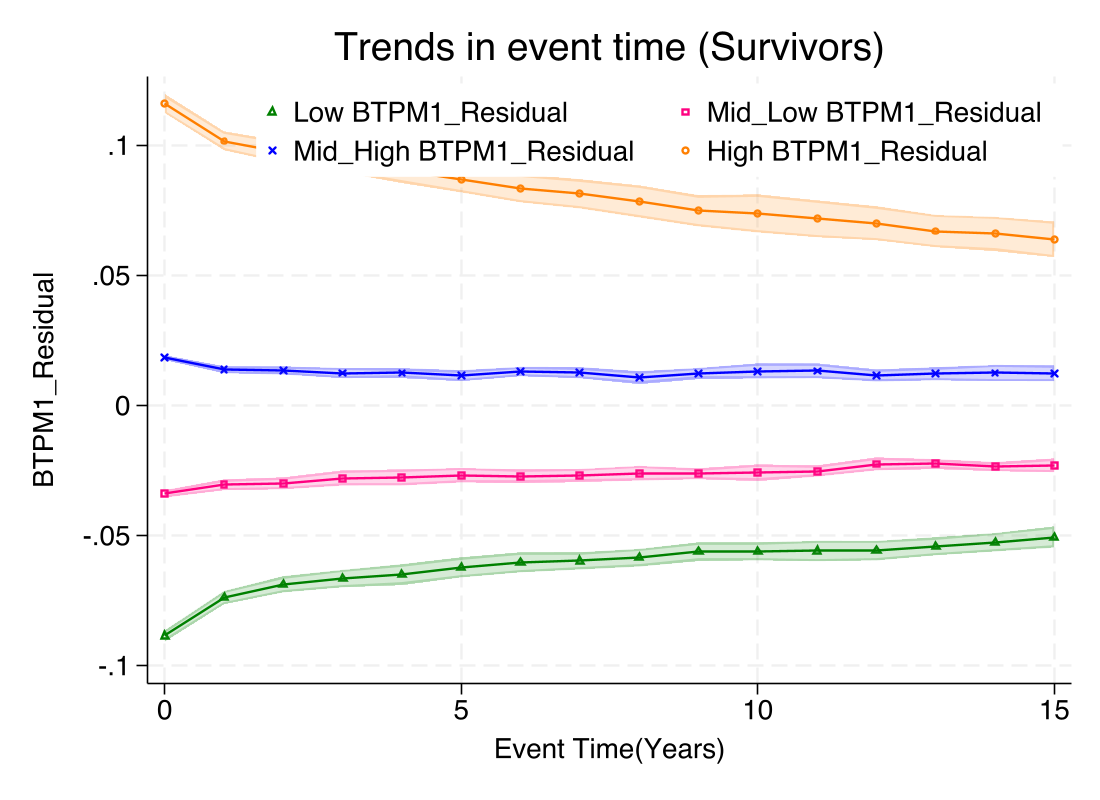}
        \caption{Pretax profit margin (Residual)}
        \label{fig:pftm_sub2}
    \end{subfigure}
    \hfill
    \begin{subfigure}{0.45\textwidth}
        \includegraphics[width=\textwidth]{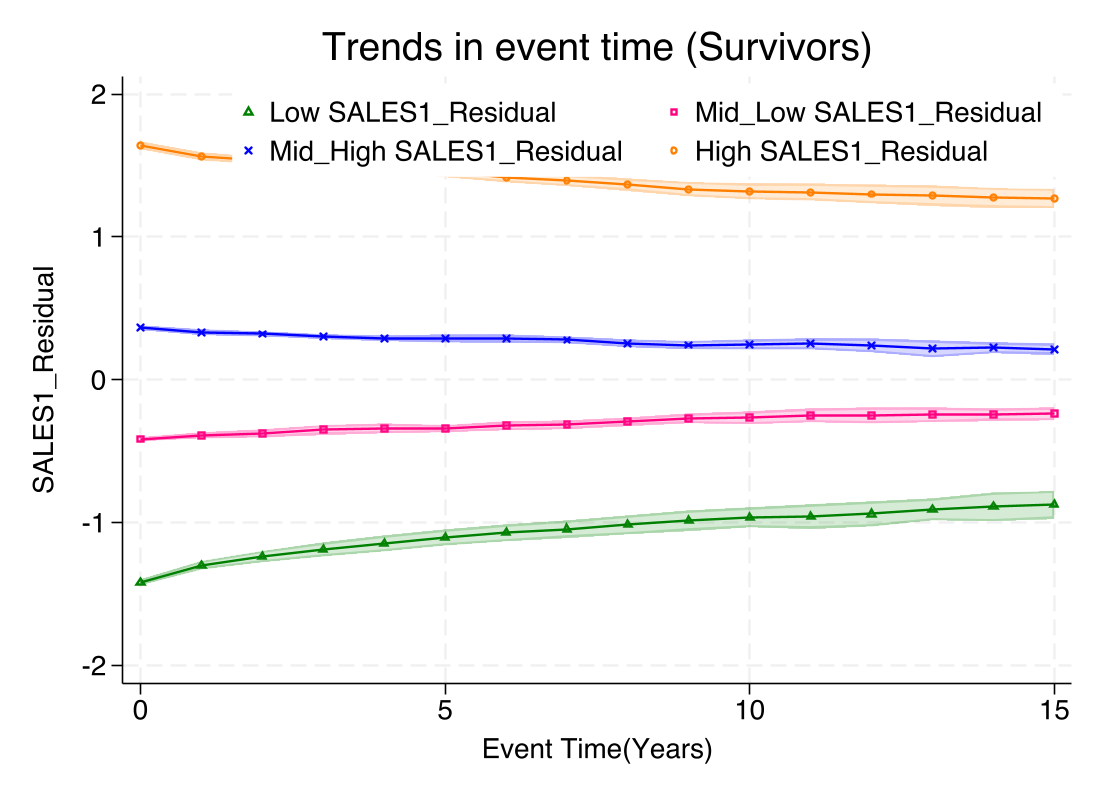}
        \caption{Sales (Residual)}
        \label{fig:pftm_sub4}
    \end{subfigure}
    \caption{Dynamics of the Residuals of Effective Tax Rates, Pre-tax Profit Margins, and Sales}
    \label{f:etr}
    \floatfoot{This figure illustrates the dynamics of the effective tax rate, pre-tax profit margin, and level of sales of four distinct portfolios over time, with year zero marking the period in which the portfolios are constituted. Specifically, I rank all firms annually based on these variables and allocate them into high, mid-high, mid-low, and low categories. Holding the portfolio fixed for the next 15 years, I compute the average value for each portfolio. This process of sorting and averaging is reiterated annually throughout the sample horizon. Subsequently, the average of these averages is calculated to derive the solid lines depicted in the figure, with the shaded areas delineating the 95\% confidence intervals. As shown, these charts plot the residuals obtained by partialling out the variations from control variables and the industry (Fama-French 30) and year fixed effects, demonstrating the convergence dynamics net of these factors. The figure uses the survivor sample, in which firms must be present for a minimum of fifteen years; Figure \ref{f:etr_all} in the Online Appendix repeats the analysis on the full sample.}
\end{figure}

\begin{figure}[h!]
\centering
\includegraphics[width=0.85\textwidth]{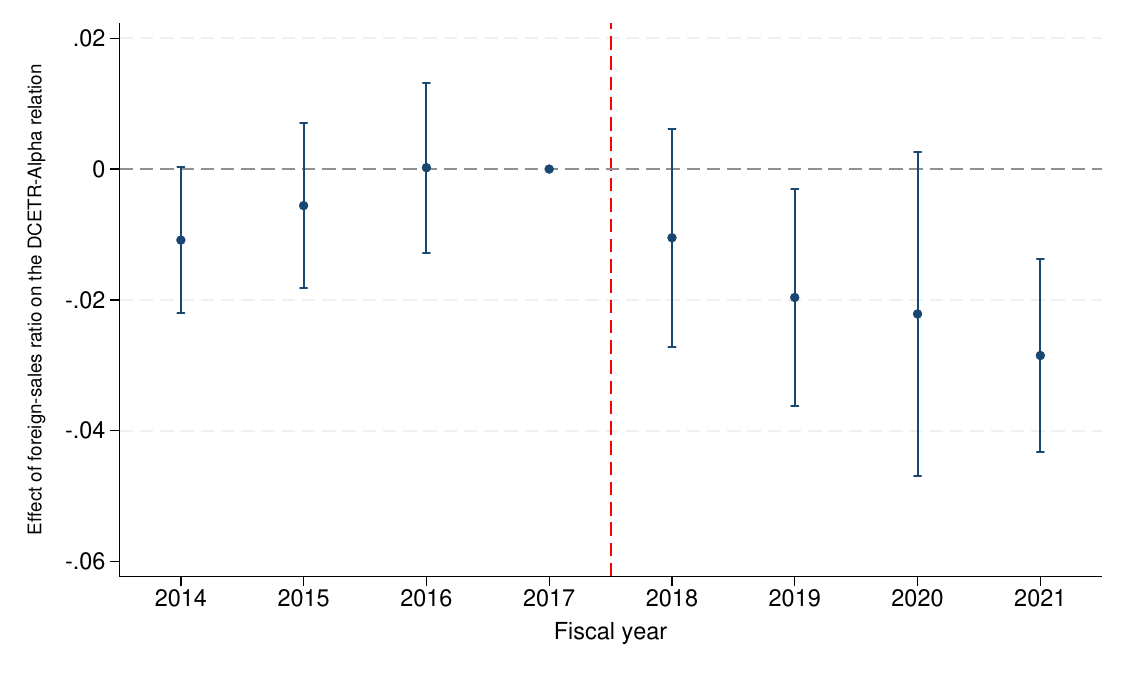}
\caption{The Tax Cuts and Jobs Act and the excess returns to cross-border tax planning}
\label{fig:tcja}
\floatfoot{This figure plots the year-by-year difference-in-differences estimates of how the Tax Cuts and Jobs Act (TCJA) changed the relation between unexpected tax planning (\dcetr{}) and excess returns (\alphav{}) across firms' foreign-sales intensity, a proxy for exposure to the reform's international tax provisions. Each point is the coefficient on the interaction of \dcetr{}, the fiscal-2016 (pre-TCJA) ratio of foreign to total sales, and a fiscal-year indicator, measured relative to the base year 2017, which is normalized to zero; the dashed line marks the enactment of the TCJA. The vertical bars are 95\% confidence intervals based on standard errors clustered by industry. The specification includes the control variables of Eq. \ref{emodel:1} and industry (Fama-French 30) fixed effects. A joint test of the null that the pre-2017 interactions are all zero, that is, that the relation does not differ by foreign exposure before the reform, is not rejected (\(F=1.86\), \(p=0.16\)), consistent with no differential pre-trend; the excess returns to tax planning then fall progressively among more-exposed firms after the reform.}
\end{figure}

\clearpage

\setcounter{page}{1}
\renewcommand{\thepage}{OA-\arabic{page}}
\setcounter{table}{0}
\renewcommand{\thetable}{OA-\arabic{table}}
\setcounter{figure}{0}
\renewcommand{\thefigure}{OA-\arabic{figure}}
\setcounter{equation}{0}
\renewcommand{\theequation}{OA-\arabic{equation}}
\setcounter{section}{0}
\renewcommand{\thesection}{\Alph{section}}
\renewcommand{\thesubsection}{\Alph{section}.\arabic{subsection}}

\section*{Online Appendix for The Competitive Advantage of Tax Planning}
This online appendix provides results and analyses for additional tests and robustness tests that are not tabulated in the paper.

\bigskip
{\setlength{\parindent}{0pt}
\textbf{List of Appendix Tables}\par\smallskip
Table \ref{t:a1_alttpi}: Alternative tax planning innovation measures and excess returns \dotfill \pageref{t:a1_alttpi}\par
Table \ref{t:a2_alt_alpha}: Tax planning innovation and excess returns under alternative asset-pricing models for alpha \dotfill \pageref{t:a2_alt_alpha}\par
Table \ref{t:stack}: Incremental information in long run ETRs \dotfill \pageref{t:stack}\par
Table \ref{t:dcetr_dyn}: Dynamic-panel estimates of tax planning innovation persistence \dotfill \pageref{t:dcetr_dyn}\par
Table \ref{t:ancova_window}: Variance decomposition with one- and three-year tax planning measures \dotfill \pageref{t:ancova_window}\par
Table \ref{t:fwd_profit}: Future profitability and the \dcetr{}--\alphav{} relation \dotfill \pageref{t:fwd_profit}\par
Table \ref{t:kz_robust}: Financial constraints---robustness to non-parametric controls for the KZ index \dotfill \pageref{t:kz_robust}\par
Table \ref{t:cs_etp}: Effective tax planning \dotfill \pageref{t:cs_etp}\par
Table \ref{t:ascend}: Tax planning innovation and excess returns among ascending firms (prior CETR below the statutory rate) \dotfill \pageref{t:ascend}\par
Table \ref{t:hr_totalbtd}: Relative importance of tax planning with total book-tax differences \dotfill \pageref{t:hr_totalbtd}\par
Table \ref{t:ancova_totalbtd}: Variance decomposition with total book-tax differences \dotfill \pageref{t:ancova_totalbtd}\par
Table \ref{t:did_binary}: The TCJA and cross-border tax planning---binary cross-check \dotfill \pageref{t:did_binary}\par
Table \ref{t:did_binned}: The TCJA and cross-border tax planning---binned dose-response \dotfill \pageref{t:did_binned}\par
Table \ref{t:did_conditional}: The TCJA and cross-border tax planning---conditional robustness of $\beta_6$ \dotfill \pageref{t:did_conditional}\par
Table \ref{OAVarDef}: Online Appendix variable definitions \dotfill \pageref{OAVarDef}\par

\bigskip
\textbf{List of Appendix Figures}\par\smallskip
Figure \ref{f:oa_levels}: Dynamics of effective tax rates, pre-tax profit margins, and sales levels \dotfill \pageref{f:oa_levels}\par
Figure \ref{f:etr_all}: Dynamics of the residuals---all firms (no survivorship filter) \dotfill \pageref{f:etr_all}\par
Figure \ref{f:bin_dcetr5}: \dcetr{}--\alphav{} association, five-year window \dotfill \pageref{f:bin_dcetr5}\par
Figure \ref{f:converge_totalbtd}: Convergence of total book-tax differences (residuals) \dotfill \pageref{f:converge_totalbtd}\par
Figure \ref{f:converge_totalbtd_lvl}: Convergence of total book-tax differences (unadjusted levels) \dotfill \pageref{f:converge_totalbtd_lvl}\par
}

\clearpage
\section{Dynamics of Performance Metric Levels}
\begin{figure}[h!]
    \centering
    \begin{subfigure}{0.45\textwidth}
        \includegraphics[width=\textwidth]{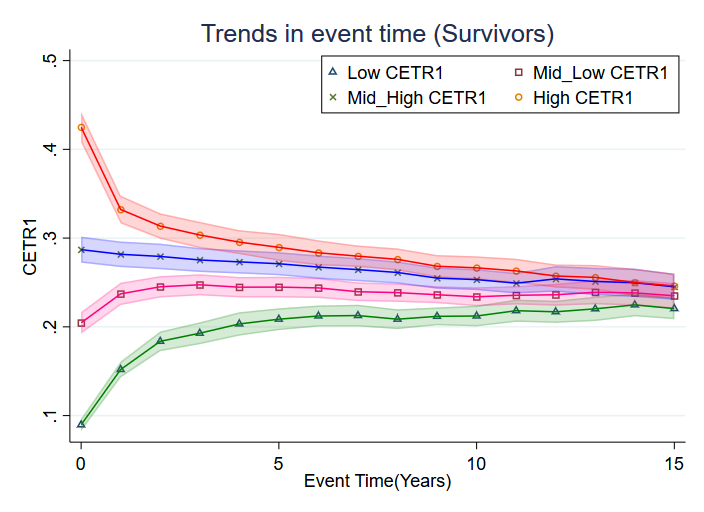}
        \caption{One-year CETR}
        \label{fig:oa_etr_sub1}
    \end{subfigure}
    \hfill
    \begin{subfigure}{0.45\textwidth}
        \includegraphics[width=\textwidth]{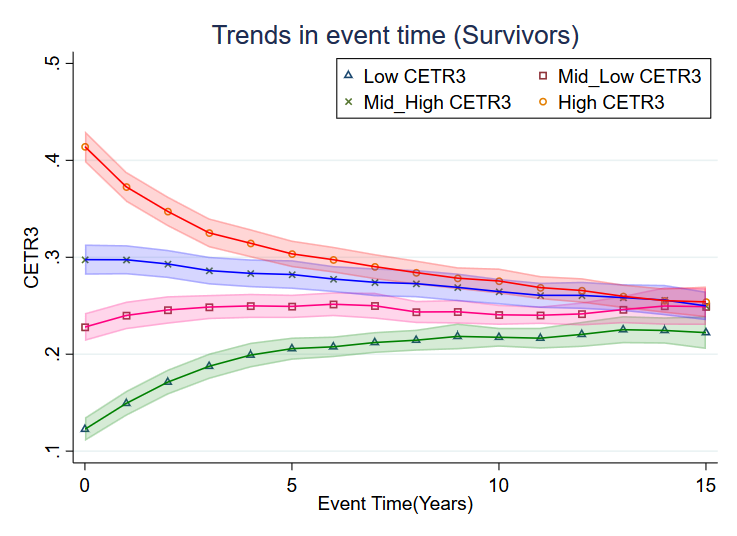}
        \caption{Three-year CETR}
        \label{fig:oa_etr_sub3}
    \end{subfigure}
    \vspace{1em} %
    \begin{subfigure}{0.45\textwidth}
        \includegraphics[width=\textwidth]{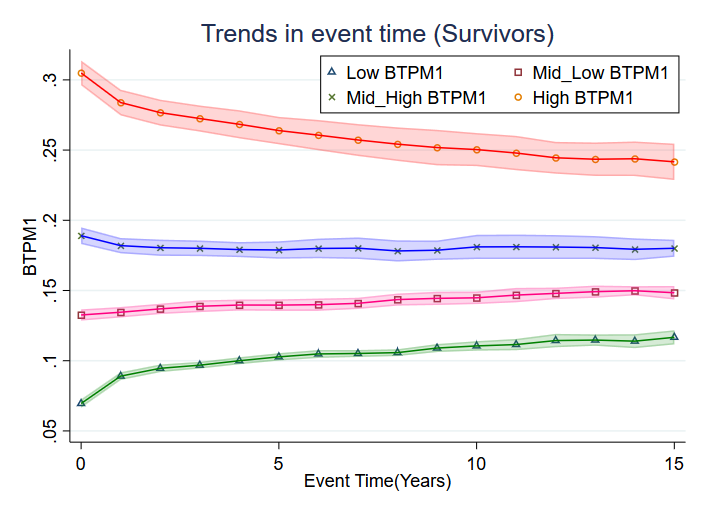}
        \caption{Pretax profit margin}
        \label{fig:oa_pftm_sub1}
    \end{subfigure}
    \hfill
    \begin{subfigure}{0.45\textwidth}
        \includegraphics[width=\textwidth]{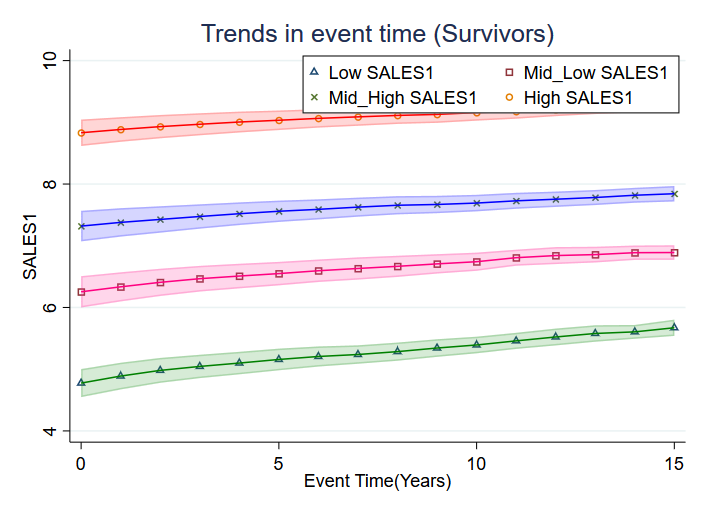}
        \caption{Sales}
        \label{fig:oa_pftm_sub3}
    \end{subfigure}
    \caption{Dynamics of Effective Tax Rates, Pre-tax Profit Margins, and Sales Levels}
    \label{f:oa_levels}
    \floatfoot{This figure illustrates the dynamics of the effective tax rate, pre-tax profit margin, and level of sales of four distinct portfolios over time, with year zero marking the period in which the portfolios are constituted. Specifically, I rank all firms annually based on these variables and allocate them into high, mid-high, mid-low, and low categories. Holding the portfolio fixed for the next 15 years, I compute the average value for each portfolio. This process of sorting and averaging is reiterated annually throughout the sample horizon. Subsequently, the average of these averages is calculated to derive the solid lines depicted in the figure, with the shaded areas delineating the 95\% confidence intervals. As shown, these charts plot the raw unadjusted levels over time. Sample firms must have a presence in the sample for a minimum of 15 years.}
\end{figure}

\begin{figure}[h!]
    \centering
    \begin{subfigure}{0.45\textwidth}
        \includegraphics[width=\textwidth]{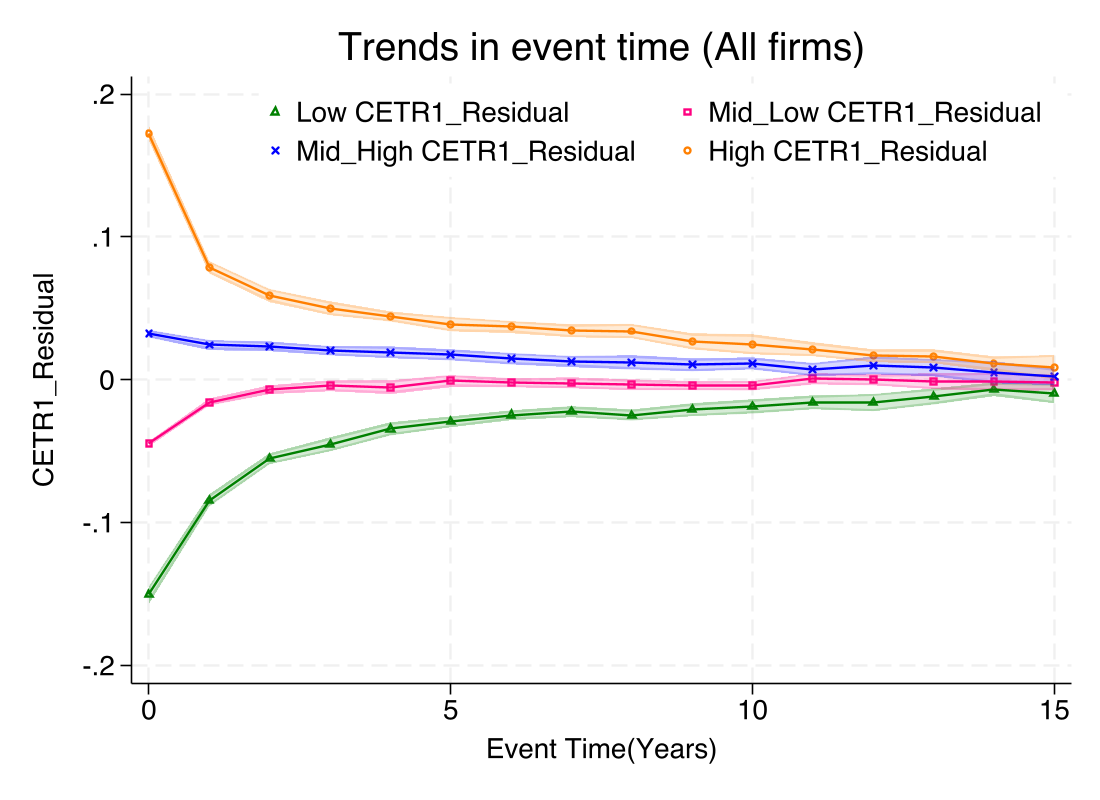}
        \caption{One-year CETR (Residual)}
        \label{fig:etrall_sub1}
    \end{subfigure}
    \hfill
    \begin{subfigure}{0.45\textwidth}
        \includegraphics[width=\textwidth]{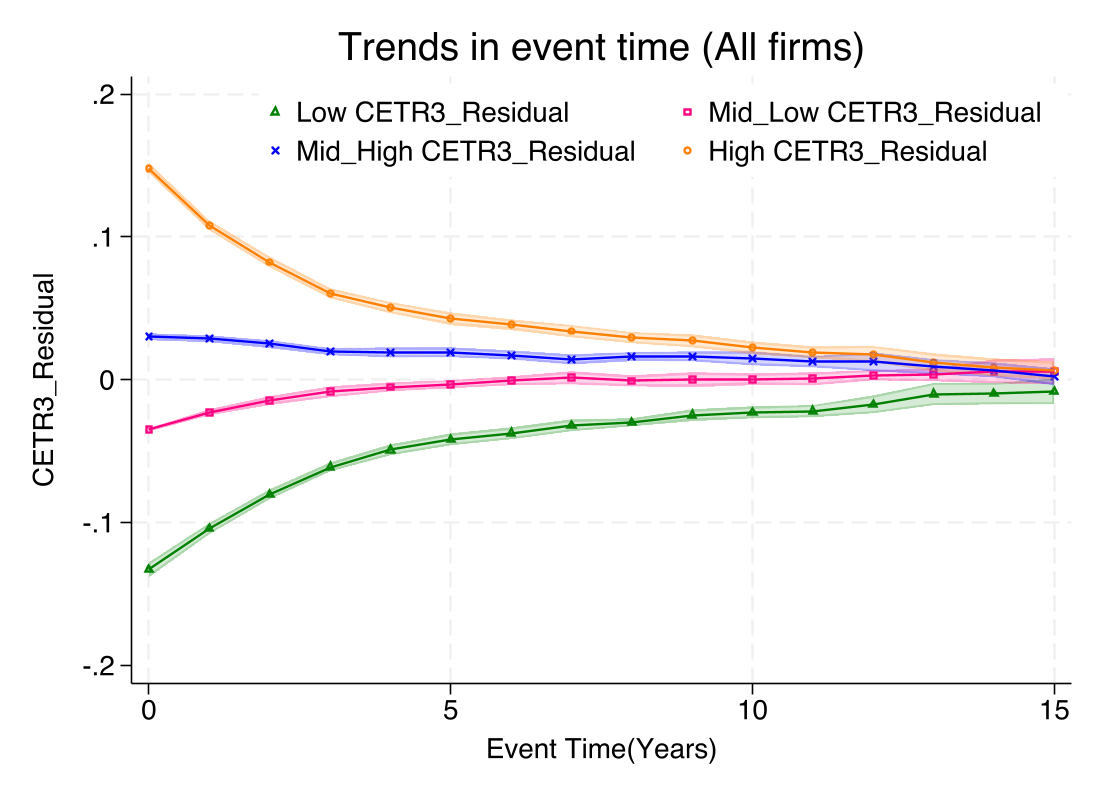}
        \caption{Three-year CETR (Residual)}
        \label{fig:etrall_sub2}
    \end{subfigure}
    \vspace{1em}
    \begin{subfigure}{0.45\textwidth}
        \includegraphics[width=\textwidth]{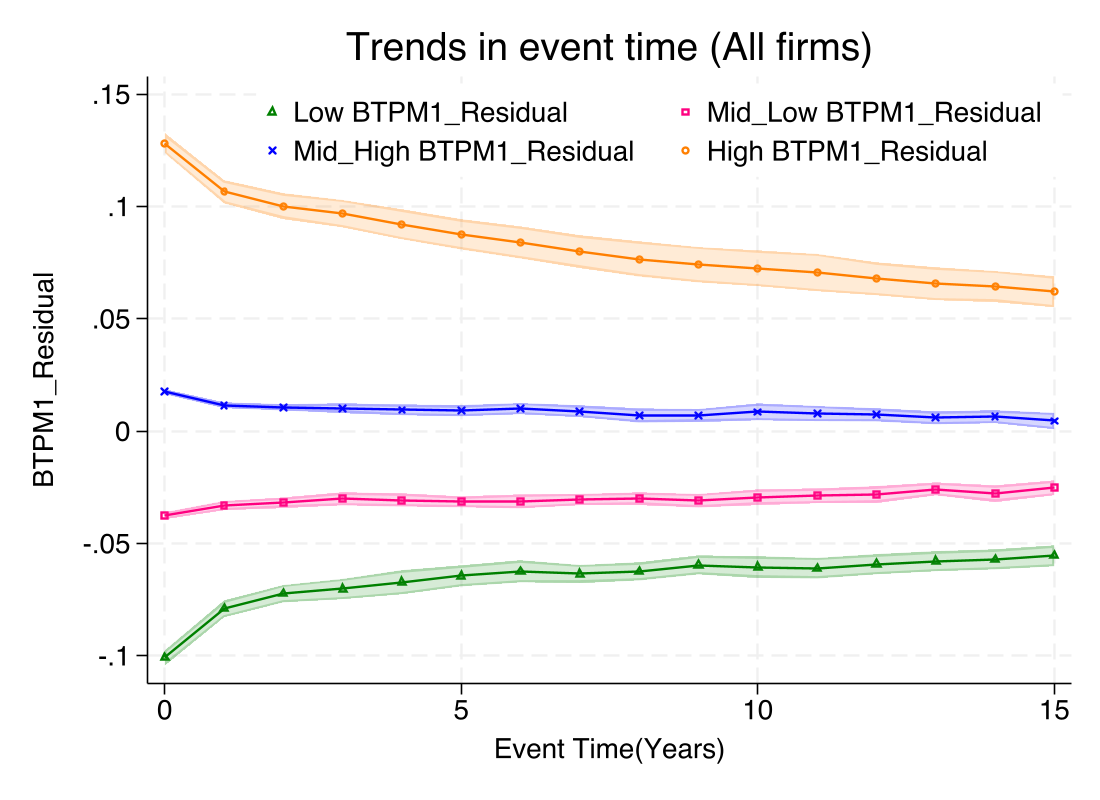}
        \caption{Pretax profit margin (Residual)}
        \label{fig:etrall_sub3}
    \end{subfigure}
    \hfill
    \begin{subfigure}{0.45\textwidth}
        \includegraphics[width=\textwidth]{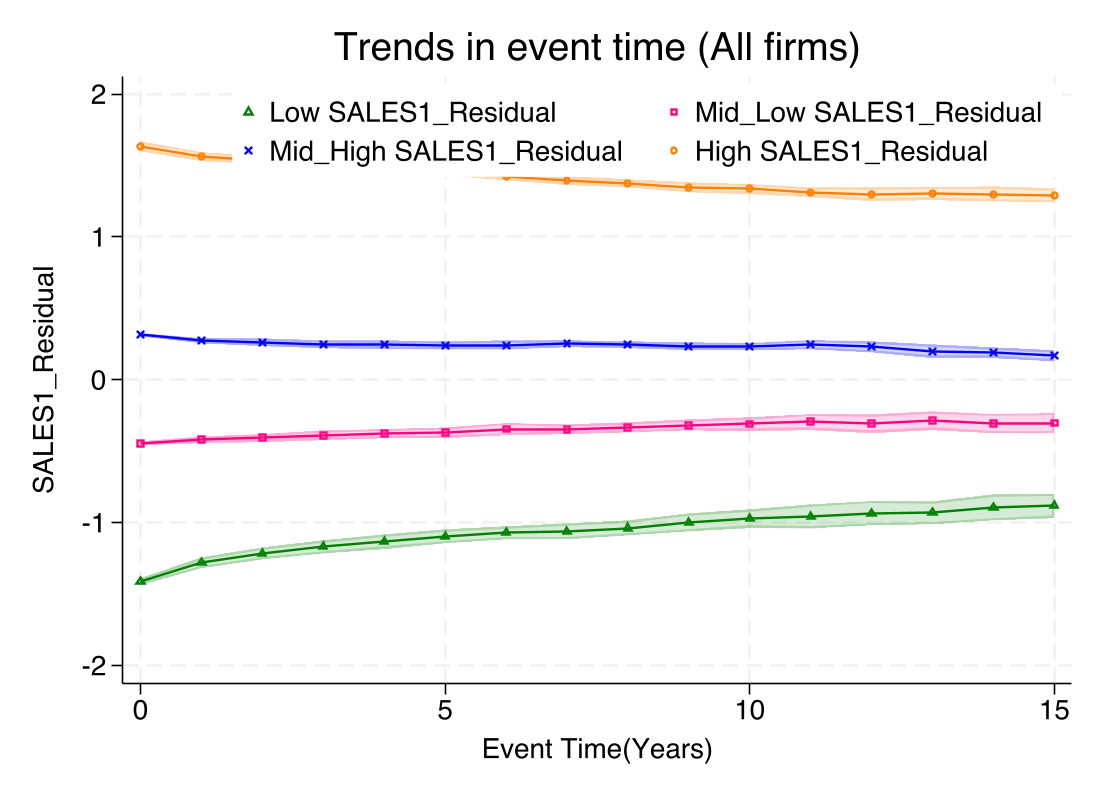}
        \caption{Sales (Residual)}
        \label{fig:etrall_sub4}
    \end{subfigure}
    \caption{Dynamics of the Residuals of Effective Tax Rates, Pre-tax Profit Margins, and Sales: All Firms (No Survivorship Filter)}
    \label{f:etr_all}
    \floatfoot{This figure repeats the residual convergence analysis of Figure \ref{f:etr} on the full sample, imposing no minimum-history requirement, so that firms enter and exit the panel as they appear in and leave the data. As in Figure \ref{f:etr}, the residuals are obtained by partialling out the control variables and the industry (Fama-French 30) and year fixed effects, and firms are sorted annually into high, mid-high, mid-low, and low portfolios that are then held for fifteen years; the solid lines are the average residuals and the shaded areas the 95\% confidence intervals. The effective tax rate portfolios converge as in the survivor sample of Figure \ref{f:etr}, beginning from a wider initial dispersion.}
\end{figure}

This section presents two convergence figures that complement Figure \ref{f:etr} of the main text. Figure \ref{f:oa_levels} shows the unadjusted, raw levels of effective tax rates, pre-tax profit margins, and sales for the four sorted portfolios over the 15-year horizon following portfolio formation, before any variation from control variables and fixed effects is partialled out. Figure \ref{f:etr_all} instead repeats the residual convergence of Figure \ref{f:etr} on the full sample, with no minimum-history requirement, confirming that the pattern is not an artifact of survivorship.

\section{Robustness Tests}
\subsection{Alternative tax planning innovation measures}
Table \ref{t:a1_alttpi} re-examines the relation between tax planning innovation and excess returns using alternative measures of tax planning innovation. While decreases in GAAP ETR yield similar results to \dcetr{}s, the magnitude of the main effect is smaller, likely due to measurement errors in GAAP ETR. The numerator of GAAP ETR, which includes managerial discretions such as valuation allowances and their reversals, may be motivated by financial reporting purposes rather than tax planning objectives. This smaller magnitude suggests higher classic measurement errors in GAAP ETR, the financial accounting discretions are disadvantageous, or the financial reporting objectives conflict with advantageous tax planning strategies \citep[e.g.,][]{erickson2004much}.

Changes in the temporary book-tax difference, where a positive value indicates tax planning innovations, have a negative association with excess returns. Both earnings management and tax planning influence the book-tax difference. Since accrual earnings management is controlled for in all specifications, the temporary book-tax difference may capture real earnings management, which may not necessarily be beneficial for firm value \citep{roychowdhury2006earnings,zang2012evidence}. The negative coefficient here suggests that unexpected temporary book-tax differences may capture the consequences of real earnings management rather than the tax planning competitive advantages.

On the other hand, changes in the total book-tax difference positively correlate with excess returns. This finding is consistent with the notion that tax planning innovations provide a competitive advantage. Unlike temporary book-tax differences, the total book-tax difference includes permanent differences. Permanent differences capture some clean tax planning activities, such as non-taxable income, tax credits, and permanently reinvested foreign earnings. These clean tax planning activities may explain why the total book-tax difference appears to capture tax planning competitive advantages. In terms of economic magnitude, a one standard deviation increase in the total book-tax difference is associated with a \(0.078\times 0.0061\times 10000 \times\ 52 = 247.42\) basis points increase in annualized equity alpha. This economic magnitude is comparable to that of \dcetr[1], which is \(0.12\times 0.0029 \times 10000 \times 52 = 180.96\) basis points. I read this comparison with caution. The standard deviation of the total book-tax difference is likely inflated by earnings management, which would exaggerate the economic importance attributed to tax planning.

Measuring tax planning innovations using uncertain tax benefits (UTB) does not yield significant results. The literature views UTB as an indicator of risky tax planning activities. The returns obtained from UTB are more likely to compensate for the incremental risks rather than generating excess returns that exceed what shareholders require.

\begin{landscape}
\begin{table}
\footnotesize
\captionof{table}{Alternative tax planning innovation measures and excess returns}\label{t:a1_alttpi}
  \begin{threeparttable}
\begin{tabular*}{\textwidth}{@{\extracolsep{\fill}}l*{8}{c}}
\toprule
\hline
             & \multicolumn{8}{c}{\textit{Dependent variable: Alpha}}                                    \\ \cline{2-9}
             & $DGETR$   & $\Delta TempBTD$   & $\Delta TotalBTD$     & $\Delta UTB$  & $DGETR$   & $\Delta TempBTD$ & $\Delta TotalBTD$ & $\Delta UTB$ \\ \cline{2-9}
                & (1)     & (2)          & (3)          & (4)     &(5)     & (6)     &(7)     & (8)           \\
TPI Proxy       & 0.0008* & -0.0018** & 0.0061***  & 0.0217 & 0.0007* & -0.0017** & 0.0059***  & 0.0147 \\
                & (1.74)  & (-2.14)   & (7.48)     & (1.58) & (1.86)  & (-2.75)   & (7.19)     & (1.26) \\ \hline
Observations & 42289   & 42289     & 42289      & 42289  & 41297   & 41297     & 41297      & 41297  \\
R-squared    & 0.154   & 0.154     & 0.157      & 0.154  & 0.263   & 0.263     & 0.266      & 0.263   \\
Controls              & \checkmark  & \checkmark  & \checkmark  & \checkmark  & \checkmark  & \checkmark   & \checkmark  & \checkmark \\
Year FE              & \checkmark  & \checkmark  & \checkmark  & \checkmark  & \checkmark  & \checkmark   & \checkmark  & \checkmark \\
Industry FE       & \checkmark  & \checkmark  & \checkmark & \checkmark  &  &   &  & \\
Firm FE    & & & & & \checkmark   & \checkmark   & \checkmark & \checkmark  \\
Cluster             & Year \& Ind.   & Year \& Ind. & Year \& Ind. & Year \& Ind.  & Year \& Firm  & Year \& Firm & Year \& Firm & Year \& Firm    \\
\hline
\bottomrule
\end{tabular*}
    \begin{tablenotes}
      \scriptsize
      \item This table examines the robustness of the relation between tax planning innovations and excess returns by using alternative tax planning innovation (TPI) measures, reported in the \textit{TPI Proxy} row. Column (1) and (5) report results using decreases in GAAP ETR ($DGETR$), while Column (2) and (6) use changes in temporary book-tax differences ($\Delta TempBTD$). Column (3) and (7) use changes in total book-tax differences ($\Delta TotalBTD$), and Column (4) and (8) use changes in uncertain tax benefits ($\Delta UTB$). The observations are at the firm-year level. The sample is restricted to non-singletons with the presence of fixed effects. Columns (1) to (4) use industry fixed effect (Fama-French 30 industries). Columns (5) to (8) control for firm-fixed effects. Standard errors are clustered at the same level as the fixed effects. T statistics are in parentheses. ***, **, and * denote 1\%, 5\%, and 10\% (two-tailed) significance level respectively. The list of the control variables and variable definitions are in the Appendix.
    \end{tablenotes}
  \end{threeparttable}
\end{table}
\end{landscape}

\subsection{Alternative \alphav{} calculation methods}
Table \ref{t:a2_alt_alpha} presents the relation between tax planning innovation and excess returns using alternative methods to calculate contemporary equity \alphav{}. One concern with using the intercept of an asset pricing model to measure \alphav{} is that unspecified pricing factors may become correlated omitted variables. The results in Table \ref{t:a2_alt_alpha} demonstrate that first, the results are robust to \alphav{} based on the market model and the three-factor model. Second, the magnitude of the coefficients does not significantly change after incorporating additional pricing factors, which alleviates the concern that tax planning innovations may be correlated with unspecified pricing factors that contribute to higher risk premiums.

\begin{table}
\footnotesize
\captionof{table}{Tax planning innovation and excess returns under alternative asset-pricing models for alpha}\label{t:a2_alt_alpha}
  \begin{threeparttable}
\setlength{\tabcolsep}{3pt}
\begin{tabular*}{\textwidth}{@{\extracolsep{\fill}}l*{6}{c}}
\toprule
\hline
\multicolumn{7}{l}{\textbf{Panel A: Alpha calculated by the market model}}    \\
             & \multicolumn{6}{c}{\textit{Dependent variable: AlphaMKT}}                                    \\ \cline{2-7}
             & n=1  & n=3   & n=5      & n=1  & n=3   & n=5  \\ \cline{2-7}
                             & (1)          & (2)          & (3)          & (4)     &(5)          & (6)             \\
$DCETRn$        & 0.0032*** & 0.0042*** & 0.0028*** & 0.0032*** & 0.0036*** & 0.0024*** \\
                & (6.87)    & (7.43)    & (4.56)    & (7.73)    & (8.62)    & (4.08)    \\ \hline
Observations    & 42289     & 37350     & 25639     & 41297     & 36644     & 25229     \\
R-squared       & 0.233     & 0.129     & 0.121     & 0.331     & 0.243     & 0.228 \\
Controls              & \checkmark  & \checkmark  & \checkmark  & \checkmark  & \checkmark  & \checkmark  \\
Year FE              & \checkmark  & \checkmark  & \checkmark  & \checkmark  & \checkmark  & \checkmark  \\
Industry FE       & \checkmark  & \checkmark  & \checkmark  &  &   &   \\
Firm FE    & & &  & \checkmark   & \checkmark   & \checkmark  \\
Cluster             & Year \& Ind.   & Year \& Ind. & Year \& Ind.   & Year \& Firm  & Year \& Firm & Year \& Firm   \\
\hline
\\

\multicolumn{7}{l}{\textbf{Panel B: Alpha calculated by the three-factor model}}    \\
             & \multicolumn{6}{c}{\textit{Dependent variable: AlphaFF3}}                                    \\ \cline{2-7}
             & n=1  & n=3   & n=5      & n=1  & n=3   & n=5  \\ \cline{2-7}
                             & (1)          & (2)          & (3)          & (4)     &(5)          & (6)             \\
$DCETRn$        & 0.0032*** & 0.0042*** & 0.0027*** & 0.0032*** & 0.0036*** & 0.0021*** \\
                & (6.48)    & (7.40)    & (5.15)    & (8.06)    & (7.42)    & (3.60)    \\ \hline
Observations    & 42289     & 37350     & 25639     & 41297     & 36644     & 25229     \\
R-squared       & 0.182     & 0.090     & 0.085     & 0.290     & 0.213     & 0.206      \\
Controls              & \checkmark  & \checkmark  & \checkmark  & \checkmark  & \checkmark  & \checkmark  \\
Year FE              & \checkmark  & \checkmark  & \checkmark  & \checkmark  & \checkmark  & \checkmark  \\
Industry FE       & \checkmark  & \checkmark  & \checkmark  &  &   &   \\
Firm FE    & & &  & \checkmark   & \checkmark   & \checkmark  \\
Cluster             & Year \& Ind.   & Year \& Ind. & Year \& Ind.   & Year \& Firm  & Year \& Firm & Year \& Firm   \\
\hline
\bottomrule
\end{tabular*}
    \begin{tablenotes}
      \scriptsize
      \item This table reports the association between DCETRn and excess returns. In Panel A (B), the excess returns are proxied by the contemporaneous alpha from a market (three-factor) model. The observations are at the firm-year level. The sample is restricted to non-singletons with the presence of fixed effects. Columns (1) to (3) use industry fixed effect (Fama-French 30 industries). Columns (4) to (6) control for firm-fixed effects. $n$ represents the length of the measurement window in calculating long-run CETR and other variables.  Standard errors are clustered at the same level as the fixed effects. T statistics are in parentheses. ***, **, and * denote 1\%, 5\%, and 10\% (two-tailed) significance level respectively. The list of the control variables and variable definitions are in the Appendix.
    \end{tablenotes}
  \end{threeparttable}

\end{table}

\subsection{Stacking the \dcetr{} measurement windows}
Table \ref{t:stack} stacks the one-, three-, and five-year \dcetr{} measures in a single regression. \dcetr[1] and \dcetr[3] load positively while \dcetr[5] is insignificant, so the one- and three-year measures subsume the effect of the five-year measure. The positive \dcetr[3] coefficient indicates that the three-year window still conveys information about more persistent tax planning innovations; the market appears to have already impounded the five-year information in earlier periods. The main analyses therefore retain the one- and three-year windows.

\begin{table}[]
\footnotesize
\captionof{table}{Incremental information in long run ETRs}\label{t:stack}
  \begin{threeparttable}
\begin{tabular*}{\textwidth}{@{\extracolsep{\fill}}p{0.35\textwidth}cc}
\toprule
\hline
             & \multicolumn{2}{c}{\textit{Dependent variable: Alpha}}                                    \\ \cline{2-3}
              & (1)          & (2)  \\
$DCETR1$     & 0.0025*** & 0.0026*** \\
             & (5.53)    & (9.05)    \\
$DCETR3$     & 0.0014*** & 0.0012*** \\
             & (3.91)    & (3.61)    \\
$DCETR5$     & 0.0001    & 0.0002    \\
             & (0.10)    & (0.45)    \\ \hline
Observations & 21042     & 20622     \\
R-squared    & 0.171     & 0.271     \\
Controls              & \checkmark  & \checkmark  \\
Year FE              & \checkmark  & \checkmark  \\
Industry FE       & \checkmark   &   \\
Firm FE    &  & \checkmark  \\
Cluster             & Year \& Ind.    & Year \& Firm   \\
\hline
\bottomrule
\end{tabular*}
 \begin{tablenotes}
      \scriptsize
      \item This table reports whether long-run tax planning innovations provide incremental information. I re-estimate Model \ref{emodel:1} by ``stacking'' DCETRn measured over different windows, with control variables stacked as well. The observations are at the firm-year level. The sample is restricted to non-singletons with the presence of fixed effects. Standard errors are clustered at the same level as the fixed effects. T statistics are in parentheses. ***, **, and * denote 1\%, 5\%, and 10\% (two-tailed) significance level respectively. The list of the control variables and variable definitions are in the Appendix.
    \end{tablenotes}
  \end{threeparttable}
\end{table}

\subsection{Functional form of the five-year window}
\begin{figure}[h!]
    \centering
    \begin{subfigure}{0.45\textwidth}
        \includegraphics[width=\textwidth]{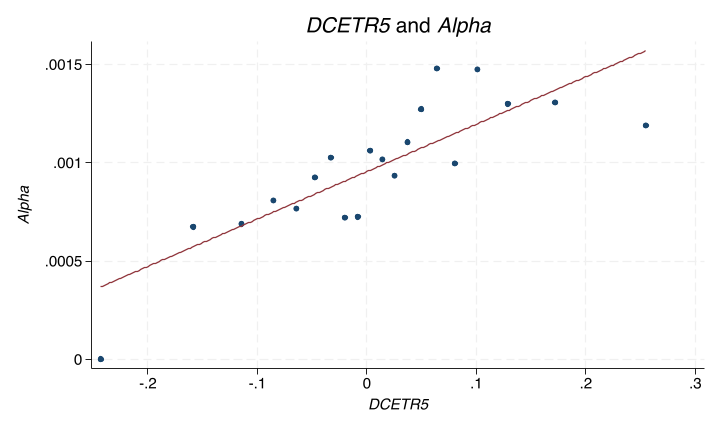}
        \caption{\dcetr[5] (Industry FE)}
        \label{fig:bin5_oa_sub1}
    \end{subfigure}
    \hfill
    \begin{subfigure}{0.45\textwidth}
        \includegraphics[width=\textwidth]{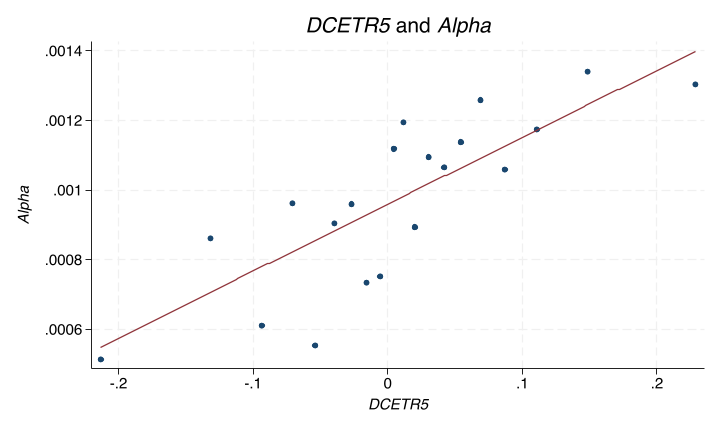}
        \caption{\dcetr[5] (Firm FE)}
        \label{fig:bin5_oa_sub2}
    \end{subfigure}
    \caption{\dcetr{}-\alphav{} association: five-year window}
    \label{f:bin_dcetr5}
    \floatfoot{This figure reports the binned scatterplots of the relation between \dcetr{} and \alphav{} for the five-year measurement window, the counterpart to the one- and three-year windows in Figure \ref{fig:bin} of the main text. The binned scatterplots are constructed as described in the note to Figure \ref{fig:bin}.}
\end{figure}

Figure \ref{f:bin_dcetr5} reports the binned scatterplots of the \dcetr{}--\alphav{} relation for the five-year measurement window, complementing the one- and three-year windows shown in Figure \ref{fig:bin} of the main text. As in the shorter windows, the relation is approximately linear under both industry and firm fixed effects.

\subsection{Persistence of tax planning innovations}
Table \ref{t:dcetr_dyn} confirms that part of \dcetr{} is anticipated rather than pure innovation. Because \dcetr{} is the year-over-year decrease in the cash effective tax rate, a predictable component in the decrease would bias its measured relation with excess returns toward zero. I therefore estimate the dynamics of \dcetr{} directly, regressing it on its own lags under three estimators. Pooled OLS overstates persistence because the firm fixed effect correlates with the lagged decrease; the within-firm estimator understates it through the \citet{nickell1981biases} bias; and system GMM, which is consistent, should fall between these two bounds \citep{bond2002dynamic}. I implement the system-GMM estimator following \citet{wintoki2012endogeneity}. The system-GMM coefficient on the first lag, $-0.510$, lies between the OLS bound of $-0.495$ and the within-firm bound of $-0.594$, and the lagged decreases enter with negative coefficients that decline for more distant lags. A decrease in one year is partly reversed in the next: \dcetr{} mean-reverts rather than following a random walk. The test for second-order serial correlation does not reject ($p=0.72$), and the Hansen test does not reject the validity of the instruments ($p=0.77$). Under market efficiency, the anticipated component is already impounded in prices and uncorrelated with the contemporaneous excess return, so it behaves as classical measurement error that attenuates the estimated \dcetr{}--\alphav{} relation; the main estimates therefore understate the association. This mean reversion is what motivates augmenting the baseline with lagged decreases in Panel B of Table \ref{t:main_new}, where absorbing the anticipated component raises the \dcetr{} loadings without overturning the conclusion that tax planning is a modest source of competitive advantage.

\begin{table}[htbp]
\footnotesize
\centering
\captionof{table}{Dynamic-panel estimates of tax planning innovation persistence}\label{t:dcetr_dyn}
  \begin{threeparttable}
\begin{tabular*}{\textwidth}{@{\extracolsep{\fill}}l*{3}{c}}
\toprule
\hline
            & \multicolumn{3}{c}{\textit{Dependent variable: }$DCETR_{t}$} \\ \cline{2-4}
            &\multicolumn{1}{c}{(1)}&\multicolumn{1}{c}{(2)}&\multicolumn{1}{c}{(3)}\\
            &\multicolumn{1}{c}{Pooled OLS}&\multicolumn{1}{c}{Within FE}&\multicolumn{1}{c}{Sys-GMM}\\
\midrule
DCETR$_{t-1}$&     -0.4949\sym{***}&     -0.5938\sym{***}&     -0.5098\sym{*}  \\
            &    (-30.17)         &    (-45.87)         &     (-1.86)         \\
DCETR$_{t-2}$&     -0.3060\sym{***}&     -0.4131\sym{***}&     -0.2909         \\
            &    (-21.05)         &    (-27.79)         &     (-1.39)         \\
DCETR$_{t-3}$&     -0.1803\sym{***}&     -0.2665\sym{***}&      0.0875         \\
            &    (-13.64)         &    (-22.61)         &      (1.15)         \\
DCETR$_{t-4}$&     -0.0864\sym{***}&     -0.1374\sym{***}&      0.0087         \\
            &     (-9.70)         &    (-13.64)         &      (0.35)         \\
\midrule
Observations&       17895         &       17470         &       17895         \\
R-squared   &       0.211         &       0.321         &                     \\
N firms     &                     &                     &        2443         \\
N instruments&                     &                     &          68         \\
AR(1) p-value&                     &                     &       0.118         \\
AR(2) p-value&                     &                     &       0.720         \\
Hansen J p-value&                     &                     &       0.769         \\
\hline
\bottomrule
\end{tabular*}
    \begin{tablenotes}
      \scriptsize
      \item This table reports dynamic-panel estimates of the persistence of tax planning innovations. The dependent variable is $DCETR$, the year-over-year decrease in the cash effective tax rate, regressed on its first four lags together with the full baseline control vector. Column (1) is pooled OLS with industry (Fama-French 30) and year fixed effects, whose lagged coefficient is biased upward \citep{bond2002dynamic}. Column (2) adds firm and year fixed effects; the \citet{nickell1981biases} bias forces the coefficient downward. Column (3) reports two-step system GMM \citep{blundell1998initial}, implemented following \citet{wintoki2012endogeneity} with \textit{xtabond2} \citep{roodman2009xtabond2}, using the fifth and higher lags of $DCETR$ as collapsed instruments and the \citet{windmeijer2005finite} finite-sample correction; the consistent estimate lies between the OLS and within-firm bounds. AR(1) and AR(2) are the Arellano-Bond tests for first- and second-order serial correlation in the first-differenced residuals; Hansen J tests the overidentifying restrictions. T statistics are in parentheses. ***, **, and * denote 1\%, 5\%, and 10\% (two-tailed) significance respectively. Variable definitions are in the Appendix.
    \end{tablenotes}
  \end{threeparttable}
\end{table}

\subsection{The relative importance with long-horizon tax planning}
To test whether the longer-horizon measure \dcetr[3] embeds additional tax planning information that changes the relative importance of tax planning innovations, Table \ref{t:ancova_window} adds it to the variance decomposition of Table \ref{t:ancova}, holding every other variable at the one-year horizon. The three-year measure explains at most 0.3 percent of the variation in \alphav{} and adds almost no incremental power. Even taken together, the one- and three-year measures contribute less to \alphav{} than changes to capital structure, leaving the relative importance of tax planning unchanged.

\begin{table}[htbp]
\footnotesize
\centering
\captionof{table}{Variance decomposition with one-year and three-year tax planning measures}\label{t:ancova_window}
  \begin{threeparttable}
\begin{tabular*}{\textwidth}{@{\extracolsep{\fill}}l*{6}{c}}
\toprule
\hline
             & \multicolumn{6}{c}{\textit{Dependent variable: Alpha}} \\ \cline{2-7}
                & (1)   & (2)  & (3)  & (4)  & (5)  & (6)  \\
Year FE         &       & 0.101& 0.044&      & 0.090& 0.043 \\
Ind FE          &       & 0.018&      &      & 0.015&        \\
Firm FE         &       &      & 0.498&      &      & 0.446 \\
$DCETR1$  & 0.026 & 0.020& 0.008& 0.008& 0.006& 0.003 \\
$DCETR3$  & 0.003 & 0.002& 0.001& 0.002& 0.001& 0.000 \\
$BTPMn$        & 0.213 & 0.192& 0.072& 0.027& 0.025& 0.011 \\
$Growth$        & 0.200 & 0.190& 0.076& 0.103& 0.102& 0.045 \\
$\Delta INNOV$  & 0.038 & 0.035& 0.012& 0.025& 0.024& 0.009 \\
$\Delta COGS$   &       &      &      & 0.123& 0.115& 0.048 \\
$\Delta SG\&A$  &       &      &      & 0.065& 0.060& 0.022 \\
$\Delta XINT$   &       &      &      & 0.015& 0.011& 0.005 \\
Controls        & 0.520 & 0.442& 0.288& 0.633& 0.551& 0.368 \\ \hline
R-squared       & 0.137 & 0.156& 0.304& 0.162& 0.182& 0.323 \\ \hline
\bottomrule
\end{tabular*}
    \begin{tablenotes}
      \scriptsize
      \item This table reports an analysis of covariance (ANCOVA) that adds the three-year-window decrease in the cash effective tax rate ($DCETR3$) to the one-year decomposition in Table \ref{t:ancova}. All other variables are measured over the one-year window, and the dependent variable is the one-year \alphav{}. Each cell reports the portion of the partial sum of squares explained by the variable or category of variables, except for the last row, which reports the R-squared; all cells but the last in each column sum to unity. Columns (1) and (4) include no fixed effects; columns (2) and (5) add year and industry fixed effects; columns (3) and (6) add year and firm fixed effects. Columns (4) to (6) additionally decompose the cost-reduction channels and control for changes in R\&D and advertising intensity. $\Delta INNOV$ is the change in patent-based innovation intensity. The sample comprises the 31,866 firm-years for which both window measures are available. Variable definitions are in the Appendix.
    \end{tablenotes}
  \end{threeparttable}
\end{table}

\subsection{Future profitability}
Because tax expense signals future profitability \citep{thomas2014valuation}, future profitability is a correlated omitted variable in the \dcetr{}-\alphav{} relation. The baseline already controls for contemporaneous proxies---sales, sales growth, and pretax profit margin. Table \ref{t:fwd_profit} adds the first three forward terms of these proxies to the baseline. The \dcetr{} loading remains positive and significant at the one percent level under both industry and firm fixed effects, falling only from $0.0029$ to $0.0023$--$0.0025$ even though requiring three years of forward data roughly halves the sample. Future profitability does not account for the excess returns to tax planning.

\begin{table}[htbp]
\footnotesize
\centering
\captionof{table}{Future profitability and the \dcetr{}-\alphav{} relation}\label{t:fwd_profit}
  \begin{threeparttable}
\begin{tabular*}{\textwidth}{@{\extracolsep{\fill}}l*{4}{c}}
\toprule
\hline
             & \multicolumn{4}{c}{\textit{Dependent variable: Alpha}}                      \\ \cline{2-5}
             & \multicolumn{2}{c}{\textit{Baseline}}  & \multicolumn{2}{c}{\textit{+ Forward profitability terms}}  \\ \cline{2-3} \cline{4-5}
                             & (1)          & (2)          & (3)          & (4)             \\
\midrule
DCETR1      &      0.0029\sym{***}&      0.0029\sym{***}&      0.0025\sym{***}&      0.0023\sym{***}\\
            &      (7.82)         &      (9.34)         &      (3.99)         &      (5.84)         \\
\midrule
Observations&       42289         &       41297         &       21646         &       21187         \\
R-squared   &       0.156         &       0.265         &       0.184         &       0.286         \\
Forward profitability terms ($F1$--$F3$)   &             &             & \checkmark  & \checkmark  \\
Controls              & \checkmark  & \checkmark  & \checkmark  & \checkmark  \\
Year FE              & \checkmark  & \checkmark  & \checkmark  & \checkmark  \\
Industry FE       & \checkmark  &             & \checkmark  &             \\
Firm FE    &             & \checkmark  &             & \checkmark  \\
Cluster             & Year \& Ind.   & Year \& Firm & Year \& Ind.   & Year \& Firm   \\
\hline
\bottomrule
\end{tabular*}
    \begin{tablenotes}
      \scriptsize
      \item This table augments the baseline \dcetr{}-\alphav{} specification with the forward terms of the profitability proxies, addressing the concern that tax expense signals future profitability \citep{thomas2014valuation}, which would make future profitability a correlated omitted variable. The dependent variable is \alphav{}, the contemporaneous alpha from a three-factor plus momentum model. Columns (1) and (2) report the one-year baseline already shown in Table \ref{t:main_new}; Columns (3) and (4) add the first three forward terms ($F1$--$F3$) of the three contemporaneous profitability proxies---sales, sales growth, and pretax profit margin. Columns (1) and (3) use industry fixed effects (Fama-French 30 industries); Columns (2) and (4) use firm fixed effects. The sample in Columns (3) and (4) is smaller because the forward terms require three additional years of data per firm. The observations are at the firm-year level, restricted to non-singletons with the presence of fixed effects. All columns include the full baseline control vector. Standard errors are clustered at the same level as the fixed effects. T statistics are in parentheses. ***, **, and * denote 1\%, 5\%, and 10\% (two-tailed) significance respectively. Variable definitions are in the Appendix.
    \end{tablenotes}
  \end{threeparttable}
\end{table}

\subsection{Non-parametric controls for financial constraints}
Table \ref{t:kz_robust} re-estimates the baseline \dcetr{}-\alphav{} relation while controlling non-para\-met\-ri\-cally for financial constraints, adding a separate indicator for each decile of the Kaplan-Zingales index to every specification. The \dcetr{} loading remains positive and significant across all six specifications, so the excess returns to tax planning are not an artifact of financial constraints.

\begin{table}[htbp]
\footnotesize
\centering
\captionof{table}{Financial constraints: robustness to non-parametric controls for the KZ index}\label{t:kz_robust}
  \begin{threeparttable}
\begin{tabular*}{\textwidth}{@{\extracolsep{\fill}}l*{6}{c}}
\toprule
\hline
             & \multicolumn{6}{c}{\textit{Dependent variable: Alpha}}                                    \\ \cline{2-7}
             & n=1  & n=3   & n=5      & n=1  & n=3   & n=5  \\ \cline{2-7}
                             & (1)          & (2)          & (3)          & (4)     &(5)          & (6)             \\
\midrule
DCETRn      &      0.0021\sym{***}&      0.0037\sym{***}&      0.0023\sym{***}&      0.0020\sym{***}&      0.0031\sym{***}&      0.0017\sym{**} \\
            &      (6.59)         &      (7.44)         &      (4.12)         &      (6.45)         &      (5.83)         &      (2.72)         \\
\midrule
Observations&       39810         &       34220         &       22802         &       38803         &       33518         &       22387         \\
R-squared   &       0.131         &       0.053         &       0.046         &       0.256         &       0.195         &       0.179         \\
KZ decile indicators  & \checkmark  & \checkmark  & \checkmark  & \checkmark  & \checkmark  & \checkmark  \\
Controls              & \checkmark  & \checkmark  & \checkmark  & \checkmark  & \checkmark  & \checkmark  \\
Year FE              & \checkmark  & \checkmark  & \checkmark  & \checkmark  & \checkmark  & \checkmark  \\
Industry FE       & \checkmark  & \checkmark  & \checkmark  &  &   &   \\
Firm FE    & & &  & \checkmark   & \checkmark   & \checkmark  \\
Cluster             & Year \& Ind.   & Year \& Ind. & Year \& Ind.   & Year \& Ind.  & Year \& Ind. & Year \& Ind.   \\
\hline
\bottomrule
\end{tabular*}
    \begin{tablenotes}
      \scriptsize
      \item This table re-estimates the baseline \dcetr{}-\alphav{} relation while controlling non-parametrically for financial constraints. In place of the linear KZ-index term used in Panel E of Table \ref{t:cs1}, every specification includes a separate indicator for each decile of the Kaplan-Zingales index. The dependent variable is \alphav{}, the contemporaneous alpha from a three-factor plus momentum model. The observations are at the firm-year level. The sample is restricted to non-singletons with the presence of fixed effects. Columns (1) to (3) use industry fixed effects (Fama-French 30 industries); Columns (4) to (6) use firm fixed effects; $n$ is the length of the measurement window for the long-run CETR. All columns include the full baseline control vector and indicators for each KZ-index decile. Standard errors are clustered by Fama-French 30 industries and fiscal years. T statistics are in parentheses. ***, **, and * denote 1\%, 5\%, and 10\% (two-tailed) significance respectively. Variable definitions are in the Appendix.
    \end{tablenotes}
  \end{threeparttable}
\end{table}

\subsection{Effective tax planning and future tax outcomes}
This section reports the validation tests of \citet{schwab2022effective} for the \dcetr{}-\alphav{} relation, interacting \dcetr{} on the right-hand side of Eq. \ref{emodel:1} with future tax payments and settlements with tax authorities so the interaction coefficient describes how these future tax outcomes vary with the relation. Panel A of Table \ref{t:cs_etp} shows that excess returns from tax planning are negatively associated with cash taxes paid over the following three fiscal years ($F3.CTP3$ and $F3.\cetr[3]$). Panel B shows lower settlements with tax authorities in the following year ($F1.Settle1$) but higher settlements in the second year ($F2.Settle1$); columns (3) and (4) find no significant relation with total settlements over three years. Postponing adverse legal outcomes thus appears to be one component of the competitive advantage of tax planning.

\begin{table}
\scriptsize
\captionof{table}{Effective tax planning}\label{t:cs_etp}
  \begin{threeparttable}
\begin{tabular*}{\textwidth}{@{\extracolsep{\fill}}p{0.25\textwidth}cccc}
\toprule
\hline
\multicolumn{5}{l}{\textbf{Panel A: Future tax expenses}}    \\
             & \multicolumn{4}{c}{\textit{Dependent variable: Alpha}}                                    \\ \cline{2-5}
                             & (1)          & (2)          & (3)          & (4)    \\
$DCETR1$                & 0.0049*** & 0.0047***  & 0.0054*** & 0.0047*** \\
                        & (7.06)    & (5.67)     & (5.66)    & (4.87)    \\
$F3.CTP3$               & -0.0098   & -0.0115**  &           &           \\
                        & (-1.54)   & (-2.18)    &           &           \\
$DCETR1 \times F3.CTP3$  & \textbf{-0.0630**} & \textbf{-0.0653***} &           &           \\
                        & \textbf{(-2.69)}   & \textbf{(-2.80)}    &           &           \\
$F3.CETR3$              &           &            & -0.0005   & -0.0012   \\
                        &           &            & (-0.82)   & (-1.66)   \\
$DCETR1 \times F3.CETR3$&           &            & \textbf{-0.0077**} & \textbf{-0.0062*} \\
                        &           &            & \textbf{(-2.39)}   & \textbf{(-1.86)}  \\
                        \hline
Observations            & 24017     & 23412      & 23673              & 23094             \\
R-squared               & 0.159     & 0.267      & 0.158              & 0.266  \\
Controls                & \checkmark & \checkmark  &\checkmark & \checkmark     \\
Year FE                 & \checkmark  & \checkmark  & \checkmark  & \checkmark   \\
Industry FE             & \checkmark  &     & \checkmark  &   \\
Firm FE                 & & \checkmark   &    & \checkmark  \\
Cluster                 & Year \& Ind.   & Year \&  Firm & Year \& Ind. & Year \& Firm   \\ \hline \\

\multicolumn{5}{l}{\textbf{Panel B: Settlements with tax authorities}}    \\
             & \multicolumn{4}{c}{\textit{Dependent variable: Alpha}}                                    \\ \cline{2-5}
                             & (1)          & (2)          & (3)          & (4)    \\
$DCETR1$                & 0.0035***  & 0.0026*** & 0.0036***  & 0.0027*** \\
                        & (4.10)     & (3.39)    & (4.40)     & (3.54)    \\
$F1.Settle1$            & -0.0839    & -0.0730   &            &           \\
                        & (-1.72)    & (-1.73)   &            &           \\
$F2.Settle1$            & -0.0769**  & -0.0567   &            &           \\
                        & (-2.28)    & (-1.34)   &            &           \\
$F3.Settle1$            & -0.0687    & -0.0221   &            &           \\
                        & (-1.38)    & (-0.43)   &            &           \\
$DCETR1 \times F1.Settle1$  & \textbf{-0.7441***} & \textbf{-0.6927**} &            &           \\
                        & \textbf{(-3.54)}       & \textbf{(-2.52)}   &            &           \\
$DCETR1 \times F2.Settle1$ & \textbf{0.7691*}     & \textbf{0.7237*}   &            &           \\
                        & \textbf{(1.78)}        & \textbf{(2.01)}    &            &           \\
$DCETR1 \times F3.Settle1$ & \textbf{-0.0042}     & \textbf{0.2815}    &            &           \\
                        & \textbf{(-0.01)}       & \textbf{(0.72)}    &            &           \\
$F3.Settle3$            &            &           & -0.2059***       & -0.1563*        \\
                        &            &           & (-4.44)          & (-1.99)         \\
$DCETR1 \times F3.Settle3$ &          &           & \textbf{-0.2399} & \textbf{0.1192} \\
                        &            &           & \textbf{(-0.72)} & \textbf{(0.26)} \\\hline
Observations           & 8675       & 8448      & 8675             & 8448            \\
R-squared              & 0.137      & 0.263     & 0.136            & 0.262  \\ \hline
Controls                & \checkmark & \checkmark  &\checkmark & \checkmark     \\
Year FE                 & \checkmark  & \checkmark  & \checkmark  & \checkmark   \\
Industry FE             & \checkmark  &     & \checkmark  &   \\
Firm FE                 & & \checkmark   &    & \checkmark  \\
Cluster                 & Year \& Ind.   & Year \&  Firm & Year \& Ind. & Year \& Firm   \\ \hline \bottomrule

\end{tabular*}
    \begin{tablenotes}
      \scriptsize
      \item This table investigates the association between the \dcetr{}-\alphav{} relation and future tax outcomes. Panel A focuses on the relation's link to future tax cash payments and CETRs. Panel B assesses its connection with future settlements with tax authorities. The observations are at the firm-year level. The sample is restricted to non-singletons with the presence of fixed effects. Standard errors are clustered by Fama-French 30 industries and fiscal years. T statistics are in parentheses. ***, **, and * denote 1\%, 5\%, and 10\% (two-tailed) significance level respectively. The list of the control variables and variable definitions are in the Appendix. %
    \end{tablenotes}

\end{threeparttable}

\end{table}

\subsection{Performance-driven convergence in effective tax rates}
The direction in which performance affects the \dcetr{}-\alphav{} relation is uncertain. If firm performance rises without additional tax planning, the added income is taxed at the statutory rate, which I define broadly to include taxes from all levels of government, causing the ETR to trend toward it. \citet{henry2019relation} call this convergence the income effect. The influence of performance therefore depends on the starting ETR. If the initial ETR is above the statutory rate, the ETR falls as performance improves, which biases in favor of the baseline results; if the initial ETR is below it, the ETR rises, which biases against them. I take the previous period's \cetr{} as the starting ETR and the OECD's combined statutory rate for the US as the benchmark that firms approach. Because the combined statutory rate is unavailable before 2000, I estimate it for those years as the top-line federal statutory rate plus 6.6\% times one minus the federal rate. I set $Ascend$ to one when the previous period's \cetr{} is below the current combined statutory rate, and restrict the analysis to firms with limited foreign sales so that the US rate is the relevant benchmark. Table \ref{t:ascend} shows that, as predicted, ascending firms exhibit a less positive \dcetr{}-\alphav{} relation, and re-estimating the baseline on ascending firms alone leaves the main findings robust, so the relation captures a tax planning competitive advantage even when performance changes bias against it.

\begin{table}
\scriptsize
\captionof{table}{Tax planning innovation and excess returns among ascending firms (prior CETR below the statutory rate)}\label{t:ascend}
  \begin{threeparttable}
\begin{tabular*}{\textwidth}{@{\extracolsep{\fill}}l*{6}{c}}
\toprule
\hline
\multicolumn{7}{l}{\textbf{Panel A: Convergence to the combined statutory rate}}    \\
             & \multicolumn{6}{c}{\textit{Dependent variable: Alpha}}                                    \\ \cline{2-7}
             & \multicolumn{3}{c}{\textit{Industry fixed effects}}  & \multicolumn{3}{c}{\textit{Firm fixed effects}}                                    \\ \cline{2-4} \cline{5-7}
             & $FS1<5\%$  & $FS1<10\%$   & $FS1<15\%$     & $FS1<5\%$  & $FS1<10\%$   & $FS1<15\%$    \\ \cline{2-7}
                             & (1)          & (2)          & (3)          & (4)     &(5)          & (6)             \\
$DCETR1$            & 0.0034*** & 0.0038*** & 0.0035*** & 0.0039*** & 0.0044***  & 0.0041*** \\
                    & (4.68)    & (5.53)    & (5.23)    & (5.54)    & (6.37)     & (5.95)    \\
$Ascend$            & 0.0002    & 0.0002    & 0.0001    & 0.0002*   & 0.0003**   & 0.0003**  \\
                    & (1.17)    & (1.51)    & (1.22)    & (1.94)    & (2.62)     & (2.27)    \\
$DCETR1\times Ascend$   & \textbf{-0.0015} & \textbf{-0.0017} & \textbf{-0.0013} & \textbf{-0.0021**} & \textbf{-0.0024***} & \textbf{-0.0020**} \\
                        & \textbf{(-1.26)} & \textbf{(-1.44)} & \textbf{(-1.07)} & \textbf{(-2.42)}   & \textbf{(-2.92)}    & \textbf{(-2.36)} \\ \hline
Observations    & 22910            & 24677            & 26500            & 22078              & 23795               & 25596              \\
R-squared       & 0.164            & 0.164            & 0.161            & 0.296              & 0.291               & 0.285             \\
Controls         & \checkmark  & \checkmark  & \checkmark  & \checkmark  & \checkmark  & \checkmark  \\
Year FE              & \checkmark  & \checkmark  & \checkmark  & \checkmark  & \checkmark  & \checkmark  \\
Industry FE       & \checkmark  & \checkmark  & \checkmark  &  &   &   \\
Firm FE    & & &  & \checkmark   & \checkmark   & \checkmark  \\
Cluster             & Year \& Ind.   & Year \& Ind. & Year \& Ind.   & Year \& Firm  & Year \& Firm & Year \& Firm   \\ \hline \\
\multicolumn{7}{l}{\textbf{Panel B: $Ascend=1$}}    \\
            & \multicolumn{6}{c}{\textit{Dependent variable: Alpha}}                                    \\ \cline{2-7}
             & \multicolumn{3}{c}{\textit{Industry fixed effects}}  & \multicolumn{3}{c}{\textit{Firm fixed effects}}                                    \\ \cline{2-4} \cline{5-7}
             & $FS1<5\%$  & $FS1<10\%$   & $FS1<15\%$     & $FS1<5\%$  & $FS1<10\%$   & $FS1<15\%$    \\ \cline{2-7}
                             & (1)          & (2)          & (3)          & (4)     &(5)          & (6)             \\
$DCETR1$        & 0.0019** & 0.0022*** & 0.0022*** & 0.0021*** & 0.0022*** & 0.0022*** \\
                & (2.69)   & (3.11)    & (2.99)    & (4.42)    & (4.84)    & (4.47)      \\  \hline
Observations    & 18625    & 20079     & 21581     & 17751     & 19172     & 20645     \\
R-squared       & 0.160    & 0.161     & 0.157     & 0.306     & 0.302     & 0.296       \\
Controls         & \checkmark  & \checkmark  & \checkmark  & \checkmark  & \checkmark  & \checkmark  \\
Year FE              & \checkmark  & \checkmark  & \checkmark  & \checkmark  & \checkmark  & \checkmark  \\
Industry FE       & \checkmark  & \checkmark  & \checkmark  &  &   &   \\
Firm FE    & & &  & \checkmark   & \checkmark   & \checkmark  \\
Cluster             & Year \& Ind.   & Year \& Ind. & Year \& Ind.   & Year \& Firm  & Year \& Firm & Year \& Firm   \\ \hline

\bottomrule
\end{tabular*}
    \begin{tablenotes}
      \scriptsize
      \item This table examines whether changes in firm performance drive the relation between $DCETR$ and $\alphav$ based on the notion that the bias's direction depends on the previous period's effective tax rate. $Ascend$ is an indicator variable that equals one if the CETR in the previous period is below the combined statutory rate. Panel A reports whether the relation between $DCETR$ and $\alphav$ differs depending on the value of $Ascend$. Panel B reports the results from Model \ref{emodel:1} using only the observations with $Ascend=1$. The observations are at the firm-year level. The sample is restricted to non-singletons with the presence of fixed effects. Columns (1) to (3) use industry fixed effect (Fama-French 30 industries). Columns (4) to (6) control for firm-fixed effects. $n$ represents the length of the measurement window in calculating long-run ETRs and other variables.  Standard errors are clustered at the same level as the fixed effects. T statistics are in parentheses. ***, **, and * denote 1\%, 5\%, and 10\% (two-tailed) significance level respectively. The list of the control variables and variable definitions are in the Appendix. Coefficients of interest are in bold.
    \end{tablenotes}
  \end{threeparttable}

\end{table}

\subsection{Robustness to Total Book-tax Difference}
The main results of this paper are robust to using total book-tax differences ($\Delta TotalBTD$) as an alternative measure of tax planning. Table \ref{t:a1_alttpi} already establishes that $\Delta TotalBTD$ is associated with positive excess returns. Table \ref{t:hr_totalbtd} and Table \ref{t:ancova_totalbtd} repeat the horserace and the variance decomposition with $\Delta TotalBTD$ in place of \dcetr{}. Tax planning innovation remains statistically significant but economically modest: it accounts for one of the smallest shares of the variation in \alphav{}, and, in the full specification, sales growth alone explains more than twelve times as much.

\begin{table}[htbp]
\scriptsize
\centering
\captionof{table}{Relative importance of tax planning with total book-tax differences}\label{t:hr_totalbtd}
  \begin{threeparttable}

\begin{tabular*}{\textwidth}{@{\extracolsep{\fill}}l*{2}{c}}
\toprule
\hline
\multicolumn{3}{l}{\textbf{Panel A: Horserace regression (all variables standardized)}} \\
                     & \multicolumn{2}{c}{\textit{Dependent variable: Alpha}} \\ \cline{2-3}
                     & (1)        & (2)        \\
$s(\Delta TotalBTD)$ & 0.0303***  & 0.0277***  \\
                     & (4.16)     & (3.62)     \\
$s(BTPM)$            & 0.0801***  & 0.0729***  \\
                     & (8.68)     & (11.18)    \\
$s(Growth)$          & 0.1993***  & 0.1944***  \\
                     & (10.52)    & (14.46)    \\
$s(\Delta INNOV)$    & 0.0604***  & 0.0516***  \\
                     & (6.82)     & (5.91)     \\
$s(\Delta COGS)$     & -0.1598*** & -0.1547*** \\
                     & (-7.74)    & (-12.40)   \\
$s(\Delta SG\&A)$    & -0.1212*** & -0.1121*** \\
                     & (-7.79)    & (-9.77)    \\
$s(\Delta XINT)$     & -0.0372*** & -0.0400*** \\
                     & (-3.74)    & (-5.28)    \\ \hline
Observations         & 38606      & 37761      \\
R-squared            & 0.184      & 0.288      \\
Controls             & \checkmark & \checkmark \\
Year FE              & \checkmark & \checkmark \\
Industry FE          & \checkmark &            \\
Firm FE              &            & \checkmark \\
Cluster              & Year \& Ind. & Year \& Firm \\ \hline
\end{tabular*}

\vspace{1em}

\begin{tabular*}{\textwidth}{@{\extracolsep{\fill}}l*{6}{c}}
\hline
\multicolumn{7}{l}{\textbf{Panel B: Economic significance using within fixed effects variations}} \\
                  & \multicolumn{3}{c}{\textit{Within industries}} & \multicolumn{3}{c}{\textit{Within firms}} \\ \cline{2-4} \cline{5-7}
                  & $SD$ & Effect & 95\% CI & $SD$ & Effect & 95\% CI \\
$\Delta TotalBTD$ & 0.0775 & 0.0023 & [0.0012, 0.0035] & 0.0738 & 0.0020 & [0.0009, 0.0032] \\
$BTPM$            & 0.0507 & 0.0041 & [0.0031, 0.0050] & 0.0481 & 0.0035 & [0.0029, 0.0042] \\
$Growth$          & 0.1882 & 0.0375 & [0.0302, 0.0448] & 0.1612 & 0.0313 & [0.0269, 0.0358] \\
$\Delta INNOV$    & 0.0650 & 0.0039 & [0.0027, 0.0051] & 0.0626 & 0.0032 & [0.0021, 0.0044] \\
$\Delta COGS$     & 0.0284 & 0.0045 & [0.0033, 0.0058] & 0.0263 & 0.0041 & [0.0034, 0.0047] \\
$\Delta SG\&A$    & 0.0225 & 0.0027 & [0.0020, 0.0034] & 0.0207 & 0.0023 & [0.0018, 0.0028] \\
$\Delta XINT$     & 0.0066 & 0.0002 & [0.0001, 0.0004] & 0.0061 & 0.0002 & [0.0001, 0.0003] \\
\hline
\bottomrule
\end{tabular*}
    \begin{tablenotes}
      \scriptsize
      \item This table repeats the horserace of Table \ref{t:horserace1} using the change in total book-tax differences ($\Delta TotalBTD$) as the measure of tax planning, over the one-year window. All variables are standardized. Panel A reports the standardized coefficients; column (1) includes industry (Fama-French 30) and year fixed effects, and column (2) firm and year fixed effects. Panel B reports the economic significance, the within–fixed-effects standard deviation of each variable multiplied by the absolute value of its coefficient, with the corresponding 95\% confidence interval. $\Delta INNOV$ is the change in patent-based innovation intensity. All control variables in Table \ref{t:main_new} are included, along with changes in R\&D and advertising intensity. Standard errors are clustered at the same level as the fixed effects. T statistics are in parentheses. ***, **, and * denote 1\%, 5\%, and 10\% (two-tailed) significance respectively. Variable definitions are in the Appendix.
    \end{tablenotes}
  \end{threeparttable}
\end{table}

\begin{table}[htbp]
\footnotesize
\centering
\captionof{table}{Variance decomposition with total book-tax differences}\label{t:ancova_totalbtd}
  \begin{threeparttable}
\begin{tabular*}{\textwidth}{@{\extracolsep{\fill}}lccccccccc}
\toprule
\hline
             & \multicolumn{9}{c}{\textit{Dependent variable: Alpha}} \\ \cline{2-10}
                & (1)   & (2)  & (3)  & (4)  & (5)  & (6)  & (7)  & (8)  & (9)  \\
Year FE         & 1.000 &      &      &      & 0.089& 0.039&      & 0.080& 0.037 \\
Ind FE          &       & 1.000&      &      & 0.018&      &      & 0.015&       \\
Firm FE         &       &      & 1.000&      &      & 0.483&      &      & 0.439 \\
$\Delta TotalBTD$ &     &      &      & 0.032& 0.027& 0.010& 0.007& 0.006& 0.002 \\
$BTPMn$        &       &      &      & 0.183& 0.167& 0.065& 0.027& 0.026& 0.010 \\
$Growth$        &       &      &      & 0.167& 0.162& 0.072& 0.087& 0.089& 0.043 \\
$\Delta INNOV$  &       &      &      & 0.032& 0.029& 0.010& 0.023& 0.021& 0.008 \\
$\Delta COGS$   &       &      &      &      &      &      & 0.109& 0.101& 0.046 \\
$\Delta SG\&A$  &       &      &      &      &      &      & 0.064& 0.058& 0.023 \\
$\Delta XINT$   &       &      &      &      &      &      & 0.011& 0.008& 0.004 \\
Controls        &       &      &      & 0.587& 0.507& 0.320& 0.673& 0.596& 0.387 \\ \hline
R-squared       & 0.015 &0.008 & 0.179& 0.140& 0.157& 0.298& 0.162& 0.179& 0.315 \\ \hline
\bottomrule
\end{tabular*}
    \begin{tablenotes}
      \scriptsize
      \item This table repeats the variance decomposition of Table \ref{t:ancova} using the change in total book-tax differences ($\Delta TotalBTD$) as the measure of tax planning, over the one-year window. Each cell reports the portion of the partial sum of squares explained by the variable or category of variables, except for the last row, which reports the R-squared; all cells but the last in each column sum to unity. Columns (1) to (3) report the fixed-effects baselines (identical to Table \ref{t:ancova}). $\Delta INNOV$ is the change in patent-based innovation intensity. Columns (7) to (9) also control for changes in R\&D and advertisement expenditure. Variable definitions are in the Appendix.
    \end{tablenotes}
  \end{threeparttable}
\end{table}

\begin{figure}[htbp]
\centering
\includegraphics[width=0.68\textwidth]{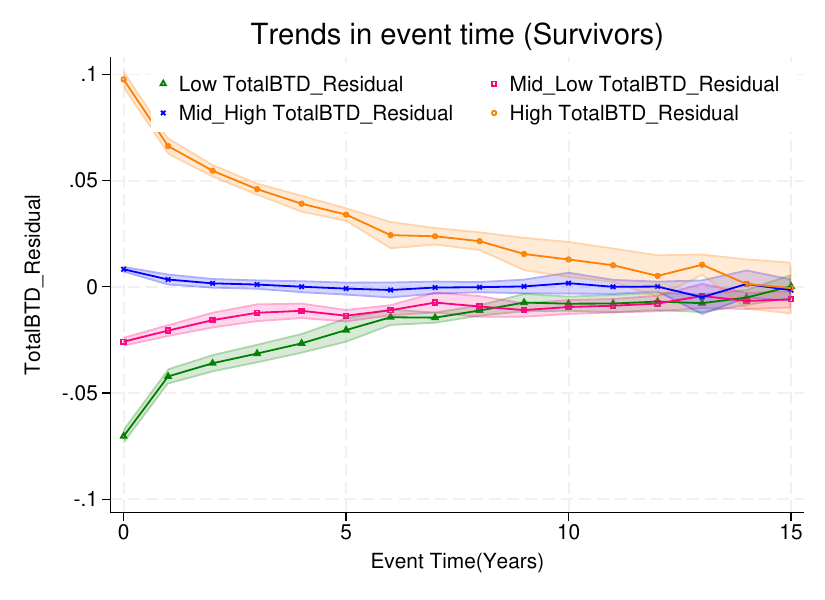}
\caption{Convergence of total book-tax differences (residuals)}
\label{f:converge_totalbtd}
\floatfoot{This figure plots the convergence of total book-tax differences using the survivor sample (firms present for at least fifteen years). I rank firms annually into quartile portfolios based on the residual $TotalBTD$ after partialling out the control variables and the industry (Fama-French 30) and year fixed effects, and hold each portfolio fixed for the next fifteen years. The solid lines plot the average residual for each portfolio; the shaded areas delineate the 95\% confidence intervals.}
\end{figure}

\begin{figure}[htbp]
\centering
\includegraphics[width=0.68\textwidth]{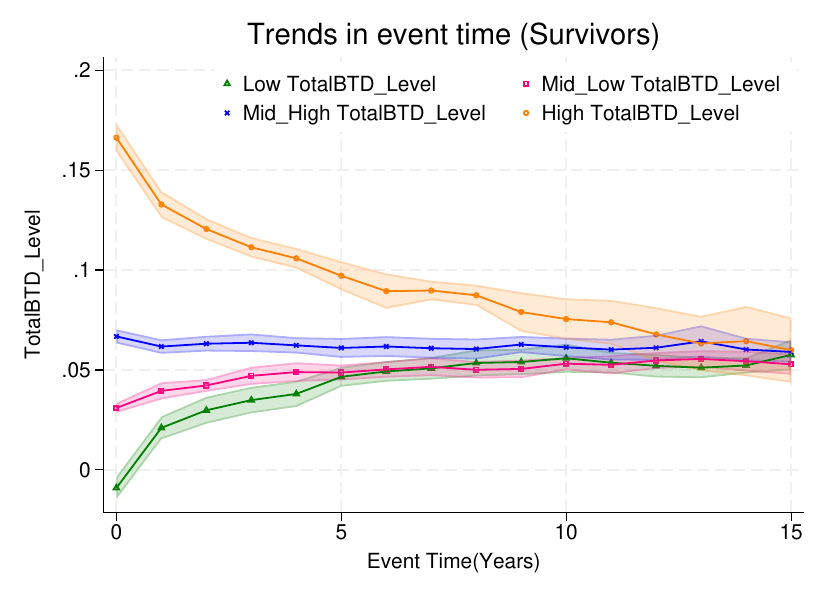}
\caption{Convergence of total book-tax differences (unadjusted levels)}
\label{f:converge_totalbtd_lvl}
\floatfoot{This figure repeats Figure \ref{f:converge_totalbtd} using the unadjusted level of $TotalBTD$ rather than its residual. Firms are ranked annually into quartile portfolios by $TotalBTD$ within industry and year, and each portfolio is held fixed for the next fifteen years. The solid lines plot the average level for each portfolio; the shaded areas delineate the 95\% confidence intervals.}
\end{figure}

Figure \ref{f:converge_totalbtd} shows that total book-tax differences also mean-revert. Sorting firms into portfolios on their residual $TotalBTD$ and tracking each portfolio for fifteen years, the high and low portfolios converge to nearly the same level, just as the cash effective tax rate does in Figure \ref{f:etr}. Figure \ref{f:converge_totalbtd_lvl} repeats the exercise on the unadjusted levels and reaches the same conclusion. The advantage measured by book-tax differences is therefore no more durable than the one measured by the cash effective tax rate.

\subsection{The difference-in-differences with a continuous treatment}
The difference-in-differences in the main text treats foreign exposure as a continuous variable, the fiscal-2016 ratio of foreign to total sales, rather than partitioning firms into a treated and a control group. The continuous specification uses more of the data and traces how the effect varies with exposure, but it places a stronger demand on the identifying assumption. The standard difference-in-differences design rests on parallel trends. Absent the reform, the treated and control groups would on average have followed the same trend, so any subsequent divergence is attributable to the reform. \citet{callaway2024difference} study difference-in-differences with a continuous treatment and show that interpreting the slope as a causal effect per unit of treatment intensity requires a stronger version of this assumption, which they term strong parallel trends. The requirement is no longer that two groups share a common trend, but that firms at every level of exposure would have followed a common trend absent the reform. Because $\beta_6$ is precisely such a per-unit slope, the stronger condition governs its interpretation. Like ordinary parallel trends, the condition concerns a counterfactual and cannot be tested directly; it can only be rendered more or less plausible. I assess its plausibility in four ways.

First, I examine pre-reform trends. Were more- and less-exposed firms already on diverging paths before 2017, the assumption would be implausible. Figure \ref{fig:tcja} traces the interaction of tax planning with foreign exposure year by year. The interaction is flat before 2017 and jointly indistinguishable from zero ($F=1.86$, $p=0.16$), then declines after the reform, so no pre-existing differential trend confounds the post-reform slope. Second, I replace the continuous treatment with a conventional binary difference-in-differences, which identifies an average treatment effect on the treated under ordinary parallel trends alone (Table \ref{t:did_binary}). Contrasting any-foreign firms with purely domestic firms yields a negative coefficient (about $-0.003$), and contrasting high- with low-exposure firms, split at the median among exposed firms, yields a larger and significant estimate ($-0.009$, $t=-3.0$). Third, I replace the single slope with separate effects estimated for terciles of exposure relative to a domestic base (Table \ref{t:did_binned}). The estimates strengthen monotonically across terciles ($+0.004$, $-0.004$, $-0.009$) and reach significance only in the most exposed tercile, where the reform's international provisions are most binding. The top tercile differs from the bottom at the five percent level ($F=7.04$, $p=0.03$). Fourth, I allow the post-reform trend to vary with the firm characteristics most likely to generate a spurious slope, namely size, profitability, R\&D intensity, and the scale of foreign operations, entered individually and jointly (Table \ref{t:did_conditional}). The estimate remains between $-0.014$ and $-0.020$ and significant throughout. Taken together, the flat pre-reform trend, the binary estimate, the rising effect across bins, and its stability under added controls support reading $\beta_6$ as the reform's stronger effect on the most exposed firms rather than an artifact of the continuous specification.

\begin{table}[htbp]
\footnotesize
\centering
\captionof{table}{The TCJA and cross-border tax planning: binary ATT\textsuperscript{o} cross-check}\label{t:did_binary}
  \begin{threeparttable}
\begin{tabular*}{\textwidth}{@{\extracolsep{\fill}}l*{4}{c}}
\toprule
\hline
                                 & \multicolumn{4}{c}{\textit{Dependent variable: Alpha}} \\ \cline{2-5}
                                 & \multicolumn{2}{c}{Any-foreign vs domestic} & \multicolumn{2}{c}{High vs low/none (median)} \\ \cline{2-3}\cline{4-5}
                                 & (1)        & (2)        & (3)        & (4)        \\
\midrule
DCETR {\(\times\)} HighForeign {\(\times\)} Post&     -0.0027         &     -0.0021         &                     &                     \\
                    &     (-1.06)         &     (-0.68)         &                     &                     \\
\addlinespace
DCETR {\(\times\)} HighForeign(med) {\(\times\)} Post&                     &                     &     -0.0090\sym{**} &     -0.0084\sym{**} \\
                    &                     &                     &     (-2.98)         &     (-2.66)         \\
\addlinespace
DCETR {\(\times\)} Post&      0.0029         &      0.0026         &      0.0038\sym{*}  &      0.0038\sym{**} \\
                    &      (1.60)         &      (1.44)         &      (1.90)         &      (2.93)         \\
\addlinespace
DCETR               &      0.0001         &     -0.0006         &     -0.0010         &     -0.0016         \\
                    &      (0.07)         &     (-0.49)         &     (-0.66)         &     (-1.40)         \\
\midrule
Controls            &     \checkmark      &     \checkmark      &     \checkmark      &     \checkmark      \\
Year FE             &     \checkmark      &     \checkmark      &     \checkmark      &     \checkmark      \\
Industry FE         &     \checkmark      &                     &     \checkmark      &                     \\
Firm FE             &                     &     \checkmark      &                     &     \checkmark      \\
Cluster             &Year \& Ind.         &Year \& Firm         &Year \& Ind.         &Year \& Firm         \\
Observations        &        6960         &        6932         &        6960         &        6932         \\
R-squared           &       0.115         &       0.268         &       0.117         &       0.270         \\
\hline
\bottomrule
\end{tabular*}
    \begin{tablenotes}[flushleft]
      \scriptsize
      \item This table re-estimates the Table \ref{t:did} difference-in-differences with a \textit{binary} treatment in place of the continuous foreign-sales intensity, so that the triple interaction recovers an average-treatment-effect-on-the-treated (ATT\textsuperscript{o}) that is identified under standard parallel trends (Callaway, Goodman-Bacon, and Sant'Anna 2024, Eq. 4.13). In columns (1)--(2) the treatment indicator equals one for any firm with positive fiscal-2016 foreign sales (domestic firms are the comparison group); in columns (3)--(4) it equals one for firms above the median foreign-sales ratio among the foreign-exposed. The dependent variable is \alphav{}. All specifications include the controls of Equation \ref{emodel:1}, year fixed effects, and either industry (Fama--French 30) or firm fixed effects, over the fiscal 2014--2021 sample with a post window of 2018--2021. Continuous variables are winsorized at the 1st and 99th percentiles. $t$-statistics based on standard errors clustered at the level of the fixed effects are in parentheses. *, **, and *** denote two-tailed significance at the 10\%, 5\%, and 1\% levels.
    \end{tablenotes}
  \end{threeparttable}
\end{table}

\begin{table}[htbp]
\footnotesize
\centering
\captionof{table}{The TCJA and cross-border tax planning: binned dose-response}\label{t:did_binned}
  \begin{threeparttable}
\begin{tabular*}{\textwidth}{@{\extracolsep{\fill}}l*{2}{c}}
\toprule
\hline
                                 & \multicolumn{2}{c}{\textit{Dependent variable: Alpha}} \\ \cline{2-3}
                                 & (1)        & (2)        \\
\midrule
DCETR {\(\times\)} FSale T1 {\(\times\)} Post&      0.0036         &      0.0050         \\
                    &      (1.26)         &      (1.17)         \\
\addlinespace
DCETR {\(\times\)} FSale T2 {\(\times\)} Post&     -0.0036         &     -0.0030         \\
                    &     (-0.94)         &     (-0.93)         \\
\addlinespace
DCETR {\(\times\)} FSale T3 {\(\times\)} Post&     -0.0092\sym{**} &     -0.0093\sym{*}  \\
                    &     (-2.68)         &     (-2.35)         \\
\addlinespace
DCETR {\(\times\)} Post&      0.0029         &      0.0027         \\
                    &      (1.52)         &      (1.46)         \\
\addlinespace
DCETR               &      0.0001         &     -0.0006         \\
                    &      (0.07)         &     (-0.49)         \\
\midrule
Controls            &     \checkmark      &     \checkmark      \\
Year FE             &     \checkmark      &     \checkmark      \\
Industry FE         &     \checkmark      &                     \\
Firm FE             &                     &     \checkmark      \\
Cluster             &Year \& Ind.         &Year \& Firm         \\
Observations        &        6960         &        6932         \\
R-squared           &       0.118         &       0.270         \\
\hline
\bottomrule
\end{tabular*}
    \begin{tablenotes}[flushleft]
      \scriptsize
      \item This table replaces the continuous foreign-sales intensity of Table \ref{t:did} with saturated dose indicators (Callaway, Goodman-Bacon, and Sant'Anna 2024, Eq. 4.1). Firms with positive fiscal-2016 foreign sales are split into terciles T1 (lowest) through T3 (highest); domestic firms (zero foreign sales) are the omitted base group. Each tercile indicator is interacted with $DCETR \times Post$; the per-bin triple interactions trace a dose-response, where a more negative coefficient at higher exposure indicates a stronger post-TCJA erosion of the tax-planning premium. The dependent variable is \alphav{}. Column (1) uses industry (Fama--French 30) fixed effects, column (2) firm fixed effects; both include the controls of Equation \ref{emodel:1} and year fixed effects, over the fiscal 2014--2021 sample with a 2018--2021 post window. Continuous variables are winsorized at the 1st and 99th percentiles. $t$-statistics based on standard errors clustered at the level of the fixed effects are in parentheses. *, **, and *** denote two-tailed significance at the 10\%, 5\%, and 1\% levels.
    \end{tablenotes}
  \end{threeparttable}
\end{table}

\begin{table}[htbp]
\footnotesize
\centering
\captionof{table}{The TCJA and cross-border tax planning: conditional-SPT robustness of $\beta_6$}\label{t:did_conditional}
  \begin{threeparttable}
{\scriptsize
\begin{tabular*}{\textwidth}{@{\extracolsep{\fill}}l*{6}{c}}
\toprule
\hline
                                 & \multicolumn{6}{c}{\textit{Dependent variable: Alpha}} \\ \cline{2-7}
                                 & (1)   & (2)   & (3)   & (4)   & (5)   & (6)   \\
\midrule
DCETR {\(\times\)} FSale {\(\times\)} Post&     -0.0162\sym{**} &     -0.0162\sym{**} &     -0.0166\sym{**} &     -0.0136\sym{*}  &     -0.0201\sym{**} &     -0.0193\sym{**} \\
                    &     (-3.12)         &     (-2.86)         &     (-3.23)         &     (-2.17)         &     (-3.01)         &     (-2.41)         \\
\midrule
Conditioning set    &None (baseline)         &      + Size         &+ Profitability         &      + R\&D         & + MNE scale         &         All         \\
Cluster             &Year \& Ind.         &Year \& Ind.         &Year \& Ind.         &Year \& Ind.         &Year \& Ind.         &Year \& Ind.         \\
Observations        &        6960         &        6960         &        6955         &        6960         &        6960         &        6955         \\
R-squared           &       0.117         &       0.118         &       0.124         &       0.118         &       0.118         &       0.125         \\
\hline
\bottomrule
\end{tabular*}}
    \begin{tablenotes}[flushleft]
      \scriptsize
      \item This table probes the strong-parallel-trends (SPT) assumption that a per-unit reading of the continuous triple interaction $\beta_6$ (Table \ref{t:did}) requires (Callaway, Goodman-Bacon, and Sant'Anna 2024, Section 5.1). Pre-trends cannot test SPT, so each column instead allows the post-TCJA trend to vary with a selection-relevant covariate by adding that covariate interacted with $Post$ and with $DCETR \times Post$. Column (1) is the baseline continuous specification; columns (2)--(5) add, respectively, firm size, profitability, R\&D intensity, and multinational scale (foreign-income intensity); column (6) adds all four. Stability of $\beta_6$ across the conditioning sets makes the conditional form of SPT more plausible. The dependent variable is \alphav{}. All columns use industry (Fama--French 30) and year fixed effects with the controls of Equation \ref{emodel:1}, over the fiscal 2014--2021 sample with a 2018--2021 post window. Continuous variables are winsorized at the 1st and 99th percentiles. $t$-statistics based on standard errors clustered at the level of the fixed effects are in parentheses. *, **, and *** denote two-tailed significance at the 10\%, 5\%, and 1\% levels.
    \end{tablenotes}
  \end{threeparttable}
\end{table}

\clearpage
\section{Definitions of Variables not Presented in the Main Draft}

\begingroup
\footnotesize
\captionof{table}{Online Appendix Variable Definitions}\label{OAVarDef}
\addtocounter{table}{-1}
\begin{longtable}{@{}>{\raggedleft\arraybackslash}p{0.16\textwidth} p{0.80\textwidth}@{}}
\toprule
\hline
Variable                & Definition \\ \hline
\endfirsthead

\multicolumn{2}{c}%
{{\tablename\ \thetable{} -- continued from previous page}} \\
\toprule
\hline
Variable                & Definition \\ \hline
\endhead

\hline \multicolumn{2}{r}{{Continued on next page}} \\
\endfoot

\hline
\endlastfoot

\multicolumn{2}{l}{\textit{Alternative tax planning innovation measures}} \\
$DGETR$     & Year-over-year decreases in GAAP effective tax rates. GAAP effective tax rates are calculated by dividing GAAP income tax expenses by pre-tax incomes, excluding any special items. \\
$\Delta TempBTD$    & Year-over-year changes in temporary book-tax differences, measured by deferred tax expenses divided by the top line statutory corporate income tax rate in the US. The statutory rate for the fiscal year in which TCJA is enacted is prorated based on the number of fiscal months after the effective date of TCJA, as outlined in Notice 2018-38: 2018 Fiscal-year Blended Tax Rates for Corporations. Scaled by the beginning balance of total assets.\\
$\Delta TotalBTD$ & Year-over-year changes in total book-tax differences, which are the pre-tax book income excluding special items minus estimated taxable income. Taxable income is calculated by grossing up the sum of the current federal tax expense and the current foreign tax expense, applying the top statutory tax rate for the applicable year, and then subtracting the change in NOL carryforward. If the current federal tax expense is unavailable, total current tax expense is calculated by subtracting deferred taxes, state income taxes, and other income taxes from total income taxes \citep{wilson2009examination}. The statutory rate for the fiscal year in which TCJA is enacted is prorated based on the number of fiscal months after the effective date of TCJA, as outlined in Notice 2018-38: 2018 Fiscal-year Blended Tax Rates for Corporations. Scaled by the beginning balance of total assets. \\     $\Delta UTB$   & Year-over-year changes in uncertain tax benefits, scaled by the beginning balance of total assets.   \\

\multicolumn{2}{l}{} \\
\multicolumn{2}{l}{\textit{Excess returns}} \\
$AlphaMKT$          &  The intercept of the market model estimated from the firm's weekly returns over the 52 weeks ending at the fiscal year-end. \\
$AlphaFF3$          &  The intercept of the three-factor model estimated from the firm's weekly returns over the 52 weeks ending at the fiscal year-end. \\

\multicolumn{2}{l}{} \\
\multicolumn{2}{l}{\textit{Performance-driven ETR convergence}} \\
$Ascend$                & An indicator variable that equals one if the previous period's CETR is below the current combined statutory rate, so that the firm's effective tax rate is expected to rise toward the statutory rate as performance improves. \\

\multicolumn{2}{l}{} \\
\multicolumn{2}{l}{\textit{Effective tax planning and future tax outcomes}} \\
$F3.CTP3$        & The total tax cash paid for the next three fiscal years scaled by the market value of equity at the end of the current fiscal year. \\
$F3.CETR3$       & The three-year cash effective tax rate ($CETR3$) measured over the three fiscal years following the current fiscal year-end. \\
$Fn.Settle1$     & The amount of the settlements with tax authorities during the $n$th year following the current fiscal year-end, scaled by the market value of equity at the end of the current fiscal year. \\
$F3.Settle3$     & The total amount of the settlements with tax authorities over the next three years scaled by the market value of equity at the end of the current fiscal year. \\

\end{longtable}
\endgroup

\clearpage

\end{document}